\documentclass[11pt,a4paper]{article}

\usepackage[T1]{fontenc}
\usepackage{lmodern}
\usepackage[utf8]{inputenc}
\usepackage[margin=2.5cm]{geometry}
\usepackage{amsmath,amssymb,amsthm,mathtools}
\usepackage{enumitem}
\usepackage{array}
\usepackage[dvipsnames]{xcolor}
\usepackage[colorlinks=true,linkcolor=NavyBlue,citecolor=ForestGreen,urlcolor=NavyBlue]{hyperref}
\usepackage{tikz}
\usetikzlibrary{shapes.geometric,arrows.meta,decorations.pathmorphing,decorations.pathreplacing,positioning,fit,calc,patterns}
\usepackage[most]{tcolorbox}
\usepackage{algorithm}
\usepackage[noend]{algpseudocode}
\usepackage[capitalise,noabbrev]{cleveref}

\newtheorem{theorem}{Theorem}[section]
\newtheorem{proposition}[theorem]{Proposition}
\newtheorem{lemma}[theorem]{Lemma}
\newtheorem{corollary}[theorem]{Corollary}
\theoremstyle{definition}
\newtheorem{definition}[theorem]{Definition}
\newtheorem{example}[theorem]{Example}
\newtheorem{problem}{Problem}

\newtheorem{hypothesis}{Hypothesis}

\theoremstyle{remark}
\newtheorem{remark}[theorem]{Remark}
\theoremstyle{plain}
\theoremstyle{definition}

\newtheorem{tool}{Design tool}
\tcolorboxenvironment{tool}{breakable,enhanced,colback=NavyBlue!4,colframe=NavyBlue!45,boxrule=0.5pt,arc=1mm,left=1.5mm,right=1.5mm,top=1mm,bottom=1mm,before skip=0.8\baselineskip,after skip=0.8\baselineskip}

\crefname{hypothesis}{Hypothesis}{Hypotheses}
\crefname{assumption}{Assumption}{Assumptions}
\crefname{problem}{Problem}{Problems}
\crefname{algorithm}{Algorithm}{Algorithms}
\crefname{tool}{Design tool}{Design tools}
\crefname{claim}{Claim}{Claims}

\newcommand{\N}{\mathbb{N}}
\newcommand{\Z}{\mathbb{Z}}
\newcommand{\R}{\mathbb{R}}
\newcommand{\Prob}{\mathbb{P}}
\newcommand{\E}{\mathbb{E}}
\newcommand{\cC}{\mathcal{C}}
\newcommand{\cT}{\mathcal{T}}
\newcommand{\cN}{\mathcal{N}}
\newcommand{\cP}{\mathcal{P}}
\newcommand{\vk}{\mathbf{k}}
\newcommand{\vy}{\mathbf{y}}
\newcommand{\vY}{\mathbf{Y}}
\newcommand{\polylog}{\operatorname{polylog}}
\newcommand{\word}{\operatorname{pre}}
\newcommand{\Hent}{H}
\newcommand{\rt}{\mathsf r}

\newcommand{\Arr}{\operatorname{Arr}}

\newcommand{\prof}{\operatorname{prof}}
\newcommand{\Poi}{\operatorname{Poi}}
\newcommand{\Bin}{\operatorname{Bin}}
\newcommand{\Hyp}{\operatorname{Hyp}}
\newcommand{\cU}{\mathcal{U}}
\newcommand{\cQ}{\mathcal{Q}}
\newcommand{\ut}{\tilde u}
\newcommand{\us}{u_\star}
\newcommand{\Fill}{\textsc{Fill}}
\newcommand{\Smax}{S_{\max}}
\newcommand{\Exc}{\mathcal{E}}

\newcommand{\cD}{\mathcal{D}}
\newcommand{\cS}{\mathcal{S}}
\newcommand{\cL}{\mathcal{L}}
\newcommand{\tpi}{\widetilde{\pi}}
\newcommand{\In}{\mathrm{In}}
\newcommand{\Inrec}{\mathrm{In}_{\mathrm{rec}}}
\newcommand{\one}{\mathbf 1}
\newcommand{\sr}{\operatorname{sr}}
\newcommand{\bx}{\mathfrak B}
\newcommand{\Din}{D_{\mathrm{in}}}
\newcommand{\Drec}{D_{\mathrm{rec}}}
\newcommand{\norm}[1]{\lvert #1\rvert_\infty}

\title{Entropic sampling of exact-size context-free trees in linear time}
\author{Olivier Bodini \and Francis Durand\\[1mm]
\small LAGA, Institut Galil\'ee, Universit\'e Sorbonne Paris Nord, CNRS, UMR 7539, Villetaneuse, France}
\date{December 2026}

\begin{document}
\maketitle

\begin{abstract}
We sample a uniform object of size $n$ from a context-free class in expected linear time, using $\Hent+o(\Hent)$ random bits in
expectation, where $\Hent$ is the entropy of the target distribution: the sampler is exact, and optimal both in time and, to first
order, in random bits. Equivalently, we sample multitype Galton--Watson trees conditioned on their size. The statement holds for every
well-founded specification, for the sizes in the principal residue classes, to which every size reduces, and whenever the entropy
grows linearly.
Our guiding principle is to run every rejection on the \emph{profile} of the object, a summary that carries only polylogarithmically
many bits, and to build the object once, at the end, without rejection, with our entropic, linear-time sampler of words with prescribed letter counts. For a
single critical component, this turns Sportiello's linear-time algorithm into an entropic one: cut into pieces, a tree is the
excursion of a random walk, whose first passage we sample exactly without writing the walk, by Poisson batches and hypergeometric
splits. With several critical components, the size may hide in several places. We classify where it can go (forests of nonlinear
components, or trees of linear components with a polar singularity), mark one place at random, impose the remaining size on it, draw
everything else freely, and remove the bias of the mark by a single coin. All the rejections happen in a profile phase of
polylogarithmic expected cost.
\end{abstract}

\tableofcontents

\section{Introduction}\label{sec:intro}

Exact-size random generation asks for an object of a combinatorial class, of a prescribed size $n$, drawn uniformly (or with
prescribed weights). For the context-free (algebraic) classes, the objects are trees, and the problem is equivalently that of
sampling a \emph{multitype Galton--Watson tree conditioned on its size}: plane trees, Motzkin paths, RNA secondary structures,
derivation trees of an unambiguous grammar, and most tree-like families of analytic combinatorics~\cite{FS09} are of this kind.
Large exact samples are used to test conjectures, to observe limit shapes, and to validate software.

We measure two resources. The first is the running time; since the output has size $\Theta(n)$, the best one can hope for is $O(n)$.
The second is the number of random bits: every exact sampler of a law $\nu$ reads at least its entropy $\Hent(\nu)$ in
expectation~\cite{KY76}, and for the classes that grow exponentially, $\Hent(\mu_n)=\Theta(n)$. A sampler is \emph{entropic} if it
reads $\Hent+o(\Hent)$ bits.

\begin{theorem}[Main result, informal version of \cref{thm:complete}]\label{thm:informal}
For every context-free specification, there is an exact sampler of the objects of size $n$ that runs in expected linear time and
is first-order entropic.
\end{theorem}

\noindent The precise statement (\cref{thm:complete}) needs two technical conditions: $n$ lies in a principal residue class, to which
every size reduces after a refinement of the specification; and the entropy $\Hent(\mu_n)$ of the target is of order $n$, as is the
case for uniform sampling as soon as the number of objects grows exponentially (rather than, say, polynomially). All the rejections
of the sampler happen in a \emph{profile phase} of polylogarithmic expected cost.

The object is built by our recent sampler of words with prescribed letter counts~\cite{Dur-ms}, which is exact, first-order
entropic and runs in linear time; it is this sampler that makes the whole tree sampler entropic. Any other exact word sampler could be
plugged in, and the tree sampler would inherit its cost (\cref{ass:fill}). The idea behind \cref{thm:informal} fits in one sentence:

\begin{center}
\fbox{\begin{minipage}{0.9\linewidth}\centering\itshape
Spend every random bit that may be thrown away on a polylogarithmic summary of the object, its profile;\\
spend the $\Theta(n)$ bits of the object only once, without rejection.
\end{minipage}}
\end{center}

\noindent Here and below, ``without rejection'' means that the object is never rejected: the filling procedures may lose a few
random bits internally, but only $o(n)$ in total (\cref{ass:fill}).

\noindent The rest of the introduction explains this sentence on an example (\cref{sec:warmup}), lists the three obstacles that
trees add, each of which produces one part of the paper (\cref{sec:obstacles}), and states our contributions (\cref{sec:contrib}).

\subsection{Related work}\label{sec:related}

Boltzmann samplers~\cite{DFLS04} draw an object with a random size, from which exact-size samplers are obtained by rejection; each
rejected attempt wastes the time and the random bits it used. For irreducible aperiodic specifications, exact-size sampling by
singular Boltzmann rejection costs $O(n^2)$~\cite[Thm.~7.3]{DFLS04}. For trees whose degrees lie in a finite set, the same authors
lower this to $O(n^{3/2})$, by sampling the {\L}ukasiewicz code of the tree as a walk conditioned on its endpoint and applying the
cyclic lemma~\cite[Note after Thm.~7.3]{DFLS04}; this is still superlinear.

The idea of sampling first a small summary of the object, possibly with rejection, and then filling in the object without rejection,
has a long history. Kolchin's generalised allocation scheme~\cite{KSC78} describes the component counts of random combinatorial
structures as independent variables conditioned on their sum. For the cycle counts of a random permutation, this representation is due
to Kolchin~\cite{Kol71}; uniform permutations were of course already easy to sample, but the representation made it possible to study
the cycle structure of large random permutations through sums of independent variables. Stam~\cite{Sta83}
samples a uniform set partition of $[n]$ by first drawing a number of urns from an explicit law, and then throwing the $n$ elements
independently and uniformly into the urns: the summary is a single integer, and the filling is a sequence of independent uniform
choices; Stam remarks that an urn method of the same kind had been applied by Kolchin to the cycles of a random permutation~\cite{Kol71}.
Arratia and Tavar\'e~\cite{AT94} observed that many random combinatorial structures have component counts distributed as
independent variables conditioned on the value of a weighted sum. This conditioning relation underlies the probabilistic
divide-and-conquer method of Arratia and DeSalvo~\cite{AD16,DeS18}, which samples conditional distributions part by part with
rejection (for instance integer partitions, which are essentially their own profile, in $O(\sqrt n)$ expected operations), and the
simulation of the component counts alone by Arratia, Barbour, Ewens and Tavar\'e~\cite{ABET18}.

For trees, Devroye~\cite{Dev12}
samples size-conditioned Galton--Watson trees of one type (simple varieties) in linear time by drawing the degree profile of the
tree, a multinomial vector, and arranging it by the cyclic lemma; this is the method that brought the idea to tree sampling. Given
the degree sequence, the filling can be made optimal in random bits up to a constant factor~\cite{BDM16}, and asymptotically
entropic for $m$-Dyck paths~\cite{Bac16}. In our work on Stam's distribution~\cite{BD25} and on Dobi\'nski
structures~\cite{BD-Dob}, the summary is again a single integer (the number of urns, or of initial active atoms); it is sampled
first, and the structure is then filled without rejection, with a number of random bits that is optimal to first order. More recently,
Carayol and Rotondo~\cite{CR26} sample the \emph{profile} of uniform mappings and surjections from $[n]$ to $[k]$ (for each preimage
size, the number of elements with a preimage of that size), by an algorithm that sometimes rejects, before filling in the map; they name
\emph{anticipated acceptance} the renormalisation of uniformly small acceptance rates, which we use. Gabryelski, Go{\l}{\k e}biewski
and P\'epin~\cite{GGP26} sample uniform directed acyclic graphs by first drawing the sizes of the layers of their root-layering,
possibly with rejection, and then the edges. In this paper, the summary of a tree is the profile of its pieces, which has
polylogarithmically many entries.

Sportiello~\cite{Spo21} extends linear-time exact sampling to \emph{irreducible} context-free specifications (one strongly connected
component), by cutting the tree into small pieces, steering the walk of the pieces with a tilted proposal, and accepting with a rate
that only depends on the profile of the pieces; his algorithm runs in expected time $O(n)$, hence uses $O(\Hent)$ random bits, which is
optimal up to a constant factor. In a footnote, Sportiello discusses optimality in the number of random bits, up to subleading
corrections, together with a matching running time. He calls it ``the `ultimate goal' of exact sampling'', but adds that it is
``rather exceptional, and, in our opinion, presently beyond reach at the level of generality of the present paper''~\cite[footnote~1]{Spo21}.
We build on his algorithm and apply to it the profile philosophy: this makes it entropic, which reaches that goal, and extends it to every well-founded specification, reducible ones
included. The entropy comes from the filling phase, which relies on entropic samplers: for binary words~\cite{BD26}, and our linear-time,
first-order entropic sampler of words with prescribed letter counts~\cite{Dur-ms}. To our knowledge, no exact sampler was known that
runs in linear time for \emph{reducible} specifications, and no sampler of context-free classes was known to be entropic.

\subsection{A warm-up: Fibonacci words}\label{sec:warmup}

Before trees, we illustrate on the simplest example what a profile is, and why it helps. A
\emph{Fibonacci word} of length $n$ is a sequence of steps of size $1$ and $2$ whose sizes add up
to $n$ (a tiling of a $1\times n$ strip by squares and dominoes). There are $F_{n+1}$ of them;
their specification is $\mathcal C=\textsc{Seq}(\mathcal Z+\mathcal Z^2)$, and with
$A(z)=z+z^2$ the radius of $C(z)=1/(1-A(z))$ is the root $\rho=(\sqrt5-1)/2$ of $A(\rho)=1$.

Duchon, Flajolet, Louchard and Schaeffer~\cite[\S7.1]{DFLS04} sample
such sequences at the singularity, by \emph{leapfrogging}. Since $A(\rho)=1$, the steps can be drawn i.i.d., of size $1$
with probability $\rho$ and of size $2$ with probability $\rho^2$, until their total reaches $n$;
the word is kept if the total is exactly $n$. Every word of length $n$ has probability $\rho^n$,
so the output is uniform, and an attempt succeeds with probability tending to $1/\mu$, where
$\mu=\rho+2\rho^2$ is the mean size of a step. But each attempt draws $\Theta(n)$ steps, and the
rejected attempts are entirely wasted.

The key object is the \emph{profile} of a word, the pair $(N_1,N_2)$ of its numbers of steps
of size $1$ and $2$: here, simply the multiset of its steps. (For trees, the steps will be the footprints of the pieces of the
tree, \cref{def:profile}, and only some arrangements of a profile will be trees.) Two facts make it the right object to work with.
Given its profile, the word is a uniform arrangement of its steps, so it can be built once, at the end, from the profile. And the
profile carries almost no information: it is determined by $N_2$, which fluctuates on a scale $\sqrt n$, so its entropy is
$O(\log n)$, against $\log_2F_{n+1}\sim n\log_2(1/\rho)$ bits for the word. Hence all the rejections of the sampler can be performed on the profile: the word is then drawn once, from its profile, by a word
sampler which is itself first-order entropic, so that it wastes only $o(n)$ random bits~\cite{Dur-ms}.

In the language of the symbolic method, a word is a $\textsc{Seq}$ of steps, but to decide
whether an attempt of leapfrogging succeeds we only need a $\textsc{MSet}$ (multiset) of steps: the total of a block of steps does not depend on
the order in which they come. The order matters at one place only, the first passage: the attempt stops at the first step whose
partial sum reaches $n$, and which step that is depends on the order. Profilised leapfrogging runs leapfrogging on multisets, and
reveals the order only where the first passage forces it to, and only in the form of multisets again.

\begin{figure}[ht]
\centering
\begin{tikzpicture}[yscale=0.62,xscale=0.83,font=\scriptsize,>=Stealth,
  conf/.style={fill=gray!35,draw=gray!60!black},
  chunk/.style={fill=blue!18,draw=blue!60!black},
  half/.style={fill=green!25,draw=green!45!black},
  disc/.style={pattern=north east lines,pattern color=gray,draw=gray}]
\draw[dashed,thick] (10,0.9) -- (10,-6.9) node[below] {$n$};
\draw[->,gray] (0,-6.9) -- (13.6,-6.9) node[right] {partial sum};
\foreach \y/\t in {0/{forward},-1.8/{split 1},-3.6/{split 2},-5.4/{end}} \node[anchor=east,font=\small] at (-0.15,\y) {\t};
\draw[conf] (0,-0.35) rectangle (5.6,0.35); \node at (2.8,0) {confirmed prefix $P$};
\draw[chunk] (5.6,-0.35) rectangle (13,0.35); \node at (9.3,0) {batch $B=(B_1,B_2)$};
\node[anchor=west,align=left] at (13.15,0) {crosses $n$:\\ $B$ is the chunk};
\draw[conf] (0,-2.15) rectangle (5.6,-1.45); \node at (2.8,-1.8) {$P$};
\draw[half] (5.6,-2.15) rectangle (9.2,-1.45); \node at (7.4,-1.8) {first half $D$};
\draw[chunk] (9.2,-2.15) rectangle (13,-1.45); \node at (11.4,-1.8) {rest};
\node[anchor=west,align=left] at (13.15,-1.8) {$|P|+|D|<n$:\\ $D$ joins $P$};
\draw[conf] (0,-3.95) rectangle (9.2,-3.25); \node at (4.6,-3.6) {$P$};
\draw[half] (9.2,-3.95) rectangle (11.1,-3.25); \node at (10.15,-3.6) {$D$};
\draw[disc] (11.1,-3.95) rectangle (13,-3.25); \node at (12.05,-3.6) {discarded};
\node[anchor=west,align=left] at (13.15,-3.6) {$|P|+|D|\ge n$:\\ $D$ is the chunk};
\draw[conf] (0,-5.75) rectangle (9.2,-5.05); \node at (4.6,-5.4) {$P$};
\draw[half] (9.2,-5.75) rectangle (10,-5.05); \node at (9.6,-5.4) {$C$};
\node[anchor=west,align=left] at (13.15,-5.4) {one step left:\\ success iff it ends on $n$};
\end{tikzpicture}
\caption{One attempt of profilised leapfrogging (\cref{alg:warmup}). Each bar is a block of consecutive steps of the walk, known only
through its profile; its length is the sum of its steps. The forward phase leaps by Poisson batches until a batch crosses $n$; the
rewinding phase cuts the crossing block in two by a hypergeometric split, and keeps the half that contains the first passage, until a
single step is left. Here the attempt succeeds.}
\label{fig:warmup}
\end{figure}
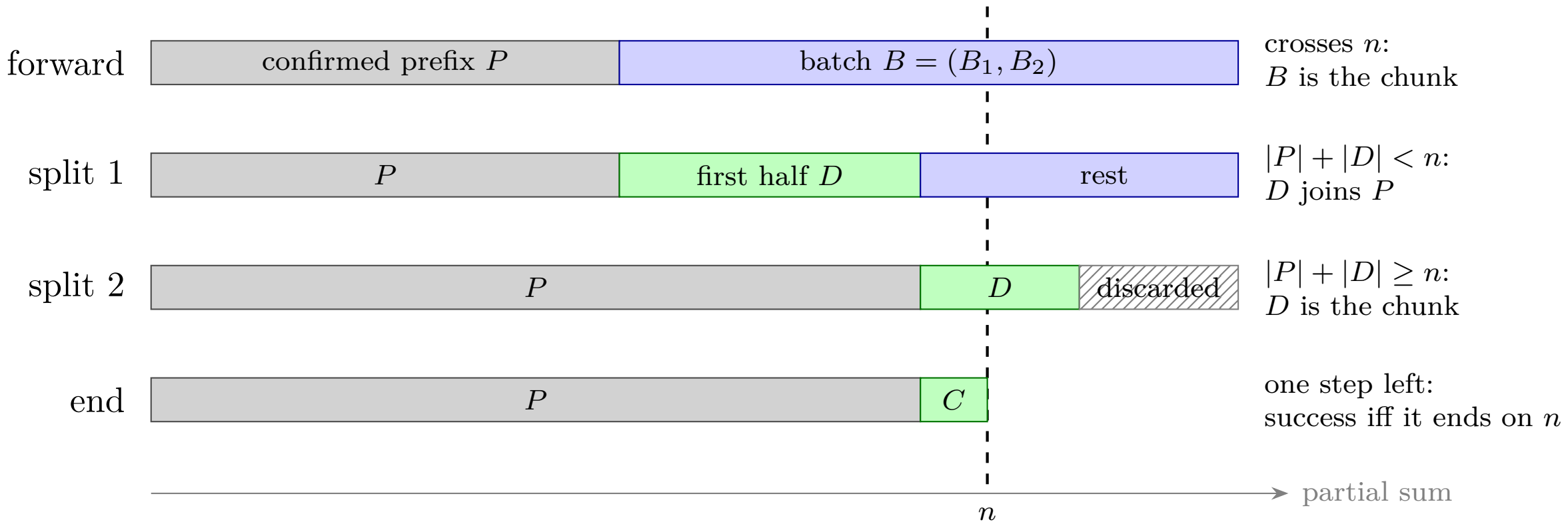

We now run the leapfrogging walk without ever writing it (\cref{alg:warmup,fig:warmup}).
The algorithm maintains the profile $P=(P_1,P_2)$ of a \emph{confirmed prefix}: a prefix of the walk whose total $|P|=P_1+2P_2$ is
below $n$, and whose order is never revealed. It moves in two phases.
\begin{itemize}[leftmargin=*]
\item In the forward phase, the walk leaps by Poisson batches. Drawing $L$ steps one by one costs $L$ random variables. But if the length $L$ of a
  batch is itself random, of law $\Poi(\lambda)$, then the numbers $B_1$ and $B_2$ of steps of size $1$ and $2$ in the batch are
  \emph{independent} Poisson variables, of parameters $\lambda\rho$ and $\lambda\rho^2$ (Poisson thinning, \cref{sec:batches}). So a
  batch of any length is drawn with \emph{two} random variables, as its profile $B=(B_1,B_2)$; its order is uniform given $B$, and
  is not drawn. If $|P|+|B|<n$, the whole batch ends below $n$, hence so does each of its prefixes (all steps are positive): the
  first passage is not in the batch, and $B$ joins the confirmed prefix, $P\gets P+B$, without its order. Otherwise the first passage
  is inside the batch, which becomes the \emph{chunk} $C\gets B$.
\item In the rewinding phase, the chunk is cut by hypergeometric splits. We know that the walk crosses $n$ somewhere inside the chunk, whose steps
  are in uniform order, but not where. Cut the chunk after its first $r$ steps, $r$ about half its length: in a uniformly shuffled
  block made of $C_1$ steps of size $1$ and $C_2$ of size $2$, the number $D_2$ of $2$'s among the first $r$ steps is
  hypergeometric (it is the number of $2$'s in $r$ draws without replacement from an urn with $C_1$ ones and $C_2$ twos), and, given
  $D_2$, both halves are again in uniform order (\cref{sec:batches}). So the cut costs \emph{one} random variable, and only reveals
  the profile $D=(r-D_2,D_2)$ of the first half. If $|P|+|D|\ge n$, the first passage is in the first half: it becomes the chunk, and
  the second half, which comes after the first passage, is discarded. Otherwise the first half joins the confirmed prefix, and the
  second half becomes the chunk. Repeat until the chunk is a single step: this is the step that crosses $n$.
\end{itemize}
The attempt succeeds if this last step lands exactly on $n$, that is, if $|P|+|C|=n$, and then $P+C$ is the profile of the word.

\begin{algorithm}[ht]
\caption{Profilised leapfrogging for Fibonacci words (one attempt)}\label{alg:warmup}
\begin{algorithmic}[1]
\State $P\gets(0,0)$ \Comment{profile of a prefix of total $|P|=P_1+2P_2<n$}
\Loop \Comment{forward: leap by Poisson batches}
  \State $\lambda\gets2(n-|P|)+2$; \ draw $B_1\sim\Poi(\lambda\rho)$, $B_2\sim\Poi(\lambda\rho^2)$
  \If{$|P|+|B|<n$} $P\gets P+B$ \textbf{else} $C\gets B$; \textbf{break} \EndIf
\EndLoop
\While{$C$ has at least two steps} \Comment{rewind: halve the block that crosses $n$}
  \State $r\gets\lfloor(C_1+C_2)/2\rfloor$; \ $D_2\gets\Hyp(C_1+C_2,\,C_2,\,r)$, \ $D_1\gets r-D_2$
  \If{$|P|+|D|\ge n$} $C\gets D$ \textbf{else} $P\gets P+D$, \ $C\gets C-D$ \EndIf
\EndWhile
\State \textbf{if} $|P|+|C|=n$ \textbf{return} the profile $P+C$, \textbf{else} \textsc{Fail}
\end{algorithmic}
\end{algorithm}

At every moment, $P$ is the profile of a prefix of the leapfrogging walk that stays below $n$, and
$C$ the profile of the next block, which contains the first passage above $n$. When $C$ is a
single step, $P+C$ is exactly the profile of the word produced by leapfrogging
(\cref{thm:unveil}). A batch has on average $2(n-|P|)+2$ steps, so it crosses $n$ with
probability at least $3/4$, and the rewinding phase has $O(\log n)$ rounds: the profile is
sampled in polylogarithmic expected time, against $\Theta(n)$ for leapfrogging. The word is then
obtained in linear time by a uniform arrangement of the profile, with the word
sampler of~\cite{Dur-ms}. And since the rejections only consume the $o(n)$ bits spent on the
profile, the sampler uses $H+o(H)$ random bits, where $H=\log_2F_{n+1}$ is the entropy of the
target: by the chain rule, $H=H(\text{profile})+\E\log_2\binom{N_1+N_2}{N_2}$, and the second
term is exactly what the word sampler spends. \emph{This is the whole paper in miniature}: every rejection runs on a summary that
carries $o(n)$ bits, and the $\Theta(n)$ bits of the object are spent once, without rejection.

A profile is a structural summary of the object, but the structural decomposition that defines it is not unique. For Fibonacci
words there is an obvious one; for trees, the profile depends on how the tree is cut into pieces, for instance on the type chosen as
anchor in each critical component (\cref{sec:profiles}), and different decompositions give different, equally valid profiles; we
choose one for our sampling needs. What makes a profile good is that, given it, the object is a uniformly arranged sequence of independent pieces. A good
profile thus decomposes a random structure into a small, complicated object, which carries the dependencies and the rejections,
and noise, here a uniform word with prescribed letter counts, which is simple to sample and to study. We believe that this
decomposition is useful beyond sampling: it says what, in a large random structure, is really random structure and what is mere
noise, and in this sense efficient sampling and the understanding of random structures go together.

\subsection{From Fibonacci words to trees: three obstacles, three ideas}\label{sec:obstacles}

The warm-up sampled a \emph{word}: a sequence of independent steps, whose only constraint is its total size. A tree is more
constrained, and this subsection explains what changes when the object to sample is a tree rather than a word. There are three
differences, each of which gives one part of the paper: not every arrangement of the pieces of a tree is a tree; the size is shared in
different ways by different kinds of components; and with several critical components, the size can go into several places.

A specification defines a \emph{dependency graph} on its types: $\alpha\to\beta$ when a
node of type $\alpha$ can have a child of type $\beta$. Its strongly connected components (SCCs) form a DAG. We place ourselves at the
dominant singularity $\rho$ of the system, that is, the radius of convergence of its generating functions, the smallest of the
singularities of its components. At $\rho$, each SCC is a branching process on its own, which is either subcritical (its trees are
small) or \emph{critical}; none is supercritical, since $\rho$ is the first point at which some component becomes critical
(\cref{thm:classification}(1)). It is the critical SCCs that carry the size of a large object, and the way they are arranged in the DAG determines
the singularity of the generating function~\cite{BD15}. A critical SCC is \emph{nonlinear} if a node can have two children in it,
like binary trees, and \emph{linear} otherwise, like the sequences of the warm-up. Three things change when going from words to trees.

First, we see a tree as an excursion. Cut at the nodes of one type, a tree becomes a sequence of small pieces; recording, for each
piece, its number of atoms and its number of children of that type gives a two-dimensional walk, and the arrangements of the pieces
that are trees are exactly the excursions of this walk. Three tools deal with this constraint: the cyclic lemma turns any arrangement
into an excursion by a rotation, at the explicit price $1/|P|$; Sportiello's diagonal reduction aims the walk at a line rather than at
a point; and \emph{unveiling} finds the first passage across this line without writing the walk. Together they give the case of one
critical component (\cref{sec:profiles,sec:unveil,sec:onecomp}).

Second, in a large random object, the size is not shared in the same way by all the critical components: how it is split depends on
the nature of their singularity. A nonlinear critical component has a square-root singularity, and the weight of one of its trees of
size $m$ decays like $m^{-3/2}$: in a forest of such trees, a few large trees carry most of the size. A linear critical component has a
polar singularity, and the weight of its trees is flat in $m$, as for Fibonacci words: several such trees share the size uniformly.
This is why our primitives depend on the kind of the component: each kind gets two of them, \emph{dock} a part on an imposed size, or
draw it \emph{free} (\cref{sec:onecomp,sec:iteration}).

\begin{figure}[ht]
\centering
\begin{tikzpicture}[
  scc/.style={ellipse,draw,thick,minimum width=13mm,minimum height=7mm,font=\small},
  sink/.style={scc,fill=blue!12}, nsink/.style={scc,fill=green!10}, >={Stealth[length=2.2mm]}]
\node[draw,dashed,rounded corners,font=\scriptsize,align=center] (cap) at (0,4.2) {root\\ subcritical part};
\node[nsink] (T) at (0,3.0) {$\cD_1$};
\node[nsink] (D) at (-2,1.5) {$\cD_2$};
\node[sink] (Cp) at (2,1.5) {$\cS_3$};
\node[sink] (C) at (-3.2,0) {$\cS_1$};
\node[sink] (Cpp) at (-0.8,0) {$\cS_2$};
\draw[->] (cap) -- (T); \draw[->,thick] (T) -- (D); \draw[->] (T) -- (Cp);
\draw[->,thick] (D) -- (C); \draw[->,thick] (D) -- (Cpp);
\node[font=\scriptsize,anchor=west] at (0.55,3.0) {depth 1: $O(1)$ roots, $\approx n^{1/4}$ atoms};
\node[font=\scriptsize,anchor=east] at (-2.75,1.55) {depth 2: $\approx n^{1/4}$ roots, $\approx n^{1/2}$ atoms};
\node[font=\scriptsize,align=left,anchor=west] at (2.75,1.5) {shallow sink: $\approx n^{1/4}$ roots,\\ macroscopic w.p.\ $\approx n^{-1/4}$};
\node[font=\scriptsize,align=center] at (-2.0,-0.85) {deepest sinks: $\approx n^{1/2}$ roots each, $\Theta(n)$ atoms each};
\end{tikzpicture}
\caption{A DAG of critical components with $H=3$ and the typical scales of a large object. Green: top components, in the
frame. Blue: sinks, which are the slots. Heuristically, $\rho^nZ_n\asymp n^{-9/8}$ here (\cref{rem:alpha}).}
\label{fig:dag}
\end{figure}
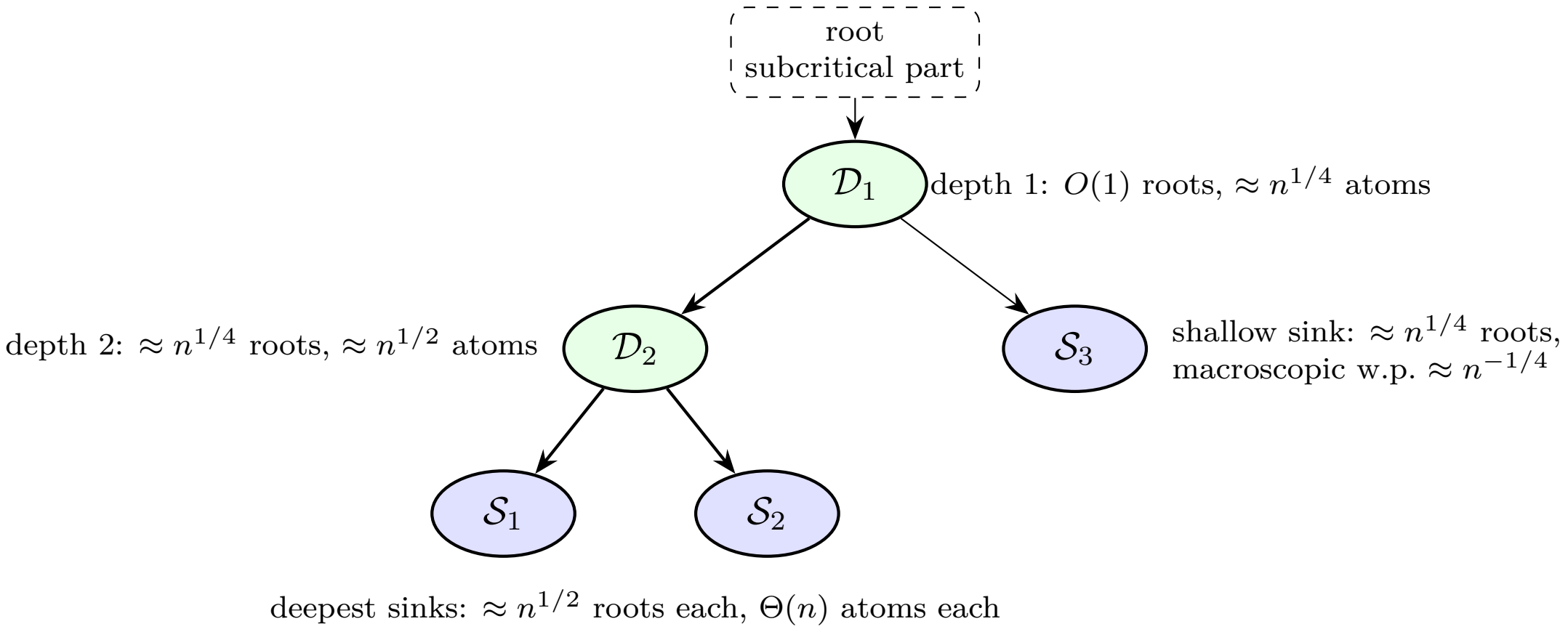

Finally, with several critical components, the size can hide in several places: it is shared between forests of several nonlinear
sinks, or between several linear trees, and no part is guaranteed to receive it (\cref{fig:dag}). The sampler \emph{marks} one part at
random, docks it on the size left by the others, which are drawn free, and removes the bias of the choice by one coin
(\cref{sec:iteration}). Which parts can carry the size is decided by a classification of the critical components
(\cref{thm:classification}): forests of nonlinear sinks, or trees of linear \emph{polar} components (\cref{sec:instances}).

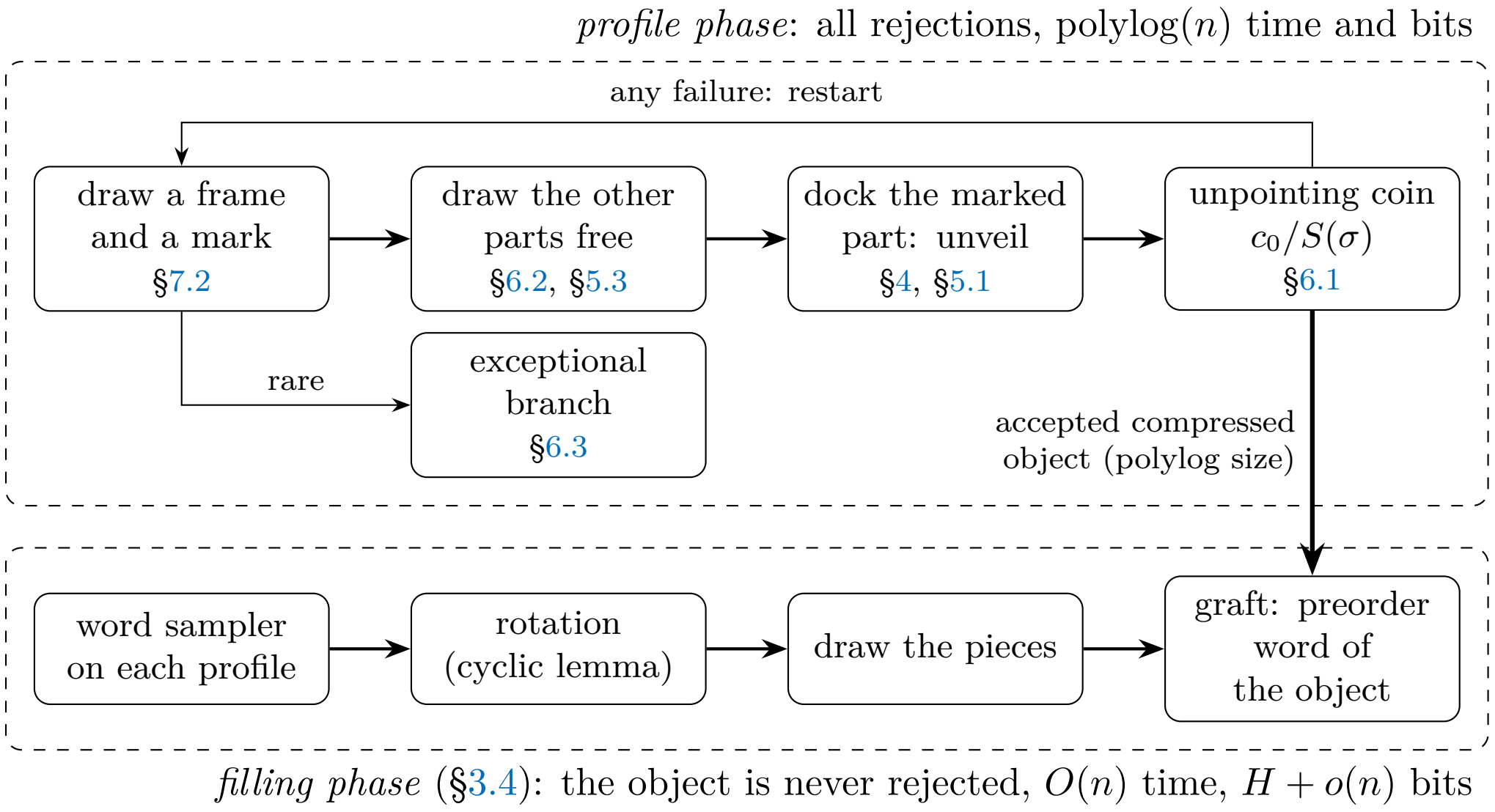
\begin{figure}[ht]
\centering
\begin{tikzpicture}[>=Stealth,font=\footnotesize,
  box/.style={draw,rounded corners,align=center,minimum height=10mm,text width=24mm,fill=white},
  ph/.style={draw,dashed,rounded corners,inner sep=2.5mm}]
\node[box] (f) at (0,0) {draw a frame\\and a mark\\{\scriptsize\S\ref{sec:frame}}};
\node[box] (fr) at (3.4,0) {draw the other\\parts free\\{\scriptsize\S\ref{sec:freeforest}, \S\ref{sec:linear}}};
\node[box] (d) at (6.8,0) {dock the marked\\part: unveil\\{\scriptsize\S\ref{sec:unveil}, \S\ref{sec:docknl}}};
\node[box] (c) at (10.2,0) {unpointing coin\\$c_0/S(\sigma)$\\{\scriptsize\S\ref{sec:generic}}};
\draw[->,thick] (f) -- (fr); \draw[->,thick] (fr) -- (d); \draw[->,thick] (d) -- (c);
\draw[->] (c.north) -- ++(0,0.4) coordinate (t1) -| node[pos=0.25,above,font=\scriptsize] {any failure: restart} (f.north);
\node[box,minimum height=7mm] (e) at (3.4,-1.5) {exceptional branch\\{\scriptsize\S\ref{sec:exceptional}}};
\draw[->] (f.south) |- node[pos=0.75,above,font=\scriptsize] {rare} (e.west);
\coordinate (t2) at ($(t1)+(0,0.3)$);
\node[ph,fit=(f)(fr)(d)(c)(e)(t2)] (P) {};
\node[anchor=south east,font=\small] at (P.north east) {\emph{profile phase}: all rejections, $\polylog(n)$ time and bits};
\node[box] (s) at (0,-3.7) {word sampler\\on each profile};
\node[box] (r) at (3.4,-3.7) {rotation\\(cyclic lemma)};
\node[box] (p) at (6.8,-3.7) {draw the pieces};
\node[box] (w) at (10.2,-3.7) {graft: preorder\\word of the object};
\draw[->,thick] (s) -- (r); \draw[->,thick] (r) -- (p); \draw[->,thick] (p) -- (w);
\node[ph,fit=(s)(r)(p)(w)] (F) {};
\node[anchor=north east,font=\small] at (F.south east) {\emph{filling phase} (\S\ref{sec:fill}): the object is never rejected, $O(n)$ time, $\Hent+o(n)$ bits};
\draw[->,very thick] (c.south) -- node[left,font=\scriptsize,align=right] {accepted compressed\\object (polylog size)} (w.north);
\end{tikzpicture}
\caption{The complete sampler (\cref{alg:sampler}), with the section where each step is defined. With a single critical
component, the frame is trivial and the iteration reduces to docking (\cref{sec:onecomp}).}
\label{fig:pipeline}
\end{figure}

\Cref{fig:pipeline} shows the resulting algorithm. All the rejections happen in the profile phase, on objects of
polylogarithmic size; the filling phase expands the accepted profile into the object, once.

\subsection{Contributions}\label{sec:contrib}

\begin{enumerate}[leftmargin=*,label=(C\arabic*)]
\item We sample exactly the first passage of an i.i.d.\ walk across a line, and the profile of the walk up to it, in
  $O(\log\log n)$ expected rounds, without writing the walk (unveiling, \cref{sec:unveil}).
\item Building on Sportiello's algorithm~\cite{Spo21}, we sample the objects of a specification with one critical component with a
  profile phase of cost $\polylog(n)$ and an entropic number of random bits (\cref{thm:single}); the profile carries $O(\log^3n)$ bits
  (\cref{prop:Hprofile}). We also use the exact normaliser of the tilted proposal (\cref{rem:normaliser}).
\item We classify the critical components: where infinite values sit at $\rho$, and how linear and nonlinear critical components can
  be arranged (\cref{thm:classification}). The analytic facts behind this classification are implicit in~\cite{BD15}.
\item We give one generic iteration, \emph{mark, dock, unpoint}, whose exactness is proved once, and its two instances, marking sink
  anchors and marking polar trees, with a tilted frame when the frame is itself critical (\cref{sec:iteration,sec:instances}).
\item The complete sampler is exact for every well-founded specification, and runs in linear time, with a polylogarithmic profile
  phase and an entropic number of random bits, for the principal sizes (\cref{thm:complete}). The polynomial factors cancel for every
  arrangement of the critical components, whatever the exponent of the coefficients.
\end{enumerate}
All these statements are proved.

A Python implementation of the sampler is publicly available\footnote{\url{https://github.com/FrancisDurand/Entropic_Galton_Watson}}. It covers one
critical component (\cref{sec:onecomp}) and parallel nonlinear sinks (\cref{sec:sinkmark}, without top component), and it is exact:
every random decision compares lazily revealed random bits with certified balls computed with Arb~\cite{Joh17}, and the
arrangements of the filling phase are drawn by the word sampler of~\cite{Dur-ms}. On a laptop, it samples the profile of a uniform
object of size $10^{100}$ of the running example (\cref{ex:running}) in a few seconds; the object itself could of course not be
written.

The paper is organised as follows. \Cref{sec:setting} gives the definitions and the classification. \Cref{sec:profiles} cuts trees into pieces and
defines profiles. \Cref{sec:unveil} samples first passages. \Cref{sec:onecomp} treats one critical component. \Cref{sec:iteration}
assembles the primitives into the generic iteration, and \cref{sec:instances} instantiates it in the two regimes.
\Cref{sec:runtime} proves the running time and states the complete sampler. The technical proofs are in the appendices: the
classification (\cref{app:classification}), the cost model (\cref{app:model}), the tail estimates (\cref{app:tails}), the
quantitative subcriticality of the frame (\cref{app:Q}) and the frame forests (\cref{app:B}). The ideas from which the
algorithms are built are stated in boxes ``Design tool''.

\section{Preliminaries}\label{sec:setting}

This section collects the definitions used throughout: the objects and the distribution to be sampled
(\cref{sec:systems,sec:measures}), the components of the dependency graph and the four kinds of critical
components (\cref{sec:scc,sec:classification}), the cost model (\cref{sec:model}) and entropic sampling
(\cref{sec:entropy}). The proof of the classification (\cref{thm:classification}) is elementary but long, and is given in
\cref{app:classification}; the details of the cost model are in \cref{app:model}. A reader who knows Boltzmann samplers can read \cref{def:kinds}, the
statement of \cref{thm:classification} and \cref{rem:regimes}, and move on to \cref{sec:profiles}.

\subsection{Context-free specifications}\label{sec:systems}

We work with combinatorial classes in the sense of Flajolet and Sedgewick~\cite{FS09}, built
from an atom $\mathcal Z$ of size~$1$. Let $\cC$ be a finite set of
\emph{types}, and consider a polynomial specification
\begin{equation}\label{eq:spec}
  \mathcal Y_\alpha=\sum_{(h,\vk)\in\cP_\alpha}\varphi^{(\alpha)}_{h;\vk}\;
  \mathcal Z^{h}\times\prod_{\beta\in\cC}\mathcal Y_\beta^{k_\beta},
  \qquad \alpha\in\cC,
\end{equation}
where each $\cP_\alpha\subset\N\times\N^{\cC}$ is finite and the weights
$\varphi^{(\alpha)}_{h;\vk}$ are positive. At the level of generating functions,
\begin{equation}\label{eq:system}
  Y_\alpha(z)=\Phi_\alpha\big(z,(Y_\beta(z))_{\beta\in\cC}\big),\qquad
  \Phi_\alpha(z,\vy)=\sum_{(h,\vk)\in\cP_\alpha}\varphi^{(\alpha)}_{h;\vk}\,z^h\,\vy^{\vk},
  \qquad \vy^{\vk}=\prod_{\beta\in\cC}y_\beta^{k_\beta}.
\end{equation}
These are the context-free specifications of~\cite[\S I.6 and \S VII.6]{FS09}
(see also~\cite[eqs.~(14)--(16)]{Spo21}). Each term of~\eqref{eq:spec} is a \emph{production} of
type $\alpha$.

\begin{definition}[Objects, size, weight]\label{def:trees}
An \emph{object of type $\alpha$} is a finite plane tree whose root has type $\alpha$, and in
which every node $u$ of type $\gamma$ carries a production $(h,\vk)\in\cP_\gamma$ and has, in
this order, $h$ atoms (leaves of size $1$), then, for each type $\beta$ in a fixed order, $k_\beta$
children of type $\beta$, each child being itself an object of its type. The \emph{size} $|T|$ is
the number of atoms, and the \emph{weight} $W(T)$ is the product of the weights of the productions
of the nodes. We write $\cT_\alpha$ for the objects of type $\alpha$, $\cT_{\alpha,n}$ for those
of size $n$, so that $Y_\alpha(z)=\sum_{T\in\cT_\alpha}W(T)z^{|T|}$.
\end{definition}

The objects of \cref{def:trees} are the derivation trees of the specification; we call them
\emph{context-free trees}, or simply objects. The elements of $\cC$ are called \emph{types}, as for multitype Galton--Watson
trees (see \cref{sec:measures}): a node has a type, and carries a production of its type. One type $\rt\in\cC$ is the \emph{root type}
(below). In \cref{sec:frame}, the pieces of the frame are grouped into \emph{sorts}, to avoid any confusion with the types of
the nodes.

A polynomial specification does not always define a class:
$Y=z+Y$ has infinitely many derivation trees of size $1$, and $Y=Y$ defines nothing. Following
Pivoteau, Salvy and Soria~\cite{PSS12}, we exclude these situations.

\begin{hypothesis}[Well-foundedness {\cite[Def.~5.3]{PSS12}}]\label{hyp:wf}
The iteration $\vY^{[0]}=\mathbf 0$, $\vY^{[k+1]}=\Phi\big(z,\vY^{[k]}\big)$ converges in the sense of
formal power series, and its limit has no zero coordinate.
\end{hypothesis}

The $k$-th iterate $Y^{[k]}_\alpha$ is the generating function of the objects of type $\alpha$
of height less than $k$ (a single node has height $0$): by induction on $k$, an object of height less than $k+1$ is a root
production whose children have height less than $k$; this is the interpretation of the simple iteration given
in~\cite[\S6.4]{PSS12}, where ``the $H$-rooted trees are produced by increasing height''. Since the weights are positive,
\cref{hyp:wf} says exactly that each $\cT_{\alpha,n}$ is finite and each $\cT_\alpha$ is non-empty;
it can be decided algorithmically~\cite[Thm.~5.5]{PSS12}. Objects of size~$0$ are allowed.

As in~\cite[Note~I.54]{FS09} and~\cite{Spo21}, we sample from
$\mathcal Y:=\mathcal Y_{\rt}$ for a fixed \emph{root type} $\rt\in\cC$, with $Y:=Y_{\rt}$ and $Z_n=\sum_{T\in\cT_{\rt,n}}W(T)$.
Without loss of generality every type is reachable from $\rt$.

\begin{hypothesis}\label{hyp:infinite}
The set $\cN=\{n\ge0: Z_n>0\}$ of \emph{admissible sizes} is infinite.
\end{hypothesis}

Under \cref{hyp:wf,hyp:infinite}, $Y$ is algebraic and not a polynomial, so its radius of
convergence $\rho$ satisfies $0<\rho<\infty$ (\cref{rem:rhopositive}).

\begin{example}[Running example]\label{ex:running}
Take two types, the root type $\rt=A$ and $B$, and
$\mathcal Y_A=\mathcal Z\times\mathcal Y_B+\mathcal Z\times\mathcal Y_A^2$,
$\mathcal Y_B=1+\mathcal Z\times\mathcal Y_B$. An object of type $B$ is a chain of $j\ge0$ nodes
carrying $\mathcal Z\times\mathcal Y_B$, ended by a node carrying $1$; it has size $j$.
\end{example}

A positive integer weight $\varphi$ usually stands for $\varphi$
distinct productions with the same shape. A uniform object of size $n$ is then obtained by
drawing the derivation tree with probability proportional to $W$, and then, independently at
each node, one of the $\varphi$ variants of its production. The variants play no role in the size,
and are drawn at the very end.

Finally, the \emph{preorder word} $\word(T)$ of an object is the sequence of
the productions of its nodes in preorder. It determines $T$ ({\L}ukasiewicz decoding: the first
letter gives the production of the root, hence the types of its children, whose subtrees are
then decoded from left to right). Under \cref{hyp:wf} an object has $O(|T|+1)$ nodes: a long
chain of nodes adding no atom would repeat a type and could be pumped, contradicting the
finiteness of $\cT_{\alpha,n}$.

\subsection{Admissible sizes and periodicity}\label{sec:periodicity}

Banderier and Drmota~\cite{BD15} describe the possible asymptotic forms of the coefficients $Z_n$. The matrix $J(0)$ is nilpotent (\cref{lem:nilpotent}), so
$I-J(0)$ is invertible; after the shift $\vy\mapsto\vy-\vY(0)$ and the substitution of the types whose generating
functions are polynomials, the system is \emph{analytically well-defined} in the sense of~\cite[Def.~5.1]{BD15}
(this reduction is the one described in~\cite[\S5.1]{BD15}, just before Lemma~5.2). Theorem~6.3 of~\cite{BD15} then
applies to every generating function of the system that is not a polynomial. It states~\cite[Thms.~4.2 and~6.3]{BD15} that
there is an integer $p\ge1$ such that, for each residue class $r$ modulo $p$, either $Z_n=0$ for all large $n\equiv r$, or
\begin{equation}\label{eq:BD}
\begin{gathered}
  Z_n\sim C_rn^{\alpha_r}\rho_r^{-n}\qquad(n\to\infty,\ n\equiv r\bmod p),\\
  \alpha_r\in\{-1-2^{-k}:k\ge1\}\cup\{m2^{-k}-1:m\ge1,\ k\ge0\},
\end{gathered}
\end{equation}
with $C_r>0$ and $\rho_r\ge\rho$; in particular $\alpha_r\ge-3/2$. An irreducible system gives $\alpha_r=-3/2$ (the Drmota--Lalley--Woods
theorem~\cite{Drm97}) or $\alpha_r=0$ (a simple pole); the other exponents come from reducible systems, and our running-time analysis
must handle all of them. Here $\rho_r\ge\rho$ because $\rho$ is the radius of convergence of $Y$, and $\rho_r=\rho$ for at least one class. We
call a class \emph{dominant} if it is not eventually empty and $\rho_r=\rho$, and write $\cN_\rho$ for the set of
admissible sizes that lie in a dominant class. Let $\alpha_{\max}$ be the largest exponent $\alpha_r$ of a dominant class. A
class is \emph{principal} if it is dominant and $\alpha_r=\alpha_{\max}$: along it, $\rho^nZ_n\asymp n^{\alpha_{\max}}$, the
largest possible order. We write $\cN_\ast\subseteq\cN_\rho$ for the admissible sizes in principal classes.

\begin{hypothesis}[Principal sizes]\label{hyp:principal}
The target size $n$ lies in $\cN_\ast$.
\end{hypothesis}

Exactness never uses \cref{hyp:principal}; the running-time statements do. For instance, for
$\mathcal Y_{\rt}=\mathcal A+\mathcal B$, $\mathcal A=1+9\mathcal Z^2\mathcal A$, $\mathcal B=1+8\mathcal Z^3\mathcal B$ (the example
of~\cite[proof of Thm.~4.2]{BD15}), $\rho=1/3$ and the principal sizes are the even ones; the sizes $n\equiv3\bmod6$ only come
from $\mathcal B$, and on them $\rho^nZ_n$ decays exponentially. With one nonlinear critical component containing the root type, every
admissible size is principal (\cref{lem:dominant}).

\Cref{hyp:principal} is not a real restriction: the objects whose size lies in a
given residue class are generated by a refined specification of the same kind, for which every large size is principal
(\cref{app:reduction}). A sampler for a non-principal class is the sampler of this paper applied to that specification.

\begin{lemma}[From windows to principal sizes]\label{lem:window}
Let $P$ be a multiple of $p$ and $\beta\in\R$. If $\sum_{n'=n}^{n+P-1}\rho^{n'}Z_{n'}\ge c\,n^\beta$ for all large $n$, then
$\rho^nZ_n\ge c'n^\beta$ for all large $n\in\cN_\ast$, for some $c'>0$.
\end{lemma}

\begin{proof}
A window of $P$ consecutive sizes contains $P/p$ sizes of each class. By~\eqref{eq:BD}, the classes that are not dominant contribute
an exponentially small amount, and the dominant ones at most $Cn^{\alpha_{\max}}$ each; so $\alpha_{\max}\ge\beta$. Along a principal class,
$\rho^nZ_n\sim C_rn^{\alpha_{\max}}\ge c'n^\beta$.
\end{proof}

This lemma is how periodicity is handled in the running-time analysis: lower bounds on $\rho^nZ_n$ are proved for sums over windows
of sizes, where no arithmetic constraint appears, and transferred to the principal sizes.

\subsection{The distribution to be sampled}\label{sec:measures}

\begin{definition}[Canonical measure]\label{def:canonical}
For $n\in\cN$, the \emph{canonical measure} of size $n$ is $\mu_n(T)=W(T)/Z_n$ on $\cT_{\rt,n}$.
\end{definition}

For $0<x\le\rho$ such that $Y(x)<\infty$, the \emph{Boltzmann
sampler} $\Gamma\mathcal Y(x)$ of~\cite{DFLS04} outputs $T\in\cT_{\rt}$ with probability
$\Prob_x(T)=W(T)x^{|T|}/Y(x)$. It is the recursive procedure in which a node of type $\alpha$
chooses the production $(h,\vk)$ with probability
\[\varphi^{(\alpha)}_{h;\vk}\,x^h\prod_\beta Y_\beta(x)^{k_\beta}\big/Y_\alpha(x),\]
and calls itself
independently on each child. Conditioning on the size removes the parameter:
$\Prob_x(\,\cdot\mid|T|=n)=\mu_n$. In probabilistic terms, $\Gamma\mathcal Y(x)$ generates a
multitype Galton--Watson tree, whose types are those of the specification, and $\mu_n$ is its law conditioned on
having $n$ atoms: sampling $\mu_n$ is sampling a context-free tree of exact size $n$.

Throughout the paper we manipulate weights of the form
$\rho^{|T|}W(T)$, summed over sets of objects, and never normalise them. They are probabilities
of the critical Boltzmann sampler times $Y(\rho)$ when $Y(\rho)<\infty$; when some values are
infinite at $\rho$ (\cref{sec:classification}) the critical sampler does not exist, but the
unnormalised weights still make sense, and the algorithms never need a normaliser.

\subsection{Dependency graph and strongly connected components}\label{sec:scc}

The \emph{dependency graph} $G$ has vertex set $\cC$ and an arc $\alpha\to\beta$ whenever $y_\beta$
occurs in $\Phi_\alpha$. Its strongly connected components (SCCs) partition $\cC$, and contracting
them gives an acyclic graph. An SCC $C$ is \emph{nonlinear} if some production of a type of $C$
has at least two children (with multiplicity) with types in $C$, and \emph{linear} otherwise. A
production of a type of $C$ is \emph{recursive} if it has a child with type in $C$, and an
\emph{exit} otherwise; $C$ is \emph{trivial} if it has no recursive production.

For $0<z<\rho$, let $J(z)=\big(\partial\Phi_\alpha/\partial y_\beta\,(z,\vY(z))\big)_{\alpha,\beta}$ be the
Jacobian matrix, $J_C(z)$ its diagonal block on an SCC $C$, $\lambda_C(z)$ the spectral radius of
$J_C(z)$, and $\lambda_C=\lim_{z\uparrow\rho}\lambda_C(z)$ (this limit exists, \cref{thm:classification}). We
call $C$ \emph{critical} if $\lambda_C=1$ and \emph{subcritical} if $\lambda_C<1$. Up to conjugation
by $\operatorname{diag}(\vY(z))$, $J(z)$ is the matrix of mean numbers of children of each type in
$\Gamma\mathcal Y(z)$: these are the usual notions of criticality of branching processes.

\begin{example}[Running example, continued]\label{ex:running2}
In \cref{ex:running}, $Y_B=1/(1-z)$ and $Y_A=\frac{z}{1-z}+zY_A^2$, whose radius is the root of
$4z^2=1-z$, $\rho=\frac{\sqrt{17}-1}{8}\approx0.39$, with $Y_A(\rho)=\frac1{2\rho}$. Then
$\lambda_{\{A\}}=2\rho Y_A(\rho)=1$ and $\lambda_{\{B\}}=\rho<1$: $\{A\}$ is critical, $\{B\}$ is
subcritical.
\end{example}

\subsection{Classification of the critical components}\label{sec:classification}

The algorithms depend on where the critical components sit and on whether they are linear. This
subsection states what is possible; the proofs are in \cref{app:classification}.

We first explain where infinite values can enter a component. For $z<\rho$, the Boltzmann sampler $\Gamma\mathcal Y(z)$ is a multitype branching
process whose mean offspring matrix is $J(z)$ (up to a diagonal conjugation); it produces finite objects, so it is subcritical. As
$z\uparrow\rho$, some values $Y_\beta(z)$ may tend to infinity, but the entries of a diagonal block $J_C(z)$ stay bounded: otherwise the
process would become supercritical before $\rho$ (\cref{thm:classification}(1)). Now, for $\alpha,\beta\in C$, the entry
$\partial\Phi_\alpha/\partial y_\beta$ is a sum over the productions of $\alpha$ that have a child of type $\beta$, and each term contains, as
factors, the values of the \emph{other} children of the production. So, in a production with a child in $C$ (a \emph{recursive}
production), every other child has a finite value at $\rho$: a type with an infinite value can only occur in the productions without
child in $C$ (the \emph{exits}). In particular, a nonlinear component, which has a production with two children in $C$, has finite
values itself. For instance, take $L=z/(1-2z)$, infinite at $\frac12$, and $N=z+zN^2+zL$. The type $L$ only occurs in an exit of
$\{N\}$, but if $\{N\}$ reached $z=\frac12$, its own value would be infinite and so would be its entry $2zN$; hence $N$ becomes
singular first, at $z_1\approx0.344<\frac12$, and $\{L\}$ is subcritical at the true radius. With the linear $C=2zC+L$ instead, $Y_L$ only
occurs in an exit, and $C$ and $L$ are critical together, at $\frac12$.

\begin{definition}[Four kinds of critical components]\label{def:kinds}
A critical component $C$ is
\begin{itemize}[nosep]
\item a \emph{nonlinear sink} if it is nonlinear and reaches no other critical component;
\item a \emph{nonlinear top component} if it is nonlinear and reaches another critical component;
\item \emph{polar} if it is linear and no recursive production of a type of $C$ contains a
  type outside $C$ that reaches a critical component;
\item a \emph{linear top component} if it is linear and some recursive production of a type of
  $C$ contains a type outside $C$ that reaches a critical component.
\end{itemize}
\end{definition}

A type outside $C$ occurring in a production of a type of $C$ cannot reach $C$, so ``reaches a
critical component'' means ``reaches another one''. The four kinds are disjoint and cover all
critical components. For instance, binary trees $Y=z+zY^2$ form one nonlinear sink; the Fibonacci words of
\cref{sec:warmup}, $C=1+(z+z^2)C$, form one polar component; and $C=z+2zNC$ with $N=z+zN^2$, a chain of nodes each
carrying a binary tree, has the linear top component $\{C\}$ above the nonlinear sink $\{N\}$, both critical at $\rho=\frac12$ (since
$N(\frac12)=1$, $\lambda_{\{N\}}=2\rho N(\rho)=1$ and $\lambda_{\{C\}}=2\rho N(\rho)=1$; see also \cref{rem:linearsqrt}).

\begin{proposition}[Classification]\label{thm:classification}
Assume \cref{hyp:wf,hyp:infinite}.
\begin{enumerate}[label=(\arabic*)]
\item For $0\le z<\rho$, $\rho(J(z))<1$. Every SCC has a finite limit block
  $J_C(\rho)=\lim_{z\uparrow\rho}J_C(z)$ and $\lambda_C\le1$; at least one SCC is critical.
\item $Y_\alpha(\rho)=\infty$ if and only if $\alpha$ reaches a linear critical
  component. Infinite values only enter a component through its exits.
\item The Jacobian block of a polar component only involves types that
  reach no critical component, and extends analytically to a neighbourhood of $\rho$.
\item A nonlinear component reaches no linear critical component; every
  component that reaches a linear critical component is linear (possibly trivial) and uses such
  types only in its exits. Every object has at most $d:=a^h$ maximal connected sets of nodes
  whose types belong to polar components, where $a\ge2$ bounds the number of children of a
  production and $h$ is the number of SCCs.
\end{enumerate}
\end{proposition}

So the linear critical components lie on a \emph{corridor} leading from the root, and the
nonlinear critical components form a DAG below it.

Part~(1) is the classical fact that a least fixed point is never supercritical~\cite{EY09}. The analytic content of (2)
and of the first part of (4) is contained in the case analysis of the proof of~\cite[Thm.~5.3]{BD15} (\S5.4 there, Cases~1--3): an
affine component whose singularity depends on its inputs (in our terms, a linear component whose recursive productions contain types
of other components), and a non-affine one, can only meet an input at its own singularity if this input has a square-root singularity,
that is, a finite value. Banderier and Drmota phrase this in terms of the singular expansions of the solutions, not of where infinite
values sit, and do not single out the four kinds of \cref{def:kinds}; the formulation, the four kinds and the bound $d$ in (4) are
ours. Addario-Berry, Beltran, Stufler and Th\'evenin~\cite{ABST25} treat a single critical component with subcritical components
attached, that is, case~(i) of \cref{cor:trichotomy} with one sink. The proof in \cref{app:classification} is self-contained.

\begin{corollary}[Trichotomy]\label{cor:trichotomy}
Under \cref{hyp:wf,hyp:infinite}, exactly one of the following holds.
\begin{enumerate}[nosep,label=(\roman*)]
\item Every critical component is a nonlinear sink. All values are finite at $\rho$.
\item There is no polar component, and some critical component is a top component.
\item Some critical component is polar.
\end{enumerate}
\end{corollary}

The algorithms of \cref{sec:instances} are stated under the corresponding hypotheses.

\begin{hypothesis}[Parallel sinks]\label{hyp:parallel}
Every critical component is a nonlinear sink.
\end{hypothesis}
\begin{hypothesis}[Critical DAG]\label{hyp:dag}
No critical component is polar.
\end{hypothesis}
\begin{hypothesis}[Polar component]\label{hyp:polar}
Some critical component is polar.
\end{hypothesis}

\Cref{hyp:dag} contains \cref{hyp:parallel}. The special case of \cref{hyp:parallel} in which
the root type lies in the only critical component is the case treated by Sportiello~\cite{Spo21}
(there, the specification is moreover irreducible).

\begin{remark}[Two regimes]\label{rem:regimes}
Generically, only the components with the smallest singularity are critical at $\rho$, and they are
all nonlinear sinks, or all polar. In the first case the values are finite, the singularity is a
square root, and $\rho^nZ_n$ decays polynomially: the size of a large object goes into the
\emph{forests of the nonlinear sinks}. In the second case the values are infinite at $\rho$, the
singularity is a pole, and $\rho^nZ_n$ is bounded below (it is of order $n^{d-1}$ for a pole of order $d$, when an object can carry $d$ polar
trees): the size goes into the \emph{trees of the polar components}. The exponents of~\cite{BD15} other than $-\frac32$ and the integers,
namely $-1-2^{-k}$ with $k\ge2$ and the non-integer $m2^{-k}-1$, require top components, hence coinciding radii, and are non-generic. The sampler follows this dichotomy: it marks
a sink anchor in the first regime, a polar tree in the second (\cref{sec:instances}).
\end{remark}

\begin{remark}[Checking the hypotheses]\label{rem:checker}
The kind of each component can be decided. Interval arithmetic (Newton iteration~\cite{PSS12} for $\rho$ and $\vY(\rho)$, and an
enclosure of the spectral radius of each block $J_C(\rho)$) certifies $\lambda_C<1$, but cannot certify $\lambda_C=1$; criticality is decided
exactly, since $\rho$ and the finite values $\vY(\rho)$ are algebraic numbers, and $\lambda_C=1$ is a polynomial identity between them.
\end{remark}
\subsection{Computational model}\label{sec:model}

As is common for sampling algorithms~\cite{DFLS04,CR26}, we analyse the running time in an idealised
model of real arithmetic, and keep precision issues out of the analysis.

The specification is fixed, and constants in the complexity bounds may
depend on it. The input is $n$. The real constants that depend only on the specification, such as
$\rho$, the weights, and the values of the generating functions of systems derived from it (reduced, or with modified weights) at
parameters that do not depend on $n$, are given by an oracle, as in~\cite[\S7]{DFLS04}.

\emph{Values that depend on $n$.} The sampler also uses the values of a \emph{tilted} system at a parameter
$\vartheta\asymp1/(\sqrt n\log n)$ (\cref{sec:frame}), where this system is close to criticality, and normalisers and constants built
from them. We do not take these from the oracle at unit cost. Exactness never needs their exact values: every normaliser can be
replaced by a certified upper bound, the missing mass being sent to \textsc{Fail}, without changing the output law
(\cref{rem:certified}); the tightness of the bound only affects the success probability. These bounds are post-fixed points
(see~\eqref{eq:postfixed}), computed once for the given $n$, before the first iteration, by Newton iteration~\cite{PSS12,EY09}
followed by a check in interval arithmetic, component by component. The Perron gaps of the tilted system are polynomial in $1/n$
(\cref{lem:frameroots}), and inflating an approximate fixed point along a Perron vector, as in \cref{Qlem:perturb}, gives a
post-fixed point whose check has a slack polynomial in $1/n$: a precision of $O(\log n)$ bits suffices. We do not bound the number
of Newton iterations, which we expect to be polylogarithmic in $n$; this preprocessing is the only part of the cost that we do not
analyse, and it plays no role in exactness.

We use the \emph{extended RAM model} of Carayol and Rotondo~\cite{CR26}: real numbers are stored
exactly, and arithmetic operations, comparisons, integer parts and standard functions (exponential,
logarithm, log-gamma) cost $O(1)$. This separates the combinatorial and probabilistic ideas, which
are the subject of the paper, from the management of precision. We are confident that the precision
needed is low on average and that the algorithms run in the word-RAM model at a polylogarithmic
overhead (our implementation uses ball arithmetic and lazy coins, and its exactness never depends
on the precision), but we do not analyse this translation.

Unlike in~\cite{CR26}, the only source of randomness is a stream of fair bits;
the \emph{random-bit cost} of an algorithm is the number of bits it reads. A uniform variable on
$[0,1]$ is realised lazily: comparing it with a real number reads $2$ bits in expectation. An
algorithm is an \emph{exact sampler} for $(\nu_n)$ if it halts with probability $1$ and its output
has law exactly $\nu_n$.

Bernoulli, geometric, Poisson, binomial, negative binomial and
hypergeometric variables with polynomially bounded parameters are drawn exactly with $O(\log n)$ random bits and in $O(\log n)$
expected time (\cref{prop:arith}). Several coins compare a uniform variable with an explicit upper bound on a value of a positive
polynomial system; such bounds are certified by post-fixed points (see~\eqref{eq:postfixed}). Both facts are classical; the details are in
\cref{app:model}.

The output is the preorder word of the object. $T_{\mathcal A}(n)$ and
$B_{\mathcal A}(n)$ denote the expected running time and random-bit cost. Expectations cannot be
avoided: an exact sampler of a non-dyadic distribution cannot use a bounded number of
bits~\cite{KY76}.

\subsection{Entropic sampling}\label{sec:entropy}

The \emph{Shannon entropy} of a distribution $\nu$ is $\Hent(\nu)=-\sum_x\nu(x)\log_2\nu(x)$.

Knuth and Yao~\cite{KY76} show that every algorithm that reads fair bits and outputs a variable of law $\nu$ reads at least
$\Hent(\nu)$ bits in expectation, and that some algorithm reads fewer than $\Hent(\nu)+2$.

\begin{definition}[Entropic sampler]\label{def:entropic}
An exact sampler of $(\nu_n)$, with $\Hent(\nu_n)\to\infty$, is \emph{entropic} if
$B(n)=\Hent(\nu_n)+o(\Hent(\nu_n))$.
\end{definition}

Together with a running time of the order of $\Hent(\nu_n)$, this is Sportiello's ``optimality tout
court''~\cite[footnote~1]{Spo21}; his algorithm reaches optimality up to a multiplicative constant,
expected time $O(\Hent(\mu_n))$, for irreducible specifications.

Exactness and running time need nothing beyond
\cref{hyp:wf,hyp:infinite}. The entropy statements need the class to grow exponentially: $Y=z+zY$
has one object of each size, and $\Hent(\mu_n)=0$.

\begin{hypothesis}[Exponential growth]\label{hyp:exp}
The weights are integers, and $\rho<1$.
\end{hypothesis}

Under \cref{hyp:exp} the relevant entropy is $\log_2$ of the number of objects of size $n$, which is
$n\log_2(1/\rho)+O(\log n)=\Theta(n)$ for $n\in\cN_\rho$, by~\eqref{eq:BD} (and, after the reduction to a principal class, for
every admissible $n$ whose class has $\rho_r<1$). With real weights, $\rho<1$ means nothing: $Y=\frac32z(1+Y)$ has
$\rho=\frac23$ but one derivation tree of each size. Our entropy statements are made under the
assumption $\Hent(\mu_n)=\Theta(n)$.

\subsection{The problem}\label{sec:problems}

\begin{problem}[Exact-size sampling]\label{pb:E}
Given an admissible size $n\in\cN$ (that is, $Z_n>0$; the size $n=0$ is allowed when there are objects of size $0$), draw an object of size $n$ of a class satisfying \cref{hyp:wf,hyp:infinite}, with
law $\mu_n$; with integer weights, draw a uniform object of size $n$.
\end{problem}

Our goal is a solution that is (G1) exact, (G2) of expected running time $O(n)$, and (G3) entropic
whenever $\Hent(\mu_n)=\Theta(n)$. All our algorithms have two phases. The \emph{profile phase}
draws a compressed description of the object, contains all the rejections, and costs
$\polylog(n)$. The \emph{filling phase} expands this description into the preorder word, without
rejection, using a linear-time first-order entropic sampler of words with prescribed letter counts~\cite{Dur-ms}.

\section{Pieces, forests and profiles}\label{sec:profiles}

In the warm-up, a Fibonacci word is \emph{any} arrangement of its steps. A tree is not: cut into pieces, it becomes a walk,
and only the walks that stay above a level until their last step (excursions) are trees. This section defines the
\emph{profile} of a forest, the multiset of the footprints of its pieces, and shows the two facts that make profiles the
right object: a forest is rebuilt from its profile in linear time and without rejection (\cref{sec:fill}), and, for a single
component, the profile carries only $O(\log^3n)$ bits of entropy (\cref{sec:entropyprofile}).

The cut into pieces and the walk of a forest are due to Sportiello~\cite[\S5]{Spo21} (who cuts at the root type), the cyclic lemma
to Dvoretzky and Motzkin~\cite{DM47}, and the factorisation through the profile is the classical coding of Galton--Watson forests by
random walks~\cite[\S6]{Pit06}. Drawing a profile first and arranging it by the cyclic lemma is Devroye's method for simple varieties
of trees~\cite{Dev12}; here, the profile is moreover the only object on which the sampler rejects. Everything is stated for forests of
$K\ge1$ trees: a single tree is the case $K=1$, and forests are what the later sections need.

Throughout this section we fix a nonlinear critical component $\cS$ that is a
\emph{sink} (it reaches no other critical component) and an \emph{anchor type} $A\in\cS$. Under
\cref{hyp:wf,hyp:infinite}, the components below $\cS$ are subcritical, so their values are finite and
analytic at $\rho$ (\cref{lem:analytic}), and so are those of $\cS$ (\cref{lem:infinite}). We write
$\tau=Y_A(\rho)$. This pair $(\cS,A)$ is a \emph{family}; later sections use several families at
once, one per sink.

\subsection{Pieces and steps}\label{sec:pieces}

Following Sportiello~\cite[\S5]{Spo21}, we cut the objects at the nodes of the anchor type.

\begin{definition}[Pieces, footprints, steps]\label{def:pieces}
Let $T\in\cT_A$. Cut $T$ at every node of type $A$ other than its root: such a node becomes an
\emph{$A$-leaf} of the part above it and the root of a new part. Each part is a \emph{piece}: a tree
whose root has type $A$ and whose other nodes have types different from $A$. The
\emph{footprint} of a piece $t$ is $(v,\ell)$, where $v$ is its number of atoms and $\ell$ its
number of $A$-leaves; its \emph{step} is $u(t)=(v,\ell-1)\in\N\times\Z_{\ge-1}$, and its weight
$W(t)$ is the product of the weights of the productions of its nodes. We write $\cQ_u$ for the set
of pieces of step $u$, $q_u=\sum_{t\in\cQ_u}W(t)$, and $\cU=\{u:\cQ_u\ne\emptyset\}$ for the
\emph{step set}. The \emph{step word} of a forest $(T_1,\dots,T_K)$ is the concatenation of the
steps of the pieces of $T_1,\dots,T_K$, each listed in the preorder of their roots.
\end{definition}

Each $\cQ_u$ is finite by \cref{hyp:wf}, but $\cU$ is infinite in general. The weights $q_u$ are
the coefficients of $A(z,y)=\sum_{u=(v,\ell-1)}q_uz^vy^\ell=\Phi_A(z,y,\widehat Y_1,\dots)$, where
the $\widehat Y_\beta$ solve the \emph{reduced system} in which the variable $y$ replaces
$Y_A$~\cite[eqs.~(32)--(34)]{Spo21}.

As in~\cite[\S5]{Spo21}, a forest is then read as a walk: the map from forests to sequences of pieces is a bijection between the
forests of $K$ objects of type $A$ and total size $m$, and the sequences of pieces whose steps $u_j=(v_j,\ell_j-1)$ satisfy
\begin{equation}\label{eq:forestword}
  \sum_{j=1}^k u_j=(m,-K)\qquad\text{and}\qquad
  \sum_{j=1}^{i}(\ell_j-1)>-K\quad\text{for }1\le i<k ;
\end{equation}
the weight of the forest is $\prod_jW(t_j)$, and its size is $\sum_jv_j$. Indeed, the inverse map is the {\L}ukasiewicz decoding:
start with $K$ free $A$-leaves, the future roots, and graft the pieces one after the other, each on the leftmost free $A$-leaf. After
$i$ pieces there are $K+\sum_{j\le i}(\ell_j-1)$ free $A$-leaves, that is, $K$ plus the height of the walk; the decoding never gets
stuck and uses all pieces exactly when this number stays positive before the last piece and is $0$ at the end. The first tree is
complete when the number of free leaves first drops to $K-1$, and so on.

A word of steps satisfying both conditions is a \emph{forest word} with $K$ roots (an
\emph{excursion} if $K=1$); without the second condition, a \emph{bridge}.

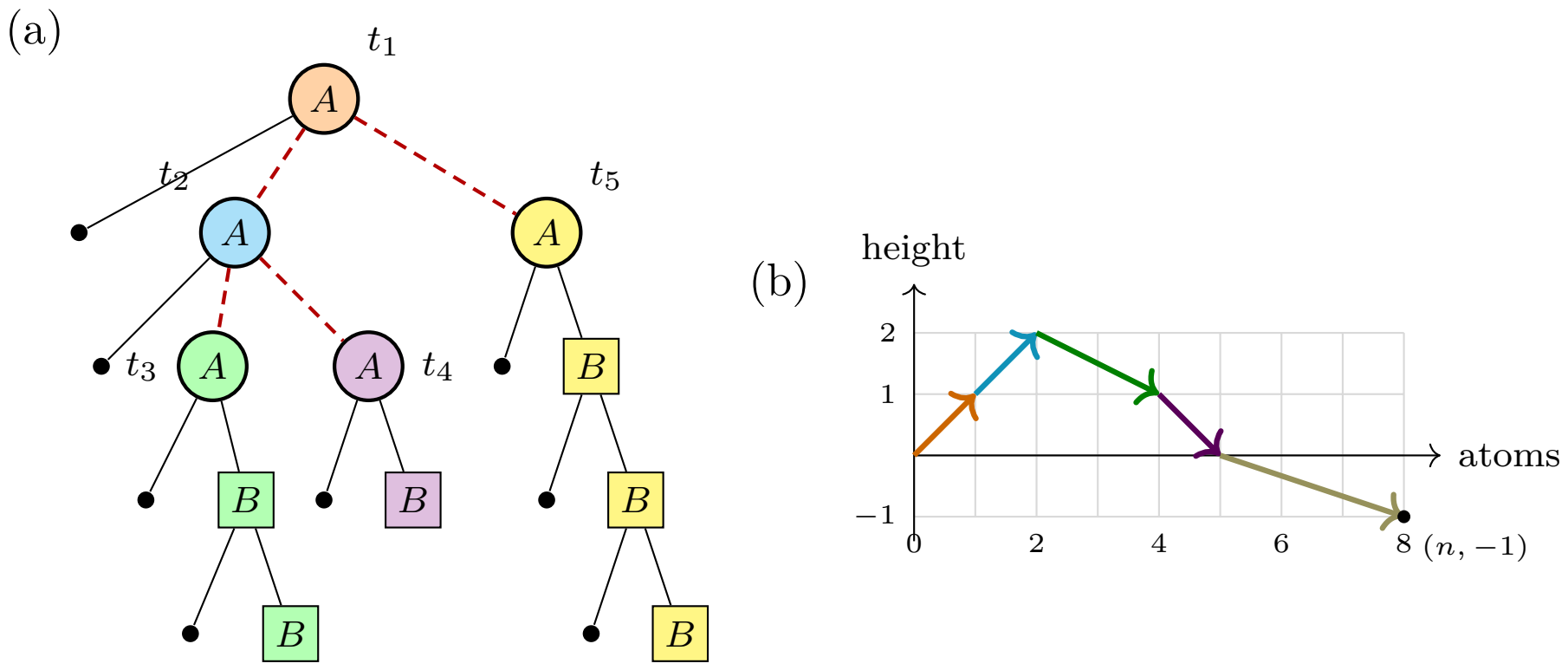
\begin{figure}[ht]
\centering
\begin{tikzpicture}[scale=0.85,
  an/.style={circle,draw,thick,minimum size=5.2mm,inner sep=0pt,font=\scriptsize},
  bn/.style={rectangle,draw,minimum size=4.2mm,inner sep=0pt,font=\scriptsize},
  atm/.style={circle,fill,inner sep=1.3pt},
  hole/.style={rectangle,draw,densely dashed,red!70!black,minimum size=3.2mm,inner sep=0pt},
  cut/.style={densely dashed,thick,red!70!black},
  lab/.style={font=\scriptsize}]
\colorlet{cI}{orange!35}\colorlet{cII}{cyan!30}\colorlet{cIII}{green!30}
\colorlet{cIV}{violet!25}\colorlet{cV}{yellow!60}
\node[font=\small] at (-2.6,0.6) {(a)};
\node[an,fill=cI]  (A1) at (0,0) {$A$};
\node[atm] (a) at (-2.2,-1.2) {};
\node[an,fill=cII] (A2) at (-0.8,-1.2) {$A$};
\node[an,fill=cV]  (A3) at (2.0,-1.2) {$A$};
\node[atm] (b) at (-2.0,-2.4) {};
\node[an,fill=cIII] (A4) at (-1.0,-2.4) {$A$};
\node[an,fill=cIV]  (A5) at (0.4,-2.4) {$A$};
\node[atm] (c) at (-1.6,-3.6) {};
\node[bn,fill=cIII] (B1) at (-0.7,-3.6) {$B$};
\node[atm] (d) at (-1.2,-4.8) {};
\node[bn,fill=cIII] (B2) at (-0.3,-4.8) {$B$};
\node[atm] (e) at (0.0,-3.6) {};
\node[bn,fill=cIV] (B3) at (0.8,-3.6) {$B$};
\node[atm] (f) at (1.6,-2.4) {};
\node[bn,fill=cV] (B4) at (2.4,-2.4) {$B$};
\node[atm] (g) at (2.0,-3.6) {};
\node[bn,fill=cV] (B5) at (2.8,-3.6) {$B$};
\node[atm] (h) at (2.4,-4.8) {};
\node[bn,fill=cV] (B6) at (3.2,-4.8) {$B$};
\draw (A1)--(a); \draw[cut] (A1)--(A2); \draw[cut] (A1)--(A3);
\draw (A2)--(b); \draw[cut] (A2)--(A4); \draw[cut] (A2)--(A5);
\draw (A4)--(c); \draw (A4)--(B1); \draw (B1)--(d); \draw (B1)--(B2);
\draw (A5)--(e); \draw (A5)--(B3);
\draw (A3)--(f); \draw (A3)--(B4); \draw (B4)--(g); \draw (B4)--(B5);
\draw (B5)--(h); \draw (B5)--(B6);
\node[lab,anchor=south west] at (A1.north east) {$t_1$};
\node[lab,anchor=south east] at (A2.north west) {$t_2$};
\node[lab,anchor=south west] at (A3.north east) {$t_5$};
\node[lab,anchor=east] at (A4.west) {$t_3$};
\node[lab,anchor=west] at (A5.east) {$t_4$};
\begin{scope}[shift={(5.3,-3.2)},scale=0.55]
  \node[font=\small] at (-2.2,2.8) {(b)};
  \draw[gray!30] (0,-1) grid (8,2);
  \draw[->] (0,0) -- (8.6,0) node[right,font=\scriptsize] {atoms};
  \draw[->] (0,-1.4) -- (0,2.8) node[above,font=\scriptsize] {height};
  \foreach \x in {0,2,4,6,8} \node[font=\tiny,below] at (\x,-1) {$\x$};
  \foreach \y in {-1,1,2} \node[font=\tiny,left] at (0,\y) {$\y$};
  \draw[very thick,orange!80!black,->] (0,0) -- (1,1);
  \draw[very thick,cyan!70!black,->] (1,1) -- (2,2);
  \draw[very thick,green!50!black,->] (2,2) -- (4,1);
  \draw[very thick,violet!70!black,->] (4,1) -- (5,0);
  \draw[very thick,yellow!50!black,->] (5,0) -- (8,-1);
  \fill (8,-1) circle (3pt) node[below right,font=\tiny] {$(n,-1)$};
\end{scope}
\end{tikzpicture}
\caption{The cut of \cref{def:pieces} on the running example. (a)~An object of size $8$: dots
are atoms, circles nodes of type $A$, squares nodes of type $B$; dashed edges are cut, and each
shade is a piece. (b)~Its step word, an excursion from $(0,0)$ to $(8,-1)$. The profile only
records how many times each step occurs: $\{(1,1)^2,(2,-1),(1,-1),(3,-1)\}$. At each abscissa, the height plus one is the number of
free $A$-leaves, whose subtrees have not been chosen yet.}
\label{fig:pieces}
\end{figure}

\begin{example}[Running example, continued]\label{ex:pieces}
In \cref{ex:running}, with $A$ the anchor, a piece is either an $A$-node carrying
$\mathcal Z\times\mathcal Y_A^2$, of step $(1,1)$, or an $A$-node carrying
$\mathcal Z\times\mathcal Y_B$ followed by a $B$-object of size $j\ge0$, of step $(1+j,-1)$. All
pieces have weight $1$. \Cref{fig:pieces} shows an object of size $8$ cut into five pieces; its step
word $(1,1)(1,1)(2,-1)(1,-1)(3,-1)$ has partial heights $1,2,1,0,-1$, that is, $2,3,2,1,0$ free $A$-leaves.
\end{example}

Every tree has a last piece, with
$\ell=0$, so $\cU$ contains steps of height $-1$. Let $v_0=\min\{v:(v,-1)\in\cU\}$; the
\emph{steepest step} is $\us=(v_0,-1)$. Following~\cite[\S8]{Spo21}, the \emph{diagonal
coordinate} of $u=(v,\ell-1)$ is $\ut(u)=v+v_0(\ell-1)$: it measures how far a step moves the walk
across the lines parallel to the steepest step.

\begin{lemma}\label{lem:diag}
Under \cref{hyp:wf}, $\ut(\us)=0$ and $\ut(u)\ge1$ for every $u\in\cU\setminus\{\us\}$.
\end{lemma}

\begin{proof}
First $(0,0)\notin\cU$: a piece with one $A$-leaf and no atom could be grafted on itself any
number of times, giving infinitely many objects of the same size. Let $u=(v,\ell-1)\ne\us$. If
$\ell=0$, then $v>v_0$. If $\ell=1$, then $v\ge1$. If $\ell\ge2$ and $v_0\ge1$, then
$\ut(u)\ge v_0$. If $\ell\ge2$ and $v_0=0$, there is an object of type $A$ of size $0$, and if
moreover $v=0$, grafting copies of the piece on one another and closing with objects of size $0$
gives infinitely many objects of size $0$; so $v\ge1$.
\end{proof}

The first coordinate of the walk is not monotone: for $Y=z+Y^2$ the internal node is a piece of
step $(0,1)$. The diagonal coordinate is: it strictly increases along every non-steepest step.
This is why it, and not the number of atoms, is used to locate first passages
(\cref{sec:docknl}).

\subsection{Profiles and the cyclic lemma}\label{sec:cyclic}

\begin{definition}[Profiles]\label{def:profile}
A \emph{profile} is a finitely supported family $P=(P_u)_{u\in\cU}$ of nonnegative integers, that
is, a finite multiset of steps. Its \emph{length} is $|P|=\sum_uP_u$, its \emph{endpoint}
$\Sigma(P)=\sum_uP_uu\in\Z^2$, its \emph{support} $\operatorname{supp}(P)=\{u:P_u>0\}$, and
$\Arr(P)$ is the set of words with profile $P$, of cardinality $|P|!/\prod_uP_u!$. The profile of a
word, or of a forest, counts the occurrences of each step in its step word.
\end{definition}

This is the notion of profile that we use for the objects of this paper; it is one of several possible decompositions, as we now
explain. A profile is stored as the list of the pairs $(u,P_u)$ with $P_u>0$: its size is that of its
support, typically polylogarithmic, whereas the forest has $\Theta(m)$ pieces. As discussed in \cref{sec:warmup}, the profile
depends on the decomposition, here on the choice of the anchor type $A$, and another anchor gives other pieces and another,
equally good, profile. All that the sampler needs is the factorisation of \cref{prop:factor}.

\begin{tool}[Profiles]\label{tool:profiles}
\emph{Problem.} An exact sampler rejects, and every rejected attempt wastes the time and the random
bits it used; an object of size $n$ carries $\Theta(n)$ bits.
\par\smallskip\noindent\emph{Idea.} Run every rejection on the profile, and build the object once, at the end, from
the accepted profile.
\par\smallskip\noindent\emph{Why it fits.} Given its profile, a forest is a uniform forest word with this profile and
independent pieces (\cref{prop:factor}), so it is rebuilt in linear time without any rejection
(\cref{alg:fill}); and the profile carries $O(\log^3n)$ bits (\cref{prop:Hprofile}), so the
rejections cost nothing at first order.
\end{tool}

The cyclic lemma of Dvoretzky and Motzkin~\cite{DM47} (see also~\cite[\S6.1]{Pit06}) states that if $w=w_1\cdots w_k$ is a bridge
whose heights sum to $-K$, $K\ge1$, then exactly $K$ of its $k$ cyclic shifts $w_{s+1}\cdots w_kw_1\cdots w_s$, $0\le s<k$, are forest
words; for $K=1$, the excursion is the shift that starts right after the first index at which the partial height reaches its minimum.
Consequently, if $\Sigma(P)=(m,-K)$, the number of forest words with profile $P$ is
\begin{equation}\label{eq:forestwords}
  \frac K{|P|}\,|\Arr(P)|,
\end{equation}
and a uniform word of $\Arr(P)$ followed by a uniform choice among its $K$ shifts that are forest words is a uniform forest word with
profile $P$. Indeed, with $k=|P|$, the map $(w,s)\mapsto\text{shift}_s(w)$ from $\Arr(P)\times\{0,\dots,k-1\}$ to $\Arr(P)$ is
$k$-to-one, and counting the pairs whose image is a forest word in two ways gives $K|\Arr(P)|=k\cdot\#\{\text{forest words}\}$; a
forest word $w'$ is the image of exactly $k$ pairs, all with a good shift, each of probability $1/(K|\Arr(P)|)$, so $w'$ has
probability $k/(K|\Arr(P)|)$, the inverse of the number of forest words.

\begin{tool}[Cyclic lemma~\cite{DM47}]\label{tool:cyclic}
\emph{Problem.} A forest is not any arrangement of its pieces: its walk must not reach height $-K$
before its last step.
\par\smallskip\noindent\emph{Idea.} Draw a uniform arrangement of the profile, then rotate it.
\par\smallskip\noindent\emph{Why it fits.} By the cyclic lemma, rotations turn every arrangement into a forest word, and the
proportion of forest words, $K/|P|$, is an explicit function of the profile. So the constraint
``forest'' is never simulated during the profile phase: it is paid as the explicit factor $K/|P|$,
and realised at the end by one scan (\cref{alg:fill}). The same use of the cyclic lemma is made by Devroye~\cite{Dev12} and
Sportiello~\cite{Spo21}.
\end{tool}

\subsection{The critical walk and the forest weight}\label{sec:walk}

For $u=(v,\ell-1)\in\cU$, let $p_u=q_u\,\rho^{v}\,\tau^{\ell-1}$.

The following lemma adapts the characterisation of the critical point of~\cite[Lemma~2]{Spo21} to a family.

\begin{lemma}[Piece laws]\label{lem:famwalk}
$(p_u)_{u\in\cU}$ is a probability distribution with mean height $\sum_up_u(\ell-1)=0$, and there is
$\theta_0>0$ with $\sum_up_ue^{\theta_0\ut(u)}<\infty$; moreover $p_{\us}>0$.
\end{lemma}

\begin{proof}
Freeze the types below $\cS$ at their values near $\rho$, which are analytic
(\cref{lem:analytic}). Then $\cS$ is an irreducible nonlinear system, critical at $\rho$, and the
characterisation of the critical point~\cite[eq.~(38) and Lemma~2]{Spo21} reads
$A(\rho,\tau)=\tau$ and $\partial_yA(\rho,\tau)=1$, that is $\sum_up_u=1$ and $\sum_up_u(\ell-1)=0$.
The reduced system, in which $A$ is replaced by a variable, is subcritical at $(\rho,\tau)$: removing
a type from an irreducible nonnegative matrix strictly decreases its Perron--Frobenius
eigenvalue~\cite[Ch.~1]{Sen81}, \cite[Lemma~3]{Spo21}. By the implicit function theorem its solution
is analytic near $(\rho,\tau)$, so $A(\rho e^{x},\tau e^{xv_0})/\tau=\sum_up_ue^{x\ut(u)}$ is finite for
$x$ small. Finally $p_{\us}>0$ since $\us\in\cU$.
\end{proof}

In probabilistic terms: cutting a multitype Galton--Watson tree at the vertices of one type gives a
monotype Galton--Watson tree, critical when the original is, with exponential moments when the
original offspring laws have them~\cite{Mie08}.

\begin{example}[Running example, continued]\label{ex:walk}
In \cref{ex:running}, $\tau=Y_A(\rho)=1/(2\rho)$. The up-step $(1,1)$ has probability $p_{(1,1)}=\rho\tau=\frac12$, and the
step $(1+j,-1)$ has probability $2\rho^{2+j}$, $j\ge0$; these add up to $1$ because $4\rho^2=1-\rho$. So a critical tree of the
running example is the excursion of a walk that, at each step, goes up by one with probability $\frac12$, and otherwise goes
down by one; in both cases it moves right, by one atom, or by $1+j$ atoms with $j$ geometric. The steepest step is $\us=(1,-1)$, of probability $2\rho^2\approx0.30$, and the diagonal coordinate is
$\ut(1,1)=2$, $\ut(1+j,-1)=j$.
\end{example}

\begin{definition}[Forest weight]\label{def:forestweight}
For $K\ge1$ and a profile $P$ with $\Sigma(P)=(m,-K)$, the \emph{forest weight} is
\[
  \pi_K(P)=\frac{K}{|P|}\,|\Arr(P)|\prod_up_u^{P_u}.
\]
\end{definition}

The next proposition is the classical coding of Galton--Watson forests by random walks~\cite[\S6]{Pit06}, written for profiles.

\begin{proposition}[Factorisation through the profile]\label{prop:factor}
Let $T_1,\dots,T_K$ be independent outputs of $\Gamma\mathcal Y_A(\rho)$, the critical Boltzmann sampler
of type $A$. Their step word is an i.i.d.\ sequence of law $p$ stopped when its height first reaches
$-K$, and the forest has profile $P$ with probability $\pi_K(P)$. Equivalently, $\pi_K(P)$ is
$\rho^m\tau^{-K}$ times the total weight of the forests with profile $P$. Conditionally on its profile
$P$, the step word of the forest is uniform among the forest words with profile $P$, and the pieces are
independent, the piece at a position carrying $u$ having law $W/q_u$ on $\cQ_u$.
\end{proposition}

\begin{proof}
A forest with pieces $t_1,\dots,t_k$ has probability $\prod_i W(T_i)\rho^{|T_i|}/\tau=\rho^m\tau^{-K}\prod_jW(t_j)$,
and $\rho^m\tau^{-K}=\prod_j\rho^{v_j}\tau^{\ell_j-1}$ since the heights sum to $-K$. Summing over the
pieces of given steps, the step word $w$ has probability $\prod_jp_{w_j}$, which is the probability
that the i.i.d.\ sequence starts with $w$; by~\eqref{eq:forestword}, the forest words are exactly the words
at which the sequence first reaches height $-K$. The probability of $P$ follows from
\eqref{eq:forestwords}, and both conditional statements from the product form.
\end{proof}

\subsection{From a profile to a forest}\label{sec:fill}

Each piece is stored as its preorder word, in which every $A$-leaf is a placeholder~$\square$.

\begin{algorithm}[ht]
\caption{$\Fill(P,K)$ \quad --- input: a profile with $\Sigma(P)=(m,-K)$}\label{alg:fill}
\begin{algorithmic}[1]
\State $w\gets$ a uniform word of $\Arr(P)$ \Comment{word sampler~\cite{Dur-ms}}
\State $w\gets$ one of the $K$ shifts of $w$ that are forest words, uniformly \Comment{one scan}
\For{each $u\in\operatorname{supp}(P)$} draw $P_u$ independent pieces of law $W/q_u$ on $\cQ_u$, and assign them to the positions of $w$ that carry $u$
\EndFor
\State $\omega\gets\square^K$; \textbf{for} $j=1,\dots,|P|$: replace the leftmost $\square$ of $\omega$ by the word of the $j$-th piece
\State \Return $\omega$, cut into $K$ preorder words \Comment{with integer weights, then draw the variants}
\end{algorithmic}
\end{algorithm}

\begin{proposition}[Filling]\label{prop:fill}
If $P$ has law $\pi_K(\,\cdot\mid\text{the forest has size }m)$, then $\Fill(P,K)$ returns $K$
independent critical Boltzmann objects of type $A$ conditioned on total size $m$. For $K=1$ and an
object of the root type $\rt=A$, this is a sample of $\mu_m$.
\end{proposition}

\begin{proof}
Line~2 produces a uniform forest word with profile $P$ (see~\eqref{eq:forestwords}); pieces of the same step
are i.i.d., so their assignment to positions does not matter; line~4 is the {\L}ukasiewicz decoding of~\eqref{eq:forestword}
written on preorder words. Conclude with \cref{prop:factor}.
\end{proof}

For simple varieties of trees, lines~1--2 are the second half of Devroye's method~\cite{Dev12}; the difference here is that the
profile is not drawn by conditioning independent counts (see \cref{rem:noconditioning}).

Line~4 runs in linear time with a stack of the unread suffixes of the
pieces that have been started, and line~2 is one scan (checking whether a shift is a forest word only
needs the partial heights and their running minima, computed once). Lines~1 and~3 are done by the following
\emph{filling procedures}.

\begin{proposition}[Filling procedures]\label{ass:fill}
(a) A uniform word of $\Arr(P)$ is drawn in expected time $O(|P|)$ with $\log_2|\Arr(P)|+o(|P|)$ random bits in expectation.
(b) For a profile $P$, independent pieces of laws $W/q_u$, $P_u$ of each step $u$, are drawn in expected time $O(|P|)$ with
$\sum_uP_uH(\cQ_u)+o(|P|)$ random bits, where $H(\cQ_u)$ is the entropy of $W/q_u$. (c) With integer weights, the variants of the
$O(n)$ nodes are drawn in time $O(n)$ with their entropy plus $o(n)$ bits. The same holds for all the profiles that the complete
sampler expands (\cref{alg:sampler}): (a) for the segments of the spine, the off-spine forests, the chains and the right parts of polar
trees, and (b) for the frame pieces, the right steps and the down pieces, with their own laws.
\end{proposition}

\begin{proof}[Proof (sketch)]
(a) is the word sampler of~\cite[Thm.~2.4]{Dur-ms}: it is exact, reads at most $(1+C/\log_2|P|)\log_2|\Arr(P)|$ fresh bits in
expectation, uniformly in the number of letters and in their counts, and performs $O(|P|)$ operations on average over a fixed alphabet.
Its analysis is done in a bit-RAM, where it gives $O(|P|(1+\log_2(r+1))^2+r\sqrt{|P|})$ bit operations for $r+1$ letters
\cite[Thm.~2.4(iii)]{Dur-ms}; here $r$ is polylogarithmic in expectation. In the extended RAM model of \cref{sec:model}, a letter is moved
at unit cost, and the same analysis gives $O(|P|(1+h)+r\sqrt{|P|})$ operations, where $h$ is the entropy of the letter frequencies
$(P_u/|P|)_u$ (the total length of the words of the Huffman tree is at most $|P|(1+h)$~\cite[Lemma~2.3]{Dur-ms}). This is $O(m)$ for a
profile of size $m$: by Gibbs' inequality, $|P|h\le\sum_uP_u\log_2(1/p_u)$, and $\log_2(1/p_u)=O(1+v(u)+\ell(u))$, since $q_u$ is at
least the weight of one piece of step $u$, which has $O(1+v(u)+\ell(u))$ nodes; and $\sum_uP_u(1+v(u)+\ell(u))=O(m)$. (b) Drawing the pieces one at a time would lose up to $2$ bits per piece~\cite{KY76};
since the support of $P$ is polylogarithmic, it suffices to lose $O(1)$ bits per \emph{step}, by drawing the $P_u$ pieces of step $u$
as one draw from the product law, with the interval algorithm~\cite{HH97} or randomness recycling~\cite{DS26}; (c) is the same.
\end{proof}

The word sampler is the heart of the filling phase. Ours~\cite{Dur-ms} runs in linear time and reads
$(1+O(1/\log n))\log_2|\Arr(P)|$ random bits, uniformly in the number of letters: it is what makes the tree sampler first-order entropic. It does not depend on the
class being sampled, and any other exact sampler of words with prescribed letter counts can be plugged in; the running time and the
number of random bits of the whole sampler are then those of the word sampler, up to the polylogarithmic cost of the profile phase.

\subsection{The profile carries polylogarithmic entropy}\label{sec:entropyprofile}

This subsection is about a single component containing the root type; it is the case where the
entropy computation is cleanest, and the other cases inherit its conclusion
(\cref{thm:complete}).

\begin{hypothesis}[One critical component, containing the root type]\label{hyp:irr}
\Cref{hyp:parallel} holds with a single critical component, and the root type $\rt$ belongs to it. We take
$A=\rt$.
\end{hypothesis}

Then the objects of the class are the forests with $K=1$, and the law $\pi_n$ of the profile of
$T\sim\mu_n$ is $\pi_1(\,\cdot\,)$ restricted to the profiles of size $n$, normalised by
$\Prob_\rho(|T|=n)=\rho^nZ_n/\tau$. The only asymptotic information we use is a lower bound on this probability,
for every admissible $n$.

\begin{lemma}[Every admissible size is principal]\label{lem:dominant}
Under \cref{hyp:irr}, every residue class modulo the period $p$ of~\eqref{eq:BD} that contains infinitely many admissible
sizes is principal. Consequently there is $c_\star>0$ such that
\begin{equation}\label{eq:DLWper}
  \rho^nZ_n\ \ge\ c_\star\,n^{-3/2}\qquad\text{for every } n\in\cN.
\end{equation}
\end{lemma}

The proof is in \cref{proof:dominant}.

In fact $\alpha_r=-3/2$ here (the Drmota--Lalley--Woods theorem~\cite{Drm97}, \cite[Thm.~VII.6]{FS09} in the irreducible
aperiodic case), but only the lower bound is used.

\begin{proposition}[Entropy decomposition]\label{prop:entropydec}
Under \cref{hyp:irr}, with $N\sim\pi_n$,
$\Hent(\mu_n)=\Hent(\pi_n)+\E\big[\log_2\frac{|\Arr(N)|}{|N|}\big]+\E\big[\sum_uN_uH(\cQ_u)\big]$.
\end{proposition}

\begin{proof}
$T$ is in bijection with (step word, pieces), and the profile is a function of the step word. Apply
the chain rule and the conditional statements of \cref{prop:factor}.
\end{proof}

The second and third terms are of order $n$, and are exactly what $\Fill$ spends. The first one is
much smaller.

\begin{lemma}[The largest piece]\label{lem:largestpiece}
Under \cref{hyp:irr}, let $\Smax(T)$ be the largest number of vertices of a piece of $T$. There are
$c,\gamma>0$ with $\mu_n(\Smax\ge s)\le cn^{5/2}e^{-\gamma s}$, hence
$\E_{\mu_n}[(\Smax+1)^2]=O(\log^2n)$.
\end{lemma}

\begin{proof}
Under $\Gamma\mathcal Y(\rho)$ the pieces are a prefix of an i.i.d.\ sequence produced by the reduced
system at $(\rho,\tau)$, which is subcritical (proof of \cref{lem:famwalk}). Marking every vertex by
a variable $s$, the implicit function theorem shows that the generating function of a piece by number
of vertices is analytic near $s=1$, so $\Prob(\text{a piece has}\ge s\text{ vertices})\le c_1e^{-\gamma s}$.
An object of size $n$ has at most $c_2(n+1)$ pieces, so
$\Prob_\rho(|T|=n,\Smax\ge s)\le c_1c_2(n+1)e^{-\gamma s}$; divide by $\Prob_\rho(|T|=n)\ge cn^{-3/2}$
(\cref{eq:DLWper}). For the second moment, write $\E[(\Smax+1)^2]=\sum_{s\ge0}(2s+1)\,\mu_n(\Smax\ge s)$ and split at
$s_0=\lceil\frac5{2\gamma}\log n\rceil$: the terms $s\le s_0$ add up to $(s_0+1)^2$, and, since $n^{5/2}e^{-\gamma s_0}\le1$, the terms $s>s_0$
add up to $O(s_0)$.
\end{proof}

\begin{proposition}[The profile has polylogarithmic entropy]\label{prop:Hprofile}
Under \cref{hyp:irr}, $\Hent(\pi_n)=O(\log^3n)$.
\end{proposition}

\begin{proof}
The entropy is at most the expected length of any prefix-free code. Encode a profile by its triples
$(v,\ell,N_u)$ in Elias gamma code, followed by an end marker. Every step of the support has
$v,\ell\le\Smax$, so the support has at most $(\Smax+1)^2$ elements, each coded in $O(\log n)$ bits;
conclude with \cref{lem:largestpiece}.
\end{proof}

\begin{remark}[Beyond one component]\label{rem:Hprofilegeneral}
\Cref{hyp:irr} is not needed for the conclusion. In general, the compressed object drawn by the profile phase (\cref{alg:sampler}) is
made of boundedly many profiles (the forests of the sink families, the segments of the spine and the off-spine forests of the top sorts,
the right parts of the at most $d$ polar trees) and of boundedly many explicit pieces (the root piece and the down pieces), the bounds
depending only on the specification. All the pieces have exponential tails under the critical Boltzmann law (\cref{lem:famwalk},
\cref{lem:renewal_law} and the proof of \cref{lem:uniformc}), the steps of each profile have a bounded number of coordinates, each at most
the size of the largest piece, and $\rho^nZ_n$ is bounded below by a power of $n$~\eqref{eq:parasymp}. So the proofs of
\cref{lem:largestpiece,prop:Hprofile} apply to each of these profiles, and the compressed object has polylogarithmic entropy, with an
exponent that depends on the number of coordinates.
\end{remark}

\begin{lemma}[Linear entropy]\label{lem:Hlinear}
Under \cref{hyp:irr}, for any positive weights, $\Hent(\mu_n)=\Theta(n)$ for $n\in\cN$.
\end{lemma}

\begin{proof}
The upper bound holds since $\cT_{\rt,n}$ has at most exponentially many elements. For the lower bound,
$\Hent(\mu_n)\ge\E[\log_2(|\Arr(N)|/|N|)]$ by \cref{prop:entropydec}. The steepest step has positive
probability, and so has a step $u_+$ of height $\ge1$ (follow a shortest path from $A$ to a production
with two children in $\cS$ and shortest paths back to $A$). In the i.i.d.\ walk, for suitable $\delta,a>0$,
the events ``the first $\delta n$ steps have total size $\ge n$'' and ``they contain fewer than $an$
copies of $\us$, or of $u_+$'' have probability $e^{-cn}$ (Cram\'er's theorem), and remain
exponentially small under $\mu_n$ after division by $\Prob_\rho(|T|=n)\ge cn^{-3/2}$. Outside them,
$|\Arr(N)|\ge\binom{N_{\us}+N_{u_+}}{N_{u_+}}\ge2^{an}$.
\end{proof}

\begin{corollary}\label{cor:entropy}
Under \cref{hyp:irr}, $\Hent(\mu_n)=\E[\log_2|\Arr(N)|]+\E[\sum_uN_uH(\cQ_u)]+O(\log^3n)$.
Consequently, a sampler that draws the profile with $o(n)$ random bits and then runs $\Fill$ with
procedures of \cref{ass:fill} is entropic.
\end{corollary}

\begin{proof}
Combine \cref{prop:entropydec,prop:Hprofile} with $\log_2|N|=O(\log n)$; $\Fill$ uses
$\E\log_2|\Arr(N)|+\E\sum_uN_uH(\cQ_u)+o(n)$ bits, and $\Hent(\mu_n)=\Theta(n)$ by \cref{lem:Hlinear}.
\end{proof}

\Cref{prop:Hprofile} is only an upper bound: for binary trees $Y=z+Y^2$, every tree of size $n$ has
the profile $\{(0,1)^{n-1},(1,-1)^n\}$, and $\Hent(\pi_n)=0$.

\section{Unveiling a first passage}\label{sec:unveil}

Every sampler of this paper has to answer the same question: where does an i.i.d.\ walk first cross a line, and what is
the profile of the walk up to that point? Writing the walk costs $\Theta(n)$. This section answers the question in
polylogarithmic time by revealing the walk through profiles only, as \cref{alg:warmup} does for Fibonacci words: Poisson
batches leap forward, and hypergeometric splits rewind inside the batch that crosses (\cref{thm:unveil}). It is used for
docking forests (\cref{sec:docknl}), for free forests (\cref{sec:freeforest}) and for renewals (\cref{sec:linear}).
Poissonisation and hypergeometric splits are classical; we combine them into an exact first-passage sampler that never
writes the walk. We are not aware of such a first-passage sampler in the literature on the generation of sums of i.i.d.\
variables (see e.g.~\cite{Dev86}).

Let $p'$ be a probability distribution on a countable set $\cU'$ of steps $u\in\Z^2$, and let
$f:\cU'\to\Z_{\ge1}$ be a \emph{coordinate}. We assume that (i) $p'$ has an exponential tail in $f$, and (ii)
the steps with $f(u)\le s$ are at most $\mathrm{poly}(s)$, $O(s^\kappa)$ say, and can be listed with their probabilities in $\mathrm{poly}(s)$
operations. Enumerate $\cU'$ as $u_1,u_2,\dots$ by increasing $f$ (ties broken in a fixed way); by (i) and
(ii), the index $\iota(\xi)$ of a step $\xi\sim p'$ satisfies $\Prob(\iota(\xi)>j)\le Ce^{-cj^{1/\kappa}}$.

For the pieces of a family with $f=\ut$, (i) is \cref{lem:famwalk}. For (ii), a step $(v,\ell-1)$ with
$\ut\le s$ has $v\le s+v_0$, and $\ell=O(s+1)$: filling the $A$-leaves of the piece with fixed objects
gives an object with at least $\ell$ nodes and $O(s+1)$ atoms, and objects have $O(|T|+1)$ nodes
(\cref{sec:systems}). The probabilities are computed by dynamic programming on the reduced system,
indexed by (type, atoms, $A$-leaves).

\subsection{Two exact moves: batches and splits}\label{sec:batches}

\begin{tool}[Unveiling]\label{tool:unveil}
\emph{Problem.} Find where an i.i.d.\ walk first crosses a line, and the profile of the walk up to that
point, without writing the $\Theta(n)$ steps.
\par\smallskip\noindent\emph{Idea.} Reveal the walk through profiles only: leap forward by Poisson batches, whose counts are
independent Poisson variables~\eqref{eq:poisson}; when a batch crosses the line, cut it by
hypergeometric splits~\eqref{eq:split} until the crossing step is isolated.
\par\smallskip\noindent\emph{Why it fits.} The order of the steps inside a block is never needed: the first passage only
depends on partial sums, and a block in uniform order can be cut exactly. Batches and splits are
exact whatever rule decides their sizes (\cref{thm:unveil}), so the rules can adapt to what has been
revealed, which gives $O(\log n)$ rounds by halving, $O(\log\log n)$ by interpolation.
\end{tool}

The first move is classical Poissonisation. Let $(\xi_i)$ be i.i.d.\ of law $p'$, and $L\sim\Poi(\lambda)$ independent. Then the profile
$B$ of $\xi_1,\dots,\xi_L$ has independent coordinates,
\begin{equation}\label{eq:poisson}
  B_u\sim\Poi(\lambda p'_u)\quad\text{independently for }u\in\cU',
\end{equation}
conditionally on $B$ the word $\xi_1\cdots\xi_L$ is uniform on $\Arr(B)$, and $(\xi_{L+i})_{i\ge1}$ is i.i.d.\ of law $p'$,
independent of $(L,\xi_1,\dots,\xi_L)$. Indeed, a word of length $k$ and profile $b$ has probability
$e^{-\lambda}\frac{\lambda^k}{k!}\prod_u{p'_u}^{b_u}$, which only depends on $b$; summing over $\Arr(b)$ gives
$\prod_ue^{-\lambda p'_u}(\lambda p'_u)^{b_u}/b_u!$; and $L$ is independent of the sequence.

A batch over an infinite alphabet is drawn with finitely many operations: draw its length, then
distribute it among the steps in the order of the enumeration by successive binomial draws (\cref{alg:batch}),
which is the conditional binomial method for multinomial vectors~\cite{Dev86}.

\begin{algorithm}[ht]
\caption{$\textsc{Batch}(\lambda)$ \quad --- profile of $\Poi(\lambda)$ i.i.d.\ steps of law $p'$}\label{alg:batch}
\begin{algorithmic}[1]
\State $R\gets\Poi(\lambda)$;\quad $r\gets1$;\quad $j\gets1$;\quad $B\gets\emptyset$ \Comment{$r$: mass of $u_j,u_{j+1},\dots$}
\While{$R>0$}
  \State $b\gets\Bin(R,\,p'_{u_j}/r)$; \textbf{if} $b>0$ \textbf{then} add $(u_j,b)$ to $B$
  \State $R\gets R-b$;\quad $r\gets r-p'_{u_j}$;\quad $j\gets j+1$
\EndWhile
\State \Return $B$
\end{algorithmic}
\end{algorithm}

The same procedure, started with a fixed $R$ instead of $\Poi(\lambda)$, draws the (multinomial) profile of
$R$ i.i.d.\ steps; we call it a \emph{batch of fixed length}. The loop stops after
$\iota_{\max}(B)=\max\{\iota(u):B_u>0\}$ iterations, and for $\lambda\le\mathrm{poly}(n)$ a union bound gives
$\E[\iota_{\max}(B)^2]=\polylog(n)$ ($O(\log^4n)$ for the pieces of a family, where $\kappa=2$). Only the steps with $f=O(\log n)$ are needed in expectation, so the
tables cost $\polylog(n)$ operations. The remaining mass $r$ is exponentially small in $f(u_j)$; it is
handled exactly in the extended RAM model, and an implementation with lazy coins needs $O(\log n)$ bits
of relative precision on it in expectation.

The second move is a classical hypergeometric split. Let $C$ be a profile with $|C|=b$, $w$ uniform on $\Arr(C)$ and $0\le r\le b$.
Since the words of $\Arr(C)$ whose prefix of length $r$ has profile $d$ are in bijection with $\Arr(d)\times\Arr(C-d)$, the profile
$D$ of $w_1\cdots w_r$ has the multivariate hypergeometric law
\begin{equation}\label{eq:split}
  \Prob(D=d)=\prod_u\binom{C_u}{d_u}\Big/\binom br,
\end{equation}
and, given $D$, the prefix and the suffix are independent and uniform on $\Arr(D)$ and $\Arr(C-D)$.

$\textsc{Split}(C,r)$ draws $D$ by successive univariate hypergeometric draws over the support of $C$.

\subsection{The algorithm}\label{sec:unveilalg}

For an i.i.d.\ sequence $(\xi_i)$ of law $p'$, let $F_k=\sum_{i\le k}f(\xi_i)$, $S_k=\sum_{i\le k}\xi_i$,
and $T_x=\min\{k:F_k\ge x\}$ for $x\ge1$. Since $f\ge1$, $T_x\le x$. $\textsc{Unveil}$ (\cref{alg:unveil})
samples $\Psi_x=\big(\prof(\xi_1,\dots,\xi_{T_x}),S_{T_x}\big)$. It keeps a \emph{confirmed prefix} $P$,
whose order is never revealed, and, in its second phase, a \emph{chunk} $C$ known to contain the crossing.

\begin{algorithm}[ht]
\caption{$\textsc{Unveil}(x)$ \quad --- samples $\Psi_x$ for the law $p'$ and the coordinate $f$}\label{alg:unveil}
\begin{algorithmic}[1]
\State $P\gets\emptyset$ \Comment{$F(P)=\sum_uP_uf(u)$}
\Loop \Comment{forward phase}
  \State $B\gets\textsc{Batch}(\Lambda(x-F(P)))$ \Comment{default $\Lambda(g)=2g+2$}
  \If{$F(P)+F(B)<x$} $P\gets P\uplus B$ \textbf{else} $C\gets B$; \textbf{break} \EndIf
\EndLoop
\While{$|C|\ge2$} \Comment{rewinding phase}
  \State choose $r\in\{1,\dots,|C|-1\}$;\quad $D\gets\textsc{Split}(C,r)$ \Comment{default $r=\lfloor|C|/2\rfloor$}
  \If{$F(P)+F(D)\ge x$} $C\gets D$ \textbf{else} $P\gets P\uplus D$;\ $C\gets C-D$ \EndIf
\EndWhile
\State \Return $\big(P\uplus C,\ \Sigma(P\uplus C)\big)$
\end{algorithmic}
\end{algorithm}

\begin{theorem}[Exactness of unveiling]\label{thm:unveil}
For every rule $\Lambda>0$ and every rule for the split sizes, computed from what has been revealed so
far, $\textsc{Unveil}(x)$ returns a pair with the law of $\Psi_x$.
\end{theorem}

\begin{proof}
Realise the algorithm on a space carrying $(\xi_i)$. By induction there are integers $a,c\ge0$ ($c=0$ in
the forward phase) such that, conditionally on everything drawn so far: (i) $P=\prof(\xi_1,\dots,\xi_a)$
and $F_a<x$; (ii) in the rewinding phase, $C=\prof(\xi_{a+1},\dots,\xi_{a+c})$, $F_{a+c}\ge x$, and
$\xi_{a+1}\cdots\xi_{a+c}$ is uniform on $\Arr(C)$; (iii) the steps not yet described and not discarded are
i.i.d.\ of law $p'$, independent of the rest. A forward step reveals, by~\eqref{eq:poisson}, the profile
of the next $L$ steps; if $F(P)+F(B)<x$, all partial sums up to $a+L$ are $<x$, and $a\gets a+L$;
otherwise $c\gets L$. A rewinding step reveals, by~\eqref{eq:split}, the profile of
$\xi_{a+1},\dots,\xi_{a+r}$; if it crosses, the other $c-r$ steps come after $T_x$ and are discarded;
otherwise $a\gets a+r$, $c\gets c-r$. At the end $c=1$, so $T_x=a+1$.
\end{proof}

\subsection{Cost}\label{sec:unveilcost}

\begin{proposition}[Cost of unveiling]\label{prop:unveilcost}
If $x\le\mathrm{poly}(n)$, with the default rules, the expected time and random-bit cost of
$\textsc{Unveil}(x)$ are $\polylog(n)$.
\end{proposition}

\begin{proof}
Given the past, the gap is $g=x-F(P)\ge1$ and the batch has length $L\sim\Poi(2g+2)$; since $F(B)\ge L$,
Chebyshev's inequality gives $\Prob(\text{no crossing})\le\Prob(L\le g-1)\le1/4$, so the forward phase has
at most $4/3$ rounds in expectation. The rewinding phase has at most $\lceil\log_2L\rceil$ rounds, each
with at most $\iota_{\max}(B)$ hypergeometric draws. The cost of a round, with the rewinding phase if it
crosses, is at most $\polylog(n)(1+\iota_{\max}(B))(2+\log_2(1+L))$ (\cref{prop:arith}), whose conditional
expectation is $\polylog(n)$ by Cauchy--Schwarz. Wald's identity concludes.
\end{proof}

Since the profile of the chunk is known, the position of the crossing
can be predicted, as in interpolation search. Let $c=|C|$, $\Phi=F(C)$, $\bar f=\Phi/c$,
$s^2=\frac1c\sum_uC_u(f(u)-\bar f)^2$, and $g=x-F(P)\in[1,\Phi]$. By~\eqref{eq:split}, the sum of $f$ over
the first $r$ steps of the chunk is a sample without replacement, of mean $r\bar f$ and variance
$\frac{r(c-r)}{c-1}s^2\le cs^2$. We split on both sides of $r^\ast=g/\bar f$, with a margin
\[
  \delta=\max\big(1,\ s\sqrt c\,\ln(c+1)\big),\qquad
  r_+=\min\Big(c,\Big\lceil\frac{g+\delta}{\bar f}\Big\rceil\Big),\qquad
  r_-=\max\Big(0,\Big\lfloor\frac{g-\delta}{\bar f}\Big\rfloor\Big).
\]
An \emph{interpolation round} consists of two splits: (1) split $C$ at $r_+$; if the
first $r_+$ steps cross, they become the chunk; otherwise they join $P$, the chunk becomes the
remaining steps, and the round ends; (2) split the new chunk at $r_-$; if the first $r_-$ steps do not
cross, they join $P$; otherwise they become the chunk. A split at $0$ or at the full length is skipped.
The round is \emph{good} when both splits take their first branch; the new chunk is then made of the
steps $r_-+1,\dots,r_+$ of $C$, and
\begin{equation}\label{eq:shrink}
  c'\le r_+-r_-\le2\delta/\bar f+2\le2\delta+2 .
\end{equation}
Each split is one iteration of the second loop of \cref{alg:unveil}, so \cref{thm:unveil} applies.

\begin{proposition}[Interpolated unveiling]\label{prop:interp}
Let $x\le\mathrm{poly}(n)$. Run $\textsc{Unveil}(x)$ with the default forward rule, then interpolation rounds
as long as the chunk has more than $c_0=C_0(\hat s+1)^4\ln^4(\hat s+2)$ steps, then halving splits,
where $\hat s$ is the largest value of $f$ on the support of the crossing batch and $C_0$ is a suitable
absolute constant. The expected number of rounds is $O(\log\log n)$.
\end{proposition}

The proof is in \cref{proof:interp}; the following remark gives its idea.

\begin{remark}[Why $O(\log\log n)$ rounds]\label{rem:loglog}
The idea is that of interpolation search. When the chunk has $c$ steps, the sum of $f$ over its first $r$ steps deviates from its
mean $r\bar f$ by about $\sqrt c$, by the central limit theorem for sampling without replacement. So the two split points $r_-$ and
$r_+$, placed at a margin of order $\sqrt c$ (up to a logarithm) on both sides of the predicted crossing, fall on both sides of the
actual crossing with high probability, and the new chunk has about $\sqrt c$ steps: one round takes the distance to the crossing from
$c$ to roughly $\sqrt c$. Starting from a batch of $\mathrm{poly}(n)$ steps, $O(\log\log n)$ rounds bring it down to a bounded size. The
proof makes this precise with Chebyshev's inequality in place of the central limit theorem.
\end{remark}

Each round costs $O(|\operatorname{supp}(C)|)$ hypergeometric draws plus the computation of $\bar f$ and $s^2$, so
interpolation only improves the polylogarithmic factor of \cref{prop:unveilcost}.

\begin{remark}[Why the Poisson variables are never conditioned]\label{rem:noconditioning}
One could draw independent counts $N_u\sim\Poi(\lambda p_u)$ and accept when $\Sigma(N)$ is the target, as in
Devroye's method for simple varieties~\cite{Dev12}. The accepted profile would have law proportional to
$\lambda^{|N|}\prod_up_u^{N_u}/N_u!$, whereas the target is proportional to $(|N|-1)!\prod_up_u^{N_u}/N_u!$
(\cref{prop:factor}); the ratio depends on $|N|$, which the endpoint does not determine. In
\cref{thm:unveil} acceptance is decided on a functional of the i.i.d.\ sequence, and no correction appears.
\end{remark}

\section{One critical component: Sportiello's algorithm with profiles}\label{sec:onecomp}

This section treats the specifications with a single critical component containing the root type. For a nonlinear
component, this is the setting of Sportiello~\cite{Spo21}, whose algorithm we rewrite so that it only manipulates profiles;
for a linear (polar) component, it is the setting of the warm-up. The two \emph{docking} procedures defined here, which draw a
forest or a linear tree of prescribed size, are reused unchanged when there are several components (\cref{sec:iteration}).

From Sportiello we take the cut into pieces and the forest walk (\cref{sec:profiles}), the diagonal reduction and the
$\cosh$-tilted proposal (\cref{tool:diagonal}), the acceptance rate of his Algorithm~4, which only depends on the profile, and the
order $D^{-3/2}$ of its bound (\cref{lem:forestbound}). We change four things. (i) The $\Theta(n)$ pieces are no longer drawn one by one: the walk is unveiled (\cref{sec:unveil}), and the
pieces are drawn once, by $\Fill$, after acceptance; this gives the polylogarithmic profile phase and entropy. (ii) The
success probability is exact, so only a pointwise bound is needed (\cref{lem:forestbound}), not the average analysis
of~\cite[\S8]{Spo21}. (iii) The coin uses the exact normaliser of the proposal, $\frac12(G(x)+G(-x))$ rather than the closed form of~\cite{Spo21} (\cref{rem:normaliser}). (iv) Forests with $K\ge1$
roots are docked, which the later sections need.

\subsection{Docking a nonlinear forest}\label{sec:docknl}

Fix a family as in \cref{sec:profiles}. We want a forest of $K$ trees and size exactly $m$, that is, a
profile $P$ with $\Sigma(P)=(m,-K)$ drawn with probability proportional to $\pi_K(P)$. Its \emph{diagonal
sum} is $D(P)=\sum_uP_u\ut(u)=m-v_0K$.

\begin{tool}[Diagonal reduction, Sportiello~{\cite[\S\S7--8]{Spo21}}]\label{tool:diagonal}
\emph{Problem.} A two-dimensional walk aimed at a point $(m,-K)$ hits it with probability
$\Theta(m^{-1/2})$ only.
\par\smallskip\noindent\emph{Idea.} Remove the steepest steps from the walk; the remaining
steps all move the diagonal coordinate forward (\cref{lem:diag}). Aim the remaining walk at the
\emph{line} $\{\ut\text{-sum}=D\}$, then insert as many steepest steps as needed to bring the height to
$-K$; they do not change the diagonal coordinate.
\par\smallskip\noindent\emph{Why it fits.} A walk whose coordinate strictly increases hits a given value with probability
bounded below (a renewal event), and the first passage across a line is exactly what unveiling computes.
The price is a change of law, which is explicit and depends on the profile only.
\end{tool}

\begin{figure}[ht]
\centering
\begin{tikzpicture}[scale=0.62,>=Stealth]
\draw[->,gray] (-0.3,0) -- (11.2,0);
\node[gray!50!black,font=\scriptsize,anchor=north] at (4.5,-0.15) {diagonal coordinate $\ut$};
\draw[->,gray] (0,-3.4) -- (0,2.9) node[above,font=\scriptsize] {height};
\draw[dashed,gray] (9,-3.4) -- (9,2.9) node[above,font=\scriptsize] {line $\ut=D$};
\fill (9,-2) circle (2.5pt) node[left,font=\scriptsize] {target $(D,-K)$};
\draw[very thick,blue!70!black,->] (0,0) -- (2,1) -- (3,1.5) -- (5,0.8) -- (6,1.6) -- (7,1.2) -- (9,2);
\node[blue!70!black,font=\scriptsize,anchor=west] at (0.2,2.4) {non-steepest steps: each one moves right};
\draw[ultra thick,red!80!black,->] (9,2) -- (9,-1.9); \foreach \y in {1,0,-1} \fill[red!80!black] (9,\y) circle (2.5pt);
\node[red!70!black,font=\scriptsize,align=left,anchor=west] at (9.3,-1.2) {steepest steps:\\vertical ($\ut=0$)};
\end{tikzpicture}
\caption{The diagonal reduction, in the plane (diagonal coordinate, height). Hitting the point $(D,-K)$ with a
two-dimensional walk has probability $\Theta(D^{-1/2})$; hitting the \emph{line} $\ut=D$ with the non-steepest steps,
which all move right, is a renewal event of probability $\Theta(1)$, and the steepest steps then bring the height to $-K$
without moving the walk horizontally. The order of the two kinds of steps, and the rotation that makes the walk a forest
word, are not simulated: they are paid by one coin (\cref{tool:anticipated}).}
\label{fig:diagonal}
\end{figure}
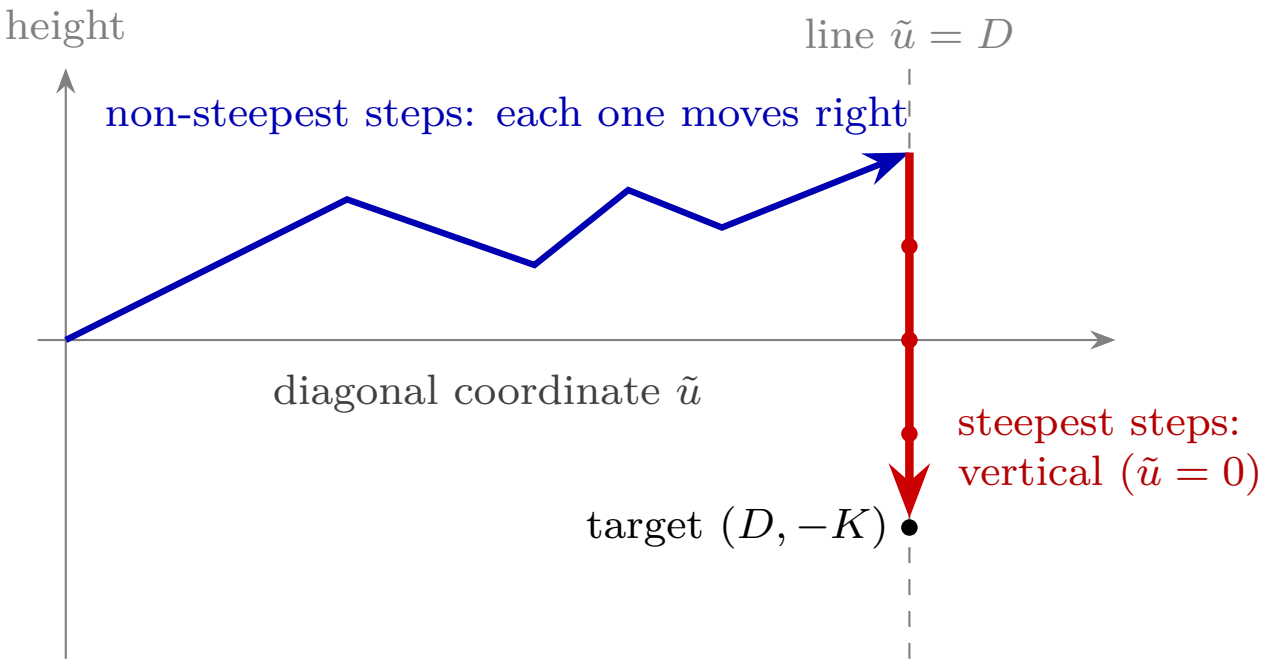

The proposal is the following. For $x>0$ small, let
\[
  p^{[x]}_u=\frac{p_u\cosh(x\,\ut(u))}{M(x)}\quad(u\ne\us),\qquad
  M(x)=\sum_{u\ne\us}p_u\cosh(x\,\ut(u)) .
\]
This is the balanced mixture of the laws of pieces at the tilted parameters $(\rho e^{\pm x},\tau e^{\pm xv_0})$,
restricted to non-steepest steps~\cite[eqs.~(49), (68), (71)]{Spo21}: tilting the parameters by
$(e^{x},e^{xv_0})$ multiplies $p_u$ by $e^{x\ut(u)}$. For a diagonal target $D$ we use $x_D=\varepsilon/\sqrt D$,
for a fixed $\varepsilon>0$, and fix $D_0\ge3$ such that $x_D\le\theta_0/2$ for $D\ge D_0$ (\cref{lem:famwalk}).
Why the $\cosh$: a plain tilt $e^{x\ut}$ would push the walk to the target with steps of the typical size, but
the target law gives a non-negligible weight to profiles made of few large pieces, which a forward tilt
under-represents; the symmetric mixture keeps both kinds of profiles within a constant factor
(\cref{lem:forestbound}).

\begin{remark}[The normaliser of the proposal]\label{rem:normaliser}
We have $M(x)=\frac12(G(x)+G(-x))$, where $G(x)=\sum_{u\ne\us}p_ue^{x\ut(u)}$ is computed from the reduced system at
$(\rho e^{\pm x},\tau e^{\pm xv_0})$. What exactness requires is that the coin below uses the normaliser of the proposal that is
actually sampled. (A certified upper bound $\widehat M\ge M$ may replace $M$ in both, the missing mass of the proposal going to
\textsc{Fail}, \cref{rem:certified}.) The closed form $G(0)\cosh f(x)$, $f=\ln(G/G(0))$, of~\cite[eqs.~(69)--(71)]{Spo21} equals
$M(x)$ when $f$ is odd; in general $f(x)+f(-x)=\sigma^2x^2+O(x^4)$, where $\sigma^2$ is the variance of $\ut$ under $p$ conditioned
on $u\ne\us$. Using it in the coin multiplies the acceptance probability of a profile with $k$ non-steepest pieces by $\omega^k$, where
\[
  \omega=\frac{e^{f(x)}+e^{-f(x)}}{e^{f(x)}+e^{f(-x)}}\le1,\qquad \ln\omega=-\frac{\sigma^2x^2}2+O(x^3);
\]
the inequality is the Cauchy--Schwarz inequality $e^{f(x)+f(-x)}=\E[e^{x\ut}]\,\E[e^{-x\ut}]\ge1$ (under the conditioned law), and it is
strict unless $\ut$ is constant. For a single tree, the output then has law $\pi_n(P)\,\omega^{k(P)}/\E_{\pi_n}[\omega^k]$ instead of
$\pi_n$. With $x=\varepsilon/\sqrt D$ and $\lambda=|\ln\omega|$, $\Lambda=\lambda D$ is bounded, and since $0\le k\le D$,
\[
  \tfrac14e^{-2\Lambda}\,\lambda\,\E_{\pi_n}|k-\E k|\ \le\ d_{\mathrm{TV}}\ \le\ e^{2\Lambda}\,\lambda\,\E_{\pi_n}|k-\E k|
\]
(with $a(k)=e^{-\lambda(k-\E k)}\in[e^{-\Lambda},e^\Lambda]$, $d_{\mathrm{TV}}=\E|a-\E a|/(2\E a)$; compare $|a(k)-a(k')|$ with $\lambda|k-k'|$, and
use $\E|X-\E X|\le\E|X-X'|\le2\E|X-\E X|$ for an independent copy $X'$). So the bias is of order $D^{-1}\E_{\pi_n}|k-\E k|$, which is
expected to be of order $D^{-1/2}$, since $k$ fluctuates on the scale $\sqrt D$; numerically, on \cref{ex:running} with $\varepsilon=1$, it is
about $10^{-3}$ for $n=100$ and decays like $n^{-1/2}$. The correction, $\frac12(e^{f(x)}+e^{f(-x)})$ in place of $\cosh f(x)$, changes
$M(x)^k$ by a bounded factor for $k\le D$: it does not affect the complexity analysis of~\cite{Spo21}, only its exactness. (We read the
mixture of~\cite[eq.~(70)]{Spo21} as correctly balanced; only the normaliser is at stake.)
\end{remark}

Its acceptance factor is defined as follows. For a forest profile $P$ with $K$ roots and diagonal sum $D\ge1$, write $N$
for its non-steepest part, $k=|N|\ge1$ and $k_\star=P_{\us}$, and $p_\star=p_{\us}$. Let
\[
  R_K(P)=K\,\frac{(k+k_\star-1)!}{k!\,k_\star!}\,p_\star^{k_\star}\,M(x_D)^{k}
  \prod_u\cosh\big(x_D\,\ut(u)\big)^{-N_u}.
\]

The following lemma is the profile form of~\cite[eq.~(64)]{Spo21}, for forests with $K$ roots.

\begin{lemma}[Landing on the diagonal]\label{lem:forestland}
Let $K\ge1$ and $D\ge D_0$. Run $\textsc{Unveil}(D)$ for the law $p^{[x_D]}$ and $f=\ut$, with output
$(N,(i,j))$. Say that it \emph{lands} if $i+v_0j=D$ and $k_\star:=j+K\ge0$, and set
$P=N\uplus\{\us^{\,k_\star}\}$. Then $P$ is a forest profile with $K$ roots and diagonal sum $D$, and for every
such profile, $\Prob(\text{lands with profile }P)\cdot R_K(P)=\pi_K(P)$.
\end{lemma}

\begin{proof}
The endpoint of $P$ is $(i+v_0k_\star,\,j-k_\star)=(D+v_0K,-K)$. Since every step of $N$ has $\ut\ge1$, the
partial $\ut$-sums of a word of $\Arr(N)$ reach $D$ exactly at its last step; so, by \cref{thm:unveil}, the walk
lands with non-steepest profile $N$ with probability $|\Arr(N)|\prod_u(p^{[x_D]}_u)^{N_u}$. Multiplying by
$R_K(P)$, the factors $M^k$ and $\cosh$ cancel and we get
$K\frac{(k+k_\star-1)!}{k_\star!\prod_uN_u!}p_\star^{k_\star}\prod_up_u^{N_u}=\frac K{|P|}|\Arr(P)|\prod_up_u^{P_u}$.
\end{proof}

\begin{tool}[Anticipated acceptance~\cite{CR26}]\label{tool:anticipated}
\emph{Problem.} A rejection sampler that writes the walk would accept with a probability that is
uniformly small, here of order $D^{-3/2}$, but explicitly computable on the profile.
\par\smallskip\noindent\emph{Idea.} Accept instead with this probability
multiplied by an explicit factor, as long as the product stays at most $1$: the output law does not change,
and the success probability becomes bounded below. The principle goes back to von Neumann~\cite{vN51}, was used for combinatorial structures by
Arratia and DeSalvo~\cite{AD16} and by Bassino and Sportiello~\cite{BS18}, and was named by Carayol and Rotondo~\cite{CR26}.
\par\smallskip\noindent\emph{Why it fits.} Up to the untilting factor, $R_K(P)/K$ splits as
\[
  \frac{(k+k_\star-1)!}{k!\,k_\star!}\,p_\star^{k_\star}
  =\underbrace{\binom{k+k_\star}{k_\star}p_\star^{k_\star}}_{\text{insertion of the steepest steps}}
  \cdot\underbrace{\frac1{k+k_\star}}_{\text{cyclic lemma}} ,
\]
the two events that a plain sampler would simulate: inserting the steepest steps among the others, and the
rotation being a forest word (with $K$ good rotations, by the cyclic lemma). Neither is simulated: one coin
anticipates both. Since the bound of \cref{lem:forestbound} is explicit, the whole algorithm only relies on
pointwise bounds, never on an average analysis.
\end{tool}

The order $D^{-3/2}$ of the following bound is that of~\cite[\S8]{Spo21}; we give a pointwise version with an explicit constant.

\begin{lemma}[Bound on the acceptance factor]\label{lem:forestbound}
Let $\nu$ be a law on steps (or a subprobability, see \cref{rem:certified}) with $\nu_{\us}>0$ and
$\sum_u\nu_ue^{\theta_0\ut(u)}<\infty$ (for instance $p$, by \cref{lem:famwalk}), and define $R_K$ with $\nu$ in place of $p$. There
is an explicit constant $c>0$, depending only on $\theta_0$, $\varepsilon$, a lower bound on $\nu_{\us}$, a lower bound on
$\sum_{u\ne\us}\nu_u$ and an upper bound on $\sum_u\nu_u\ut(u)^2e^{\theta_0\ut(u)/2}$, such that for
all $K\ge1$, $D\ge D_0$ and forest profiles $P$ with $K$ roots and diagonal sum $D$,
\[
  R_K(P)\le c^{-1}\,K\,D^{-3/2}.
\]
In particular, the same $c$ is valid for every law that satisfies the same three bounds.
\end{lemma}

The proof is in \cref{proof:forestbound}.

The constant is not optimal; Sportiello reaches the same order through a saddle-point analysis, with a
certified near-optimal constant~\cite[App.~C]{Spo21}. In practice, a tighter constant is obtained by a
branch-and-bound over intervals of $k$ in Steps 1--3 (all factors are monotone in $k$). We set
\[
  B(K,D)=c^{-1}KD^{-3/2}\ \text{ for }D\ge D_0,\qquad B(K,D)=1\ \text{ for }0\le D<D_0 .
\]

\begin{algorithm}[ht]
\caption{$\textsc{DockForest}(K,m)$ \quad --- a forest profile with $K\ge1$ roots and size $m$, or \textsc{Fail}}\label{alg:dockforest}
\begin{algorithmic}[1]
\State $D\gets m-v_0K$; \textbf{if} $D<0$ \textbf{return} \textsc{Fail}
\If{$D<D_0$} \Comment{small target}
  \State with probability $\Prob(K\text{ trees have total size }m)$, \Return an exact sample of the profile of $K$ trees conditioned on total size $m$; else \Return \textsc{Fail}
\EndIf
\State run $\textsc{Unveil}(D)$ for $p^{[x_D]}$ and $f=\ut$; \textbf{if} it does not land \textbf{return} \textsc{Fail}
\State \Return $P$ with probability $R_K(P)/B(K,D)$, else \textsc{Fail}
\end{algorithmic}
\end{algorithm}

\Cref{alg:dockforest} is the docking step of Sportiello's Algorithm~4~\cite{Spo21}, run on profiles.

\begin{lemma}[Docking]\label{lem:dockforest}
$\textsc{DockForest}(K,m)$ returns each forest profile $P$ with $K$ roots and size $m$ with probability
exactly $\pi_K(P)/B(K,D)$, $D=m-v_0K$.
\end{lemma}

\begin{proof}
If $D\ge D_0$, the coin is at most $1$ by \cref{lem:forestbound}, and \cref{lem:forestland} concludes. If $D<D_0$,
the output has law $\pi_K/\sum\pi_K$ on the profiles of size $m$, and $\sum\pi_K=\Prob(K\text{ trees have size }m)$.
\end{proof}

The small-target branch is cheap even for large $K$: every tree has at least $v_0$ atoms, so at most $D_0$
trees are not of minimal size. With $\phi(y)=\sum_j\Prob(\text{tree size}=v_0+j)y^j$, the probability is
$[y^D]\phi(y)^K$, computed by binary powering of a polynomial truncated at degree $D_0$, in
$O(D_0^2\log K)$ operations; the profile is then drawn by choosing the non-minimal trees by the recursive
method, and the profile of the minimal ones by one batch of fixed length.

\subsection{The single nonlinear component}\label{sec:single}

Under \cref{hyp:irr}, an object is a forest with $K=1$ (\cref{sec:entropyprofile}), and docking alone is a
complete sampler: repeat $\textsc{DockForest}(1,n)$ until it succeeds, then run $\Fill$. With
$n'=n-v_0$ and $\kappa_n=1/B(1,n')=c\,{n'}^{3/2}$, the coin of line~5 is $\kappa_nR_1(P)$, which is the
acceptance rate of Sportiello's Algorithm~4~\cite{Spo21}.

\begin{theorem}[One critical component]\label{thm:single}
Assume \cref{hyp:irr}. Repeating $\textsc{DockForest}(1,n)$ until success returns a profile of law $\pi_n$; each
attempt succeeds with probability exactly
$\kappa_n\Prob_\rho(|T|=n)=\kappa_n\rho^nZ_n/\tau$, which is bounded
below by~\eqref{eq:DLWper}. With the filling procedures of \cref{ass:fill}, $\Fill(\cdot,1)$ applied to the result solves
\cref{pb:E} exactly in expected time $O(n)$, the profile phase costs $\polylog(n)$ time and random bits, and the
sampler is entropic.
\end{theorem}

\begin{proof}
By \cref{lem:dockforest}, an attempt returns $P$ with probability $\kappa_n\pi_1(P)$; summing over the profiles
of size $n$ gives $\kappa_n\Prob_\rho(|T|=n)$, and the output has law $\pi_1/\sum\pi_1=\pi_n$. The number of attempts is
geometric with parameter bounded below, and each costs one $\textsc{Unveil}$ (\cref{prop:unveilcost}) plus a coin
computed from the support of the profile with $\polylog(n)$ operations. Exactness of the object:
\cref{prop:fill}; entropy: \cref{cor:entropy}.
\end{proof}

\begin{remark}[Comparison with~\cite{Spo21}]\label{rem:spo}
This is Sportiello's Algorithm~4 in which the first phase, which draws $\Theta(n)$ pieces one by one, is replaced
by $\textsc{Unveil}$, and the shuffle and the pieces are postponed to $\Fill$; this is possible because his
acceptance rate only depends on the profile~\cite[eq.~(64)]{Spo21}. The success probability is exact, so only the
pointwise bound of \cref{lem:forestbound} is needed, not the average analysis of~\cite[\S8]{Spo21}.
\end{remark}
\subsection{Linear components: renewals}\label{sec:linear}

Let $\cL$ be a linear critical component and $A_\cL$ an anchor type in it. Every production of a type of $\cL$
has at most one child in $\cL$, so, cut at the $A_\cL$-nodes, an object of type $A_\cL$ is a sequence of
\emph{right steps} (pieces with one $A_\cL$-leaf) followed by one \emph{down piece} (a piece without $A_\cL$-leaf):
\emph{its walk only moves to the right, except for its last step}. This is exactly the Fibonacci walk of
\cref{sec:warmup}, and every ingredient of \cref{sec:docknl} becomes simpler or disappears: there is no cyclic
lemma (every arrangement of the right steps is a tree), no steepest step and no tilt.

\begin{lemma}[Renewal laws]\label{lem:renewal_law}
Let $\cL$ be polar. The right steps contain no type that reaches a critical component, and their weights
$p_u=q_u\rho^{v}$ form a probability distribution with exponential moments in $v$; moreover $v\ge1$ for every right
step.
\end{lemma}

\begin{proof}
The side subtrees of a right step hang from recursive productions, so, by part~(3) of
\cref{thm:classification}, their types reach no critical component, and their generating functions are analytic at $\rho$ (\cref{lem:analytic}); hence the
generating function $P_1(z)$ of the right steps is analytic in a disc of radius $>\rho$, which gives the exponential
moments. $P_1(\rho)$ is the first-return generating function at $A_\cL$ of the irreducible matrix $J_\cL(\rho)$, which
has spectral radius $1$; for an irreducible nonnegative matrix $B$ with $\operatorname{sr}(B_{-A})<1$ (where $B_{-A}$ removes the row
and column of $A$), the first-return sum at $A$ equals $1$ if and only if $\operatorname{sr}(B)=1$ (both are equivalent to
$\det(I-B)=0$, by the Schur complement of $I-B$ with respect to $I-B_{-A}$). Here $\operatorname{sr}(B_{-A})<1$ by strict
monotonicity (PF2). Finally a right step with $v=0$ could be iterated, giving infinitely many objects of the same
size.
\end{proof}

The right part of a polar tree, with profile $N$ and size
$m=\sum_uN_uv(u)$, has weight $\lambda(N)=|\Arr(N)|\prod_up_u^{N_u}$: the probability that the first $|N|$ steps of the
renewal of law $p$ have the profile $N$. Summed over the profiles of size $m$, it is the probability $u(m)\le1$ that the
renewal hits $m$, which tends to $1/\mu$ on the admissible sizes, $\mu$ being the mean size of a right step. \emph{The
weight of a polar tree is flat in its size}, whereas that of a nonlinear critical tree decays like $m^{-3/2}$. Every
simplification below comes from this flatness.

To \emph{dock} a right part, that is, to impose its size $m$, run $\textsc{Unveil}(m)$ for the law $p$ and $f=v$, and fail unless the
walk lands exactly on $m$ (nothing to do if $m=0$).

A free chain is drawn by a Boltzmann sampler, in compressed form. We state it for $R$ chains
at once, as it is also used for the linear top components of \cref{sec:frame}. Let $r=(r_u)$ be weights on continuing
steps, of total $1-h\in[0,1)$, and $s=(s_u)$ weights on last steps, of total $h$ (a last step may be a fictitious
``halt'').

\begin{lemma}[Renewal primitives]\label{lem:lineartrees}
(a) Docking on $m$ returns each profile $N$ of size $m$ with probability exactly $\lambda(N)$.
(b) Draw $G$ with the negative binomial law $\Prob(G=g)=\binom{g+R-1}{g}h^R(1-h)^g$, then a batch of $G$ i.i.d.\
continuing steps of law $r/(1-h)$ and a batch of $R$ i.i.d.\ last steps of law $s/h$ (two batches of fixed length).
This returns the pair of profiles $(N,L)$ with probability equal to the total weight $\prod_ur_u^{N_u}\prod_us_u^{L_u}$
of the sequences of $R$ chains with these profiles. In particular, for $R=1$, continuing weights
$r_u=p_ue^{-\chi v(u)}$ and a halt of weight $h=1-\sum_up_ue^{-\chi v(u)}$, a \emph{free polar tree} has right part $N$,
of size $m$, with probability $h\,e^{-\chi m}\lambda(N)$.
(c) Both cost $\polylog$ of their size in expectation.
\end{lemma}

\begin{proof}
(a) Since $v\ge1$, the walk reaches $m$ exactly at the last step of a word of $\Arr(N)$, and \cref{thm:unveil} gives
the probability $|\Arr(N)|\prod_up_u^{N_u}$. (b) A sequence of $R$ chains with profiles $(N,L)$ is a word of
$\Arr(N)$ cut into $R$ consecutive, possibly empty, blocks, together with a word of $\Arr(L)$: there are
$|\Arr(N)|\binom{g+R-1}{R-1}|\Arr(L)|$ of them, with $g=|N|$, each of weight $\prod r^N\prod s^L$. The procedure returns
$(N,L)$ with probability $\binom{g+R-1}{g}h^R(1-h)^g|\Arr(N)|\prod(r/(1-h))^N|\Arr(L)|\prod(s/h)^L$, which is the same.
(c) \Cref{prop:unveilcost} and the cost of batches.
\end{proof}

When we use free polar trees we take $\chi=1/n$. The tilt plays the role of the proposal $g_K$ of $\textsc{FreeForest}$:
a free polar tree has a size of order $n$, with an exponential tail at that scale, so it can absorb a macroscopic
part of the size, and its factor $h\,e^{-\chi m}$, of order $1/n$, pays in advance for the flatness of its weight.
$\textsc{FreeForest}$ could not be used for linear components: their steepest steps are the last pieces, whose mass $h$
tends to $0$, and the constant $c$ of \cref{lem:forestbound} would degenerate.

The case of a single polar component is the profiled version of leapfrogging~\cite[\S7.1]{DFLS04}, as in the warm-up.

\begin{proposition}[A single linear component]\label{prop:linear}
Assume that the root type lies in a polar component and that every other component is subcritical. Repeat: draw a down
piece of step $(v_\circ,-1)$ with probability $q_{(v_\circ,-1)}\rho^{v_\circ}/P_0(\rho)$, where $P_0$ is the generating function of
the down pieces, and dock the right part on $n-v_\circ$ (fail if $v_\circ>n$). This returns the compressed form of an object of law
$\mu_n$, and each attempt succeeds with probability $\rho^nZ_n/P_0(\rho)$. Under \cref{hyp:principal}, this probability
is bounded below for $n$ large, and the profile phase costs $\polylog(n)$.
\end{proposition}

\begin{proof}
By \cref{lem:lineartrees}(a), an attempt returns $(N,v_\circ)$ with probability
\[
  \frac{\rho^n}{P_0(\rho)}\,q_{(v_\circ,-1)}\,|\Arr(N)|\prod_uq_u^{N_u},
\]
which is $\rho^n/P_0(\rho)$ times the total weight of the objects with this compressed form. Let $g$ be the gcd of the sizes of the right steps and $P$ a common multiple of $g$ and $p$. For any down
piece of step $(v_\circ,-1)$, $\rho^{n'}Z_{n'}\ge q_{(v_\circ,-1)}\rho^{v_\circ}u(n'-v_\circ)$, and every window of $P$ consecutive sizes contains
an $n'$ with $n'-v_\circ\in g\Z$, where $u\ge u_{\min}$ for large arguments (\cref{lem:renewal}). So the sums over windows are bounded
below, and \cref{lem:window} concludes.
\end{proof}

\section{Several critical components: mark, dock, unpoint}\label{sec:iteration}

With several critical components, the size of a large object is shared between several parts: the forests of several
nonlinear sinks, or several polar trees. The sampler of \cref{sec:onecomp} imposes the size on \emph{the} critical part;
here no part is guaranteed to carry it. This section builds one generic iteration that handles every such situation
(\cref{fig:pipeline}): draw a frame with a \emph{mark} pointing to one part, draw the other parts free, dock the marked
part on the remaining size, and remove the bias of the choice by one coin (\cref{thm:mdu}). Exactness is proved once, here,
without any asymptotic estimate; \cref{sec:instances} only has to say what the parts and the marks are, and to bound one
explicit quantity, the mark weight.

\begin{tool}[Docked and free parts]\label{tool:dockfree}
\emph{Problem.} The size $n$ of an object is shared between several parts (forests of several
families, trees of several linear components); conditioning on the total couples all of them.
\par\smallskip\noindent\emph{Idea.} Impose the size on one part only, the \emph{docked} part, and draw all the others
\emph{free}, with their own size distribution, each up to an explicit factor.
\par\smallskip\noindent\emph{Why it fits.} Docking is a first-passage problem for one walk, which unveiling solves in
polylogarithmic time (\cref{sec:unveil}). A free part needs no conditioning at all. Each primitive
returns its output with probability equal to its weight times an explicit factor, which one final
coin removes (\cref{tool:anticipated,tool:mark}).
\end{tool}

Each primitive returns its output with probability equal to its weight times an explicit factor; \cref{tab:primitives}
summarises them. The docking primitives are those of \cref{sec:onecomp}; the free primitive of nonlinear forests is
given in \cref{sec:freeforest}.

\begin{table}[ht]
\centering
\small
\renewcommand{\arraystretch}{1.3}
\begin{tabular}{>{\raggedright\arraybackslash}p{2.6cm}|>{\raggedright\arraybackslash}p{5.6cm}|>{\raggedright\arraybackslash}p{5.6cm}}
 & \textbf{docked on size $m$} & \textbf{free} \\ \hline
nonlinear forest with $K$ roots & $\textsc{DockForest}(K,m)$ returns $P$ w.p.\ $\pi_K(P)/B(K,D)$, $D=m-v_0K$ (\cref{lem:dockforest})
 & $\textsc{FreeForest}(K)$ returns $P$ w.p.\ $\pi_K(P)/C$ (\cref{lem:freeforest}) \\ \hline
polar tree & renewal docking returns $N$ w.p.\ $\lambda(N)$ (\cref{lem:lineartrees}(a))
 & a free polar tree is $N$ w.p.\ $h\,e^{-m/n}\lambda(N)$ (\cref{lem:lineartrees}(b)) \\ \hline
$R$ linear chains & --- & exact weight (\cref{lem:lineartrees}(b)) \\
\end{tabular}
\caption{The primitives on one component. Each returns a profile with probability equal to its weight times an explicit factor,
which the final coin of the iteration removes. The factor $1/B(K,D)\asymp D^{3/2}/K$ of docking compensates the $m^{-3/2}$ decay of
the weight of nonlinear trees; the factor $h\,e^{-m/n}\asymp1/n$ of a free polar tree pays in advance for the flat weight of linear
trees.}
\label{tab:primitives}
\end{table}

\subsection{Frames, slots and the generic iteration}\label{sec:generic}

\begin{tool}[Mark, dock, unpoint]\label{tool:mark}
\emph{Problem.} No single part receives a deterministic share of the size: with two sink families, either one can be
the large one; with two polar trees, the split is uniform. Docking a fixed part would make some outcomes very
unlikely.
\par\smallskip\noindent\emph{Idea.} Choose the docked slot at random, through a mark drawn with the frame, and remove the bias of this
choice at the end by a coin. The bias is explicit: summed over the marks of an outcome, it is the mark weight
$S(\sigma)$, a function of the profiles only. This is the classical pointing operator on combinatorial classes~\cite[\S I.6.2]{FS09}, applied to
slots instead of atoms; pointed classes are drawn by Boltzmann samplers as in~\cite[\S6.3]{DFLS04}, and the final coin
unpoints.
\par\smallskip\noindent\emph{Why it fits.} The mark weight is a sum over the slots of the slot's ``docking cost'' $d_s$: it is large as
soon as \emph{one} slot is large, wherever it is. So a single lower bound $c_0$ holds on all typical outcomes, and the
unpointing coin is bounded below. Like the coins of docking, it is an anticipated acceptance.
\end{tool}

In both regimes of \cref{rem:regimes}, an object is described by a \emph{compressed object}
\[\sigma=\big(\varphi,(x_s)_{s\in\mathcal S(\varphi)}\big),\]
made of:
\begin{itemize}[nosep]
\item a \emph{frame} $\varphi$, the part of the object that does not carry the size;
\item a finite set $\mathcal S(\varphi)$ of \emph{slots}, determined by the frame, and for each slot $s$ a
  profile $x_s$ (the forest of a sink family, or the right part of a polar tree), of size $|x_s|$.
\end{itemize}
Its size is $|\sigma|=|\varphi|+\sum_s|x_s|$, and its \emph{weight} has the product form
\begin{equation}\label{eq:productweight}
  \tpi(\sigma)=w(\varphi)\prod_{s\in\mathcal S(\varphi)}\lambda_s(x_s),
  \qquad\text{with}\qquad\sum_{|\sigma|=n}\tpi(\sigma)=\rho^nZ_n,
\end{equation}
where $\tpi(\sigma)$ is $\rho^{|\sigma|}$ times the total weight of the objects with compressed form $\sigma$; and
an object is rebuilt from its compressed form, with the right law, by the filling procedures
(\cref{sec:complete}). The target is $\pi_n=\tpi/(\rho^nZ_n)$ on $\{|\sigma|=n\}$.

Each frame has a finite set $\mathcal M(\varphi)$ of \emph{marks}, each mark $a$ pointing to a slot
$s(a)$; several marks may point to the same slot. The algorithm will dock the slot of a random mark.

The generic iteration uses the following ingredients:
\begin{enumerate}[nosep,label=(I\arabic*)]
\item\label{it:frame} a \emph{frame sampler}, which returns each pair $(\varphi,a)$, where $a\in\mathcal M(\varphi)$, with
  probability $w(\varphi)\gamma(\varphi)/Z$, where $\gamma(\varphi)>0$ is an explicit \emph{frame factor} and $Z>0$ a constant (and fails
  otherwise);
\item\label{it:free} for each slot, a \emph{free} primitive returning each $x$ of size at most $n$ with probability
  $\lambda_s(x)f_s(x)$, with an explicit \emph{free factor} $f_s$;
\item\label{it:dock} for each slot, a \emph{docking} primitive which, given $m$, returns each $x$ of size $m$ with
  probability $\lambda_s(x)d_s(x)$, with an explicit \emph{docking factor} $d_s$.
\end{enumerate}
The \emph{mark weight} of $\sigma$ is
\begin{equation}\label{eq:markweight}
  S(\sigma)=\gamma(\varphi)\sum_{a\in\mathcal M(\varphi)}d_{s(a)}(x_{s(a)})\prod_{s\ne s(a)}f_s(x_s).
\end{equation}

\begin{algorithm}[ht]
\caption{$\textsc{Iteration}(n)$ \quad --- mark, dock, unpoint; returns a compressed object of size $n$, or \textsc{Fail}}\label{alg:mdu}
\begin{algorithmic}[1]
\State $(\varphi,a)\gets$ frame sampler; \textbf{if} it fails, $\varphi\in\Exc$ or $|\varphi|>n$ \textbf{return} \textsc{Fail} \Comment{$\Exc$: exceptional frames}
\For{each slot $s\ne s(a)$} $x_s\gets$ free primitive of $s$ \Comment{one shot}
\EndFor
\State $m^\ast\gets n-|\varphi|-\sum_{s\ne s(a)}|x_s|$; \textbf{if} $m^\ast<0$ \textbf{return} \textsc{Fail}
\State $x_{s(a)}\gets$ docking primitive of $s(a)$ on $m^\ast$
\State \Return $\sigma$ with probability $c_0/S(\sigma)$, else \textsc{Fail} \Comment{unpointing}
\end{algorithmic}
\end{algorithm}

Any \textsc{Fail} of a primitive or of a coin makes the iteration fail.

\begin{theorem}[Mark, dock, unpoint]\label{thm:mdu}
Let $\Exc$ be a set of frames, and $c_0>0$ be such that $S(\sigma)\ge c_0$ for every compressed object $\sigma$ of size $n$
whose frame is not in $\Exc$ and has at least one mark. Then \cref{alg:mdu} returns each such $\sigma$ with probability
exactly $(c_0/Z)\,\tpi(\sigma)$, and never returns the other compressed objects.
\end{theorem}

\begin{proof}
Fix such a $\sigma$ and a mark $a\in\mathcal M(\varphi)$. The run that returns $\sigma$ after drawing the mark $a$ is unique: the
frame sampler returns $(\varphi,a)$, each free primitive returns $x_s$ (of size at most $n$, since $|\sigma|=n$), the docking
primitive returns $x_{s(a)}$ (its target is then $m^\ast=|x_{s(a)}|$), and the coin accepts. The primitives use independent
randomness, so this run has probability
\[
  \frac{w(\varphi)\gamma(\varphi)}Z\prod_{s\ne s(a)}\lambda_s(x_s)f_s(x_s)\cdot\lambda_{s(a)}(x_{s(a)})d_{s(a)}(x_{s(a)})\cdot\frac{c_0}{S(\sigma)}
  =\frac{c_0}{Z}\,\tpi(\sigma)\,\frac{\gamma(\varphi)\,d_{s(a)}\prod_{s\ne s(a)}f_s}{S(\sigma)},
\]
by~\eqref{eq:productweight}, and the coin is at most $1$ by assumption. Runs with different marks are disjoint events;
summing over $a\in\mathcal M(\varphi)$ gives $(c_0/Z)\tpi(\sigma)$ by~\eqref{eq:markweight}. Frames in $\Exc$ and frames without marks
are never returned by line~1.
\end{proof}

Exactness uses no asymptotic estimate: only the explicit factors, and the explicit lower bound $c_0$. The proof is
the same computation as for the single component (\cref{thm:single}); with a trivial frame, one slot and one mark,
$S(\sigma)=d=1/B(1,n')$ is a constant, and the coin is $1$.

\begin{remark}[Why a sum over the marks, and why whole slots]\label{rem:wholefamily}
For a sink family, the slot is the \emph{whole forest} of the family, and each of its $K_i$ anchors is a mark pointing
to it. Docking only the marked tree, with the other trees of its family free, would make the mark weight depend on
the size of a single tree; since the split of the size between the trees of a family is random at scale $n$, no
constant lower bound would hold. With whole families, a small docked forest simply means that another family is
large, and the sum~\eqref{eq:markweight} stays large.
\end{remark}

\subsection{Free nonlinear forests}\label{sec:freeforest}

A free forest is a forest whose size is not imposed: $K$ independent trees of law $\nu$ (critical, or
subcritical in \cref{sec:frame}), possibly conditioned on a size at most $n$. Its size has a heavy tail, so drawing
it tree by tree is expensive. We \emph{propose} its diagonal sum from an explicit law $g_K$ of the right shape,
dock a forest on it, and absorb $g_K$ in the coin. The procedure is \emph{one-shot}: it returns each forest with
probability exactly its weight divided by a constant $C$ that does not depend on $K$.

We first define the size proposal. Let $L\ge1$ be a cutoff parameter, $D_K=\max(D_0,\lceil K^2/L\rceil)$, and
$D=\lfloor D_K/U^2\rfloor$ with $U$ uniform on $(0,1]$. For $d\ge D_K$,
\begin{align*}
  g_K(d)=\Prob(D=d)&=\sqrt{D_K}\big(d^{-1/2}-(d+1)^{-1/2}\big)\\
  &\ge\frac{\sqrt{D_K}}{2(1+1/d)^{3/2}}d^{-3/2}
  \ge\frac{\sqrt{D_K}}{3.5}\,d^{-3/2}\ge\frac{K}{3.5\sqrt L}\,d^{-3/2},
\end{align*}
using $d\ge D_0\ge3$. The shape $d^{-3/2}$ is that of the size of a critical forest, and the factor $\sqrt{D_K}$ is
what keeps the coin bounded uniformly in $K$, since the acceptance factor is at most $c^{-1}Kd^{-3/2}$.

\begin{algorithm}[ht]
\caption{$\textsc{FreeForest}(K)$ \quad --- one attempt; a forest profile with $K\ge1$ roots (and size $\le n$ if capped), or \textsc{Fail}}\label{alg:freeforest}
\begin{algorithmic}[1]
\State draw a fair bit $b$
\If{$b=0$} \Comment{small-forest branch}
  \State $\Pi_K\gets\sum\{\pi_K(P):D(P)<D_K\ (\text{and size}\le n)\}$, computed lazily (see below)
  \State with probability $2\Pi_K/C$, \Return an exact sample of $\pi_K$ conditioned on $D<D_K$ (and size $\le n$); else \Return \textsc{Fail}
\EndIf
\State $D\gets\lfloor D_K/U^2\rfloor$; \textbf{if} the cap is used and $D+v_0K>n$ \textbf{return} \textsc{Fail}
\State run $\textsc{Unveil}(D)$ for $\nu^{[x_D]}$ and $f=\ut$; \textbf{if} it does not land \textbf{return} \textsc{Fail}
\State \Return $P$ with probability $2R_K(P)/\big(C\,g_K(D)\big)$, else \textsc{Fail}
\end{algorithmic}
\end{algorithm}

In line~4, the coin is decided lazily: a uniform variable is first compared with $2\overline\Pi_K/C$, where
$\overline\Pi_K\ge\Pi_K$ is a certified bound, and $\Pi_K$ is only computed (by dynamic programming and the recursive
method, at a cost polynomial in $K$ and $D_K$) if the variable falls below.

\begin{lemma}[Exactness of $\textsc{FreeForest}$]\label{lem:freeforest}
Let $\nu$ be as in \cref{lem:forestbound}, with constant $c$, and $C=\max(2,7\sqrt L/c)$. For every $K\ge1$ and every
forest profile $P$ with $K$ roots (and size at most $n$ if the cap is used),
$\Prob(\textsc{FreeForest}(K)\text{ returns }P)=\pi_K(P)/C$, where $\pi_K$ is the forest weight for $\nu$.
\end{lemma}

\begin{proof}
Both coins are at most $1$: $\Pi_K\le1$ and $C\ge2$; and for $D\ge D_K$,
$2R_K(P)/(Cg_K(D))\le2c^{-1}KD^{-3/2}\cdot3.5\sqrt LD^{3/2}/(CK)=7\sqrt L/(cC)\le1$. If $D(P)\ge D_K$, $P$ can only
come from the second branch, with probability $\frac12g_K(D)\Prob(\text{lands with }P)\frac{2R_K(P)}{Cg_K(D)}=\pi_K(P)/C$
by \cref{lem:forestland} (whose proof does not use criticality). If $D(P)<D_K$, it can only come from the first,
with probability $\frac12\cdot\frac{2\Pi_K}C\cdot\frac{\pi_K(P)}{\Pi_K}$.
\end{proof}

\begin{remark}[Rules of use]\label{rem:ffrules}
(1) \emph{One shot}: a failure makes the whole iteration fail; repeating until success would renormalise by a
probability that depends on $K$. (2) \emph{One constant}: the same $C$ is used for every call and every family.
(3) \emph{Padding}: when a family has no root, a coin of probability $1/C$ is flipped instead, so that the factor
paid by the free parts does not depend on which part is docked.
\end{remark}

\begin{remark}[Why the cutoff at $K^2/L$]\label{rem:cutoff}
The proposal must dominate the acceptance factor on \emph{every} outcome, and this factor can be of order
$KD^{-3/2}$ even for small $D$. A proposal $\propto KD^{-3/2}$ on all $D\ge1$ has mass about $K$, so $C$ would grow
like $K$. With the cutoff, the proposal has mass $O(1)$, and the forests below it, whose $K$ trees fit in fewer
than $K^2/L$ atoms beyond the minimum, are handled exactly. With $L=1$ and $K=O(1)$ in distribution this is cheap;
when $K$ can be of order $\sqrt n$, we take $L=\log^2n$, and these forests become superpolynomially rare
(\cref{lem:lefttail}).
\end{remark}

As for the cost, the second branch costs one call to $\textsc{Unveil}$, that is, $\polylog(D)$ in
expectation, and $\E[\log^k(D_K/U^2)]<\infty$ for every $k$. The first branch is analysed in \cref{sec:runtime}.
\subsection{Exceptional branch and mixtures}\label{sec:exceptional}

\Cref{thm:mdu} needs the lower bound $S(\sigma)\ge c_0$ on \emph{every} outcome outside $\Exc$. Outcomes where it fails are
rare, but they must still be produced with the right probability.

\begin{tool}[Exceptional branch, mixture]\label{tool:exceptional}
\emph{Problem.} A coin must be at most $1$ on every outcome, including outcomes of tiny probability where the bound
fails (a huge frame); and some specifications have two disjoint kinds of outcomes, each with its own iteration.
\par\smallskip\noindent\emph{Idea.} Gather the bad outcomes in an \emph{exceptional region}, entered with an explicit, superpolynomially small
probability, and sample it there by a slow exact method. Combine two exact iterations by a mixture whose weights
equalise their constants.
\par\smallskip\noindent\emph{Why it fits.} Both only need explicit upper bounds and the constants of the iterations, never the normaliser
$\rho^nZ_n$. The slow method costs a polynomial in $n$, times a superpolynomially small probability.
\end{tool}

\begin{lemma}[Exceptional branch]\label{lem:exceptional}
Let $I$ be an iteration that returns each $\sigma\notin E$ of size $n$ with probability $c\,\tpi(\sigma)$, and never returns an element of
$E$. Let $W_E=\sum_{\sigma\in E,|\sigma|=n}\tpi(\sigma)$, $\overline W_E\ge W_E$ an explicit bound, and
$\varepsilon=c\overline W_E/(1+c\overline W_E)$. The procedure ``with probability $\varepsilon$: compute $W_E$, and with probability
$(1-\varepsilon)cW_E/\varepsilon$ return an exact sample of $\tpi$ on $E\cap\{|\sigma|=n\}$, else fail; otherwise run $I$'' returns
every $\sigma$ of size $n$ with probability $(1-\varepsilon)c\,\tpi(\sigma)$.
\end{lemma}

\begin{proof}
The coin is at most $1$ since $(1-\varepsilon)c\overline W_E=\varepsilon$. For $\sigma\in E$ the probability is
$\varepsilon\cdot\frac{(1-\varepsilon)cW_E}\varepsilon\cdot\frac{\tpi(\sigma)}{W_E}$; for $\sigma\notin E$ it is $(1-\varepsilon)c\tpi(\sigma)$.
\end{proof}

The value $W_E$ is only computed in the branch, which is entered with probability $\varepsilon\le c\overline W_E$.

\begin{lemma}[Mixture]\label{lem:mixture}
Let $I_A$ and $I_B$ return each $\sigma$ of size $n$ with probability $c_A\tpi(\sigma)\mathbf 1[\sigma\in R_A]$ and
$c_B\tpi(\sigma)\mathbf 1[\sigma\in R_B]$, where $R_A$ and $R_B$ partition a set $R$. With $\alpha=c_B/(c_A+c_B)$, running $I_A$ with
probability $\alpha$ and $I_B$ otherwise returns each $\sigma\in R$ with probability $c_\ast\tpi(\sigma)$, where
$c_\ast=\frac{c_Ac_B}{c_A+c_B}\ge\frac12\min(c_A,c_B)$.
\end{lemma}

\begin{proof}
$\alpha c_A=(1-\alpha)c_B=c_\ast$.
\end{proof}

\section{Where the size goes: the two regimes}\label{sec:instances}

\begin{figure}[ht]
\centering
\begin{tikzpicture}[>=Stealth,font=\small,lab/.style={font=\scriptsize},
  zz/.style={thick,red!70!black,decorate,decoration={zigzag,amplitude=1pt,segment length=4pt}}]
\def\h{0.6}
\node[anchor=west,font=\small\bfseries] at (0,4.9) {nonlinear sinks: one family takes almost all the size};
\filldraw[thick,fill=green!15] (0.25,4.45) -- (0.02,3.85) -- (0.48,3.85) -- cycle;
\foreach \x in {0.12,0.25,0.38} \fill[blue!70!black] (\x,3.85) circle (0.8pt);
\filldraw[fill=blue!25,draw=blue!50!black] (1.2,4.4) -- (1.05,3.95) -- (1.35,3.95) -- cycle;
\filldraw[fill=blue!25,draw=blue!50!black] (5.8,4.45) -- (3.6,3.75) -- (8.0,3.75) -- cycle;
\filldraw[fill=blue!25,draw=blue!50!black] (10.0,4.4) -- (9.85,3.95) -- (10.15,3.95) -- cycle;
\filldraw[fill=blue!25,draw=blue!50!black] (10.6,4.4) -- (10.5,4.1) -- (10.7,4.1) -- cycle;
\filldraw[fill=orange!30,draw=orange!60!black] (11.35,4.4) -- (11.25,4.1) -- (11.45,4.1) -- cycle;
\filldraw[fill=orange!30,draw=orange!60!black] (11.75,4.4) -- (11.65,4.15) -- (11.85,4.15) -- cycle;
\draw[decorate,decoration={brace,amplitude=4pt}] (0,3.0) -- node[above=3pt,lab,fill=white,inner sep=1pt] {size $n$} (12,3.0);
\filldraw[thick,fill=green!15] (0,2.2) rectangle (0.5,2.2+\h);
\filldraw[thick,fill=blue!25] (0.5,2.2) rectangle (11.1,2.2+\h);
\filldraw[thick,fill=orange!30] (11.1,2.2) rectangle (12,2.2+\h);
\node[lab] at (0.25,2.5) {fr.};
\node at (5.8,2.5) {forest of family 1 (all its trees)};
\node[lab] at (11.55,2.5) {fam.\,2};
\draw[<-,thick,red!70!black] (5.8,2.15) -- (5.8,1.6) node[below,lab,align=center] {marked: \emph{docked} on the size\\ left by the frame and family 2};
\draw[<-,thick,gray!60!black] (11.55,2.15) -- (11.55,1.6) node[below,lab] {\emph{free}};
\node[lab,anchor=east] at (12,0.75) {weight of a tree of size $m$: $\asymp m^{-3/2}$};
\begin{scope}[yshift=-5.0cm]
\node[anchor=west,font=\small\bfseries] at (0,4.9) {polar components: the polar trees share the size evenly};
\filldraw[thick,fill=green!15] (0.25,4.45) -- (0.02,3.85) -- (0.48,3.85) -- cycle;
\draw[zz] (0.7,4.1) -- (4.0,4.1); \filldraw[thick,fill=green!15] (4.1,4.3) -- (3.95,3.9) -- (4.25,3.9) -- cycle;
\draw[zz] (4.6,4.1) -- (8.4,4.1); \filldraw[thick,fill=green!15] (8.5,4.3) -- (8.35,3.9) -- (8.65,3.9) -- cycle;
\draw[zz] (9.0,4.1) -- (11.6,4.1); \filldraw[thick,fill=green!15] (11.7,4.3) -- (11.55,3.9) -- (11.85,3.9) -- cycle;
\node[lab,green!40!black] at (10.3,4.55) {down pieces belong to the frame};
\draw[decorate,decoration={brace,amplitude=4pt}] (0,3.0) -- node[above=3pt,lab,fill=white,inner sep=1pt] {size $n$} (12,3.0);
\filldraw[thick,fill=green!15] (0,2.2) rectangle (0.5,2.2+\h);
\filldraw[thick,fill=red!18] (0.5,2.2) rectangle (4.3,2.2+\h);
\filldraw[thick,fill=red!30] (4.3,2.2) rectangle (8.7,2.2+\h);
\filldraw[thick,fill=red!18] (8.7,2.2) rectangle (12,2.2+\h);
\node[lab] at (0.25,2.5) {fr.};
\node at (2.4,2.5) {right part 1}; \node at (6.5,2.5) {right part 2}; \node at (10.35,2.5) {right part 3};
\draw[<-,thick,red!70!black] (6.5,2.15) -- (6.5,1.6) node[below,lab,align=center] {marked: \emph{docked} on the size\\ left by the others};
\draw[<-,thick,gray!60!black] (2.4,2.15) -- (2.4,1.6) node[below,lab] {\emph{free}};
\draw[<-,thick,gray!60!black] (10.35,2.15) -- (10.35,1.6) node[below,lab] {\emph{free}};
\node[lab,anchor=east] at (12,0.75) {weight of a right part of size $m$: $\asymp1$ (flat)};
\end{scope}
\end{tikzpicture}
\caption{Where the size goes, in a typical object of size $n$; each bar has length $n$, and the icons above it show what its blocks
are. Top: with nonlinear sinks, the slots are the forests of the sink families, hanging from the anchors (dots) of the frame. The
weight of a tree of size $m$ decays like $m^{-3/2}$, so one forest, and within it one tree, carries almost all the size. Bottom: with
polar components, the slots are the right parts of the polar trees (zigzags), whose down pieces belong to the frame. Their weight is flat
in their size, so they share the size evenly. In both cases, the iteration docks the marked slot on the size left by the frame and the
other slots, which are drawn free, and one coin removes the bias of the mark (\cref{thm:mdu}).}
\label{fig:regimes}
\end{figure}
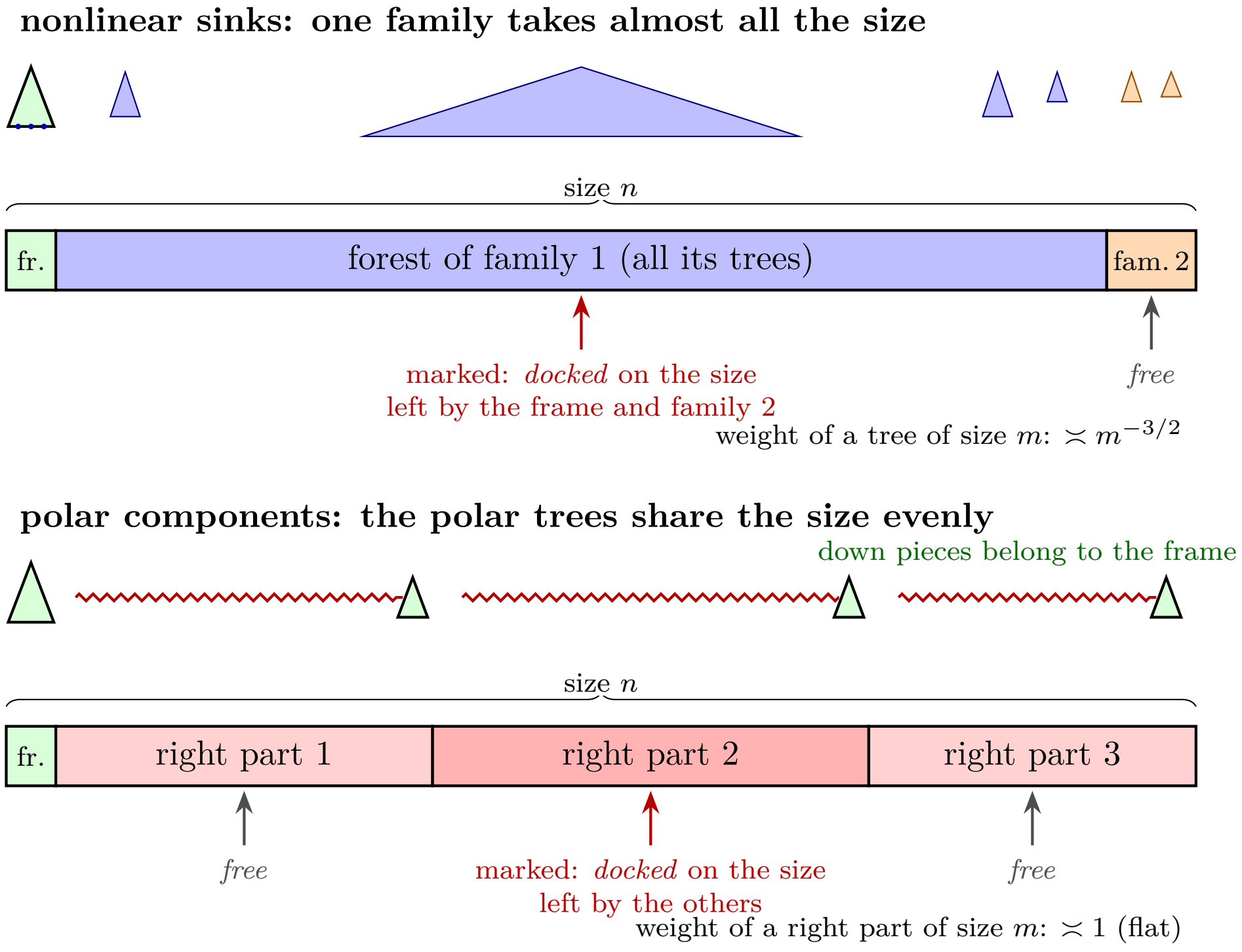

By \cref{rem:regimes}, the size of a large object goes into the forests of the nonlinear sinks, or into the trees of the
polar components (\cref{fig:regimes}). Each regime is an instance of \cref{thm:mdu}: we say what the slots, the marks and the
factors are, and prove the lower bound $c_0$ on the mark weight. We start with a heuristic description of large objects
(\cref{sec:shape}), which explains the choice of the parameters; it is not used in the proofs. \Cref{sec:frame} builds the
frame sampler; it is the most technical part of the algorithm, and what the two instances need from it is summarised by
\cref{lem:frame}.

\subsection{What a large object looks like}\label{sec:shape}

\Cref{fig:dag} shows the typical scales on an example. The rules are the following.

\begin{itemize}[nosep,leftmargin=*]
\item A forest of $R$ critical trees of a nonlinear component carries about $R^2$ atoms, and it
  emits a number of roots towards each critical component below it proportional to that mass (``roots squared'').
\item Conditioned on the total size $n$, the deepest sinks carry the size, and the scales are fixed from the bottom of the
  DAG upwards, towards the root (\cref{fig:dag}), by the previous rule read backwards: forests that carry $M$ atoms need about
  $\sqrt M$ roots, emitted by about $\sqrt M$ atoms of the component just above. Along a longest chain of $H$ components, a
  component of depth $d$ therefore carries about $n^{2^{-(H-d)}}$ atoms: the deepest sinks carry $\Theta(n)$ atoms, entered by about
  $\sqrt n$ roots each, which come from about $\sqrt n$ atoms of the components above them. So the components near the top carry more atoms than their
  typical $O(1)$ roots would give (about $n^{1/4}$ at depth~$1$ in \cref{fig:dag}): this is a deviation forced by the conditioning on
  the total size, not the typical regime of a forest with few roots. Several deepest sinks share $n$ randomly; a shallow sink is macroscopic with polynomial probability; a top
  component is macroscopic only with exponentially small probability (a mass $\varepsilon n$ would emit about $\varepsilon n$ roots,
  whose forests would need $(\varepsilon n)^2\gg n$ atoms).
\item A linear top component is a chain whose pieces emit roots towards the components
  below. Its length has a flat weight, and it is cut by the same rule: $\ell$ pieces emit about $\ell$ roots, which need
  about $\ell^2$ atoms, so $\ell\approx\sqrt n$. For $C=z/(1-zN)$ with $\rho N(\rho)=1$, an object of size $n$ is a chain of
  about $\sqrt n$ pieces carrying $\sqrt n$ critical $N$-trees, and $\rho^nZ_n\asymp n^{-1/2}$.
\item Given a frame with $j$ polar trees, the leftover size is shared between their right parts, whose
  weights are flat: there are about $n^{j-1}$ ways to share it, so frames with many polar trees dominate, and the split
  is asymptotically uniform.
\end{itemize}

In every case where a top component exists, the frame has about $\sqrt n$ sink anchors; this is why it is tilted with
$\vartheta\approx1/\sqrt n$ (\cref{tool:tilt}), and why the exceptional region is $\{K>K_0\}$ with $K_0$ slightly above $\sqrt n$.

\subsection{The frame: tilted, pointed, compressed}\label{sec:frame}

It remains to sample frames. When the frame contains no critical component it is small, and it is drawn directly by
a Boltzmann sampler. When it contains \emph{top components} (\cref{def:kinds}), it is itself critical: its number of
sink anchors has a heavy tail, and pointing it at an anchor is not even possible (the pointed frame has infinite
weight). This subsection builds a sampler for all frames; the instances below only use \cref{alg:frame}, through
\cref{lem:frame}.

\begin{tool}[Tilting the frame]\label{tool:tilt}
\emph{Problem.} The frame contains critical components; its pointed version has infinite weight, and its number $K$
of sink anchors must anyway stay at the scale $\sqrt n$ at which the forests below can fit in the size.
\par\smallskip\noindent\emph{Idea.} Tilt exponentially: multiply the frame weight by $e^{-\vartheta K}$ with $\vartheta\approx1/\sqrt n$: this lowers the value of every sink
anchor from $\tau_i$ to $\tau_ie^{-\vartheta}$, which makes every top component strictly subcritical
(\cref{lem:topsubcritical}). The tilt is an explicit factor of the frame factor $\gamma$, removed by the unpointing coin
with no extra step.
\par\smallskip\noindent\emph{Why it fits.} Outcomes with $K\gg\sqrt n$ are anyway exponentially rare (their forests would need $K^2\gg n$
atoms), so the tilt only costs a constant on the outcomes that matter, and the rare ones go to the exceptional region.
A tilted frame is a subcritical multitype Galton--Watson tree, so it can be pointed along a spine and drawn in
compressed form, component by component.
\end{tool}

Fix an anchor type $A_S$ in each top component $S$ (the root type if it lies in one). The
frame is cut further at every non-root node whose type is a top anchor, and, in the polar regime, at the
roots of polar trees (\cref{sec:polarmark}). The part containing the root is the \emph{root piece}, of sort
$\diamond$; the other parts are \emph{frame pieces of sort $S$} (rooted at an $A_S$-node) or, in the polar regime,
\emph{down pieces of sort $\cL$}. A frame piece $u$ records its number of atoms $v(u)$, its number $c_{S'}(u)$ of
children of each top sort $S'$, its number $c_\cL(u)$ of polar trees of each polar family, and its number $k_i(u)$
of sink anchors of each family $i$; $|k(u)|=\sum_ik_i(u)$. The frame is a multitype tree of frame pieces, with
$t=\sum v(u)$ atoms and $K_i=\sum k_i(u)$ anchors of family $i$.

We now define the tilted values. For $\vartheta\ge0$, freeze the variable of every sink anchor of family $i$ at
$\tau_ie^{-\vartheta}$, and, in the polar regime, multiply the value of every polar anchor of family $\cL$ by a
\emph{bias} $1/h_\cL$ (\cref{sec:polarmark}). Let $Y^\vartheta_T$, for $T\in\{\diamond\}\cup\{S\}\cup\{\cL\}$, be the total weight of
the frames rooted at a piece of sort $T$, computed at $z=\rho$ with these values. The \emph{tilted piece laws} are
\[
  \nu_T(u)=\frac{W(u)\,\rho^{v(u)}\prod_{T'}\big(Y^\vartheta_{T'}\big)^{c_{T'}(u)}\prod_i\big(\tau_ie^{-\vartheta}\big)^{k_i(u)}}{Y^\vartheta_T},
\]
where $T'$ ranges over the top sorts and the polar families. They are probability distributions, since
$Y^\vartheta$ satisfies the decomposition of a frame at its root piece, and over the pieces of a frame the factors
$Y^\vartheta_{T'}$ telescope:
\begin{equation}\label{eq:toptilt}
  \prod_{\text{pieces of }\varphi}\nu(u)=\frac{w(\varphi)\,e^{-\vartheta K}\,\beta(\varphi)}{Y^\vartheta_\diamond},
  \qquad \beta(\varphi)=\prod_{\text{polar trees }b}\frac1{h_b},
\end{equation}
where $w(\varphi)$ is $\rho^{|\varphi|}$ times the weight of the frame, the sink anchors counting for $\tau_i$ each (their forests
are slots, or are added to the frame in the polar regime, see below). So the tilted, biased frame is a multitype
Galton--Watson tree of frame pieces with offspring laws $\nu$. Let $M_\vartheta$ be its mean matrix on the top sorts,
$(M_\vartheta)_{S,S'}=\E_{\nu_S}[c_{S'}]$.

\begin{lemma}[The tilted frame is subcritical]\label{lem:topsubcritical}
Assume \cref{hyp:wf,hyp:infinite}, and $\vartheta>0$ (or $\vartheta=0$ if there is no top component). The values $Y^\vartheta$ are finite,
the spectral radius of $M_\vartheta$ is $<1$, and the frame piece laws have exponential tails.
\end{lemma}

\begin{proof}
Process the components from the bottom of the DAG upwards. Values of types that reach no sink anchor and no top
component are unchanged and finite, except for the types that reach a polar component, whose values are
replaced, at polar anchors, by the finite values of the frame (down pieces) times a constant bias.
\emph{Nonlinear top component $S$.} Its values at $\vartheta=0$ are finite (\cref{lem:infinite}). With the sink anchors lowered,
the least fixed point is, by monotonicity, componentwise at most its value at $\vartheta=0$, and strictly smaller on every
type that reaches a sink anchor, in particular on all of $S$: all values are positive, so the value of a type strictly decreases as soon
as one of its productions contains a sink anchor or a type whose value strictly decreases, and this propagates along every path that
leads to a sink anchor. The entries of $J_S$ are polynomials with nonnegative
coefficients in these values, and since $S$ is nonlinear, some entry contains the value of a type of $S$, hence
strictly decreases. As $J_S$ is irreducible, (PF2) gives a spectral radius $<1$.
\emph{Linear top component $S$.} Write $\vY_S=A\vY_S+\mathbf b$. The entries of $A$ only involve values of components
below $S$ in recursive productions, which are finite (\cref{thm:classification}(2)) and, at least one of them,
strictly decreased by the tilt, since some recursive production contains a type reaching a critical component,
hence a sink anchor. So $\operatorname{sr}(A)<1$, and $\vY^\vartheta_S=(I-A)^{-1}\mathbf b$ is finite, $\mathbf b$ being finite by induction.
\emph{Subcritical components.} Their recursive productions only see finite values (\cref{cor:recursive}), which can only
decrease, so they stay subcritical, and their values are finite by the argument of \cref{lem:subfinite}.
Next, the pieces of sort $S$ are generated by the system in which $A_S$ (and the other anchors) are variables;
it is subcritical at the tilted point, as in~\cite[Lemma~3]{Spo21}, so its solution is analytic there, and the piece
laws have exponential tails. Finally, $M_\vartheta$ is triangular for a topological order of the top sorts (one sort per
component), and its diagonal entry $m_S=\E_{\nu_S}[c_S]$ is the first-return weight at $A_S$ of the Jacobian block $J_S$ at the
tilted values; by the Schur-complement argument of \cref{lem:renewal_law}, $m_S<1$ because $\operatorname{sr}(J_S)<1$.
\end{proof}

When the marks are the sink anchors (\cref{sec:sinkmark}), the frame must be drawn
together with a uniform anchor, with probability proportional to $w(\varphi)e^{-\vartheta K}$ per anchor. For a sort $T$, let
$a_T$ be the expected number of sink anchors of a $\nu$-tree rooted at sort $T$; by \cref{lem:topsubcritical},
$a=(I-M_\vartheta)^{-1}\kappa$ with $\kappa_T=\E_{\nu_T}|k|$, and $a_T=\E_{\nu_T}\big[|k(u)|+\sum_{S'}c_{S'}(u)a_{S'}\big]$.

This is done along a spine, by the classical size-biased (Kesten) tree of a multitype branching process~\cite{KLPP97},
written for one marked anchor. Starting from the root piece, draw each \emph{spine piece} of sort $T$ from the size-biased law
$\hat\nu_T(u)=\nu_T(u)\big(|k(u)|+\sum_{S'}c_{S'}(u)a_{S'}\big)/a_T$; then either mark one of its $|k(u)|$ anchors (weight $1$
each), which ends the spine, or continue into one of its $c_{S'}(u)$ children of sort $S'$ (weight $a_{S'}$ each). Draw every
other piece independently from $\nu$. Then the pair (frame, marked anchor) has probability
\begin{equation}\label{eq:spine}
  \frac{w(\varphi)\,e^{-\vartheta K}}{a_\diamond Y^\vartheta_\diamond}.
\end{equation}
Indeed, given the frame and the mark, the spine is determined. Each spine piece contributes
$\nu_T(u)(|k(u)|+\sum c_{S'}a_{S'})/a_T$ times the probability of the choice made, which is its weight divided by
$|k(u)|+\sum c_{S'}a_{S'}$. The weight $a_{S'}$ of a choice cancels the denominator of the next spine piece, and the last
choice has weight $1$. What remains is $\prod_{\text{pieces}}\nu(u)/a_\diamond$, and~\eqref{eq:toptilt} concludes.

When the frame is critical, it has about $\sqrt n$ anchors, and the
spine has about $\vartheta^{-1/2}$ pieces in the components adjacent to the sinks: neither can be written piece by piece. Both
are drawn as profiles.
\begin{itemize}[nosep,leftmargin=*]
\item The spine is drawn segment by segment. Consecutive spine pieces of the same sort $S$ form a \emph{segment}. At each
  spine piece the segment continues with probability $m_S=(M_\vartheta)_{S,S}$, independently of the past; so the length $G$ of a
  segment (without its last piece) is geometric, $\Prob(G=g)=(1-m_S)m_S^g$, its pieces are i.i.d.\ with law
  $\nu_S(u)c_S(u)/m_S$ (one batch of fixed length), and its last piece is drawn with law proportional to
  $\nu_S(u)\big(|k(u)|+\sum_{S'\ne S}c_{S'}(u)a_{S'}\big)$, together with its choice. The order of the pieces of a segment and the
  child that continues the spine at each of them are uniform given the profile, and drawn at the reconstruction.
\item Given the spine, the rest of the frame consists of independent $\nu$-trees. Process the
  top sorts in a topological order. When sort $S$ is processed, its number $R_S$ of free roots is known. If $S$ is
  nonlinear, the forest of $R_S$ $\nu_S$-trees is drawn by \emph{one} call to $\textsc{FreeForest}(R_S)$ for the step law
  $\nu_S$ (without size cap), with steps defined below, or a padding coin if $R_S=0$. If $S$ is linear, a $\nu_S$-tree is a
  chain, and the $R_S$ chains are drawn by \cref{lem:lineartrees}(b) with continuing weights $\nu_S(u)c_S(u)$ and last weights
  $\nu_S(u)(1-c_S(u))$, exactly, with no constant $C$. The root piece and the down pieces, of which there are
  boundedly many (\cref{thm:classification}(4)), are drawn one by one.
\end{itemize}

It remains to define the diagonal coordinate of frame pieces. A frame piece with one child of its own sort and no atom may carry
anchors, so its step would have first coordinate $0$ and height $0$, and \cref{lem:diag} would fail. We therefore measure
frame pieces of a nonlinear sort $S$ by their number of \emph{nodes} $\eta(u)\ge1$ (excluding the leaves that are roots of other
pieces or anchors). Their steps are $(\eta(u),c_S(u)-1)$; with $\eta_0=\min\{\eta(u):c_S(u)=0\}$, every step other than
$(\eta_0,-1)$ has diagonal coordinate $\eta(u)+\eta_0(c_S(u)-1)\ge1$. Atoms, anchors and children of other sorts are recorded as
extra coordinates of the profile. Several pieces may share the projection $(\eta_0,-1)$ while differing in these extra
coordinates; they form the \emph{steepest class}, which plays the role of the steepest step: $p_\star$ is its total mass, docking inserts
$k_\star$ pieces of the class, and their split among its members is one multinomial draw, given $k_\star$. Condition (ii) of
\cref{sec:unveil} holds in its polynomial form, since a piece with $\eta$ nodes has at most $a\eta$ children.

\begin{lemma}[Uniform constants]\label{lem:uniformc}
Let $\vartheta_\star=1$. The constant $c$ and the threshold $D_0$ of \cref{lem:forestbound} can be chosen uniformly over the laws
$p^{(i)}$ of the sink families and the piece laws $\nu_S$ of the nonlinear top sorts, for all $\vartheta\in[0,\vartheta_\star]$. They are
computed once, from values at $\vartheta=0$ and at $\vartheta=\vartheta_\star$, and do not depend on $n$. More generally, every
exponential moment of $\nu_S$ that is finite at $\vartheta=0$ is bounded uniformly in $\vartheta\in[0,\vartheta_\star]$.
\end{lemma}

\begin{proof}
The sink families do not depend on $\vartheta$. Fix a nonlinear top sort $S$ and write $\nu_S(u)=N_u(\vartheta)/Y^\vartheta_S$, where
$N_u(\vartheta)$ is the numerator in the definition of $\nu_S$.
First, every value $Y^\vartheta_T$ is the least fixed point of a positive polynomial system that depends on $\vartheta$ only
through the anchor values $\tau_ie^{-\vartheta}$; its Kleene iterates are nonincreasing in $\vartheta$, hence so is their limit, and so is
$N_u(\vartheta)$, a product of such values with nonnegative exponents.
Moreover, a nonlinear sort reaches no linear critical component (\cref{thm:classification}(4)), so the values involved in
$\nu_S$ are values of nonlinear top components or of sinks, which are finite at $\vartheta=0$ (\cref{lem:infinite}).
Consequently, for $\vartheta\in[0,\vartheta_\star]$ we have $Y^{\vartheta_\star}_S\le Y^\vartheta_S\le Y^0_S$; so, with $N_\star$ the total of $N_u$ over
the steepest class and $f\ge0$ any function of the pieces,
\[
  \nu_S(\text{steepest})\ge\frac{N_\star(\vartheta_\star)}{Y^0_S},\qquad
  \nu_S(\text{other pieces})\ge\frac{\sum_{u\notin\text{steepest}}N_u(\vartheta_\star)}{Y^0_S},
\]
\[
  \E_{\nu_S}\big[e^{f(u)}\big]\le\frac{\sum_uN_u(0)\,e^{f(u)}}{Y^{\vartheta_\star}_S}.
\]
The pieces of sort $S$ are generated by the system in which $A_S$ is a variable, which is subcritical at $\vartheta=0$ (the block of $S$
without $A_S$ has spectral radius $<1$ by (PF2)); so $\sum_uN_u(0)e^{\theta_0\ut(u)}<\infty$ for some explicit $\theta_0>0$, certified by a
post-fixed point. Since $y^2e^{-\theta_0y/2}\le(4/(e\theta_0))^2$ for $y\ge0$, the three bounds required by \cref{lem:forestbound} hold
uniformly in $\vartheta$, with right-hand sides that only involve values at $\vartheta=0$ (bounded above by post-fixed points) and at
$\vartheta_\star$ (bounded below by Kleene iterates), see~\eqref{eq:postfixed}; and $D_0$ only depends on $\theta_0$ and $\varepsilon$.
\end{proof}

So exactness never relies on a non-explicit threshold: the constants used for a given $n$ are valid as soon as $\vartheta\le\vartheta_\star$,
that is, for $n\ge3$ with the parameters of \cref{sec:sinkmark,sec:polarmark}. The price is that the ratio $Y^0_S/Y^{\vartheta_\star}_S$
enters $c$, so that the constant may be poor; this only affects the running time by a constant factor.

\Cref{alg:frame} summarises the frame sampler. It has two modes: \emph{pointed}, when the marks are sink anchors, and
\emph{unpointed}, when the marks are polar trees (the mark is then chosen by rejection, \cref{sec:polarmark}).

\begin{algorithm}[ht]
\caption{$\textsc{Frame}(\vartheta)$ \quad --- a frame in compressed form, with a marked anchor in the pointed mode}\label{alg:frame}
\begin{algorithmic}[1]
\If{pointed mode} \Comment{the spine, one segment per round}
  \State $T\gets\diamond$
  \Loop
    \State $G\gets$ geometric of parameter $1-m_T$ ($m_\diamond=0$); profile of $G$ i.i.d.\ pieces of law $\nu_T(u)c_T(u)/m_T$
    \State draw the last piece $u$ and its choice, with law $\propto\nu_T(u)\big(|k(u)|+\sum_{S'\ne T}c_{S'}(u)a_{S'}\big)$
    \State \textbf{if} the choice is an anchor of $u$: mark it and \textbf{exit}; \textbf{else} $T\gets$ the sort of the chosen child
  \EndLoop
\Else\ draw the root piece from $\nu_\diamond$
\EndIf
\For{each sort, in topological order} \Comment{off-spine parts}
  \State nonlinear top sort $S$: $\textsc{FreeForest}(R_S)$ for $\nu_S$, or a padding coin if $R_S=0$
  \State linear top sort $S$: $R_S$ free chains (\cref{lem:lineartrees}(b))
  \State polar family $\cL$: each of its down pieces from $\nu_\cL$
\EndFor
\If{unpointed mode} \textbf{for} each sink family $i$: $P_i\gets\textsc{FreeForest}_i(K_i)$ with size cap $n$, or a padding coin if $K_i=0$
\EndIf
\State \Return the profiles of the segments and of the off-spine forests, the explicit pieces, and the mark
\end{algorithmic}
\end{algorithm}

\begin{lemma}[The frame sampler]\label{lem:frame}
Let $q_{\mathrm{top}}$ be the number of nonlinear top sorts. In the pointed mode, \cref{alg:frame} returns each frame $\varphi$ with each
of its $K$ anchors marked, with probability $w(\varphi)e^{-\vartheta K}C^{-q_{\mathrm{top}}}/(a_\diamond Y^\vartheta_\diamond)$. In the unpointed mode, where the frame
also contains the forests of the $r$ sink families (and $w(\varphi)$ their forest weights $\pi^{(i)}_{K_i}(P_i)$), it returns each frame of size
at most $n$ with probability $w(\varphi)e^{-\vartheta K}\beta(\varphi)C^{-q_{\mathrm{top}}-r}/Y^\vartheta_\diamond$.
\end{lemma}

\begin{proof}
In the pointed mode, the spine has the law~\eqref{eq:spine}, and the segments are drawn with their exact joint law
(geometric length, i.i.d.\ pieces, last piece). Given the spine (or the root piece), the off-spine parts are independent;
each forest of a nonlinear sort is produced with its $\nu$-weight divided by $C$, or the padding coin $1/C$
(\cref{lem:freeforest}), each forest of chains with its exact $\nu$-weight (\cref{lem:lineartrees}), and each explicit piece with
its $\nu$-probability. Multiplying, we get $\prod\nu$ over the frame pieces, times the spine factor $1/a_\diamond$ in the pointed mode,
divided by $C^{q_{\mathrm{top}}}$; conclude with~\eqref{eq:toptilt}. In the unpointed mode, the sink forests contribute
$\prod_i\pi^{(i)}_{K_i}(P_i)/C$ (\cref{lem:freeforest}, with padding), which turns the factors $\tau_i^{K_i}$ of $w$ into the weight of the
forests.
\end{proof}

With no top component ($\vartheta=0$, no top sort), the frame is the root piece and the down pieces, drawn explicitly: in the
pointed mode, the root piece is drawn from the size-biased law $\hat\nu_\diamond$, which is the pointed Boltzmann sampler
of~\cite[\S6.3]{DFLS04}; it has a specification without pointing, and is drawn in $O(1)$ expected time.

\begin{remark}[Certified values instead of exact ones]\label{rem:certified}
The values $Y^\vartheta$ depend on $n$ and, as $\vartheta\to0$, the tilted system approaches criticality. The sampler never needs them
exactly. Let $\widehat Y$ be a post-fixed point of the system that defines $Y^\vartheta$, so that $\widehat Y\ge Y^\vartheta$
by~\eqref{eq:postfixed}, and define $\widehat\nu_T$ as $\nu_T$ with $\widehat Y$ in place of $Y^\vartheta$. Then $\sum_u\widehat\nu_T(u)\le1$,
since the numerators add up to the right-hand side of the system evaluated at $\widehat Y$; and the telescoping~\eqref{eq:toptilt} still
holds, with $\widehat Y_\diamond$ in place of $Y^\vartheta_\diamond$, since it only uses that every non-root piece divides by the factor
$\widehat Y_{T'}$ contributed by its parent, not that $\widehat Y$ is a fixed point. So we draw from the subprobability $\widehat\nu$ and
send its missing mass to \textsc{Fail}; in a batch or in $\textsc{Unveil}$, the missing mass is an extra letter whose occurrence makes the
attempt fail, and \cref{thm:unveil} applies to the extended alphabet. Then \cref{lem:frame} holds with $\widehat Y_\diamond$ in place of
$Y^\vartheta_\diamond$: the output law is unchanged, and the success probability is multiplied by $Y^\vartheta_\diamond/\widehat Y_\diamond$, a
constant factor if $\widehat Y$ is accurate within a constant factor.

The same principle applies to every normaliser of the sampler, because each exactness statement is an identity between weights in which
the normaliser only enters through cancellations.
\begin{itemize}[nosep,leftmargin=*]
\item \emph{Spine.} Any $\widehat a\ge\kappa+M_\vartheta\widehat a$ (computed from $\widehat\nu$) can replace $a$: the size-biased laws become
  subprobabilities, and the factor $1/a_\diamond$ of~\eqref{eq:spine} becomes $1/\widehat a_\diamond$.
\item \emph{$\cosh$ normaliser.} Any $\widehat M(x)\ge M(x)$ can replace $M(x)$ both in the proposal and in $R_K$ (the proof of
  \cref{lem:forestland} does not use the normalisation); since $k\le D$, the bound of \cref{lem:forestbound} is kept, up to a constant
  factor, if $\widehat M/M\le1+O(1/D)$.
\item \emph{Chains and geometric segments.} With continuing mass $c$ and last mass $h$, $c+h\le1$, the chains are drawn with the
  normalised masses $c/(c+h)$ and $h/(c+h)$, and accepted with probability $(c+h)^{N}$, $N$ the number of pieces drawn; each forest of
  chains is then produced with its exact weight.
\item \emph{Constants.} \Cref{lem:forestbound} holds for subprobabilities, and the bounds in the proof of \cref{lem:uniformc} apply to
  $\widehat\nu$ unchanged if $\widehat Y$ is also capped by an upper bound on the values at $\vartheta=0$ (a post-fixed point at $\vartheta=0$
  is one at $\vartheta$, and the minimum of two post-fixed points is one). The constants $Z$, $\Xi$, $c_A$, $c_B$ and the weights of the
  mixtures become explicit numbers computed from $\widehat Y$.
\end{itemize}
Correctness thus never depends on a near-critical computation; only the efficiency depends on the tightness of the bounds, and a
precision of $O(\log n)$ bits suffices (\cref{sec:model}).
\end{remark}
\subsection{Marking sink anchors}\label{sec:sinkmark}

Assume \cref{hyp:dag}: no critical component is polar. Let $\cS_1,\dots,\cS_r$ be the nonlinear sinks, \emph{shallow or
deepest}, with anchor types $A_i$, and cut the objects at every non-root node whose type is a sink anchor. A piece of
family $i$ contains no node of type $A_j$, $j\ne i$, since a sink reaches no other critical component; so the forest
hanging from the $K_i$ anchors of type $A_i$ is a forest of family $i$ in the sense of \cref{sec:profiles}.

In this regime, the ingredients of \cref{thm:mdu} are the following.
\begin{itemize}[nosep,leftmargin=*]
\item The \emph{frame} is the part containing the root, the \emph{top}, with $t$ atoms and $K=\sum_iK_i$ sink anchors; it
  contains every top component, and $w(\varphi)=W(\varphi)\rho^t\prod_i\tau_i^{K_i}$.
\item The \emph{slots} are the $r$ families; the content of slot $i$ is the profile $P_i$ of its forest, with weight
  $\lambda_i(P_i)=\pi^{(i)}_{K_i}(P_i)$ (and $\lambda_i(\emptyset)=1$ if $K_i=0$). Then~\eqref{eq:productweight} holds by
  \cref{prop:factor}: the factors $\tau_i^{K_i}$ of the top cancel the factors $\tau_i^{-K_i}$ of the forests.
\item The \emph{marks} are the $K$ anchors, each pointing to its family. The frame sampler is \cref{alg:frame} in the pointed
  mode, with $\gamma(\varphi)=e^{-\vartheta K}C^{-q_{\mathrm{top}}}$ and $Z=a_\diamond Y^\vartheta_\diamond$ (\cref{lem:frame}).
\item The free primitive of family $i$ is $\textsc{FreeForest}_i(K_i)$ with size cap $n$, or a padding coin if $K_i=0$:
  $f_i=1/C$. The docking primitive is $\textsc{DockForest}_i(K_i,\cdot)$: $d_i=1/B(K_i,D_i)$.
\end{itemize}
With $q=q_{\mathrm{top}}+r-1$, the mark weight~\eqref{eq:markweight} is
\begin{equation}\label{eq:sinkweight}
  S(\sigma)=e^{-\vartheta K}C^{-q}\sum_{i:\,K_i\ge1}\beta_i(K_i,D_i),\qquad
  \beta(K,D)=\frac K{B(K,D)}=\begin{cases}c\,D^{3/2},&D\ge D_0,\\ K,&D<D_0.\end{cases}
\end{equation}
It is a sum over the families of a quantity of order $D_i^{3/2}$: it is large as soon as one family is large.

We take the following parameters. If there is no top component (\cref{hyp:parallel}): $\vartheta=0$, $K_0=n/(4\bar v_0)$ ($K_0=\infty$ if $\bar v_0=0$), $L=1$. Otherwise:
$K_0=\sqrt n\log n$, $\vartheta=1/K_0$, $L=\log^2n$. Here $\bar v_0=\max_iv_0^{(i)}$, $\bar D_0=\max_iD_0^{(i)}$, and the constants
$c$, $D_0$ are uniform (\cref{lem:uniformc}). The exceptional frames are $\Exc=\{t>n/2\text{ or }K>K_0\}$. An object without sink anchor ($K=0$) is its own frame, with $t=n>n/2$:
so the frames without mark, which \cref{thm:mdu} never returns, are all exceptional, and their objects are produced by the exceptional
branch below.

\begin{lemma}[Lower bound on the mark weight]\label{lem:Slower}
Let $n\ge4r\bar D_0$ be large enough for $\bar v_0K_0\le n/4$. Every compressed object $\sigma$ of size $n$ whose frame is not in
$\Exc$ satisfies $S(\sigma)\ge c_0:=e^{-\vartheta K_0}C^{-q}\,c\,(n/4r)^{3/2}$.
\end{lemma}

\begin{proof}
$\sum_iD_i=\sum_i(m_i-v_0^{(i)}K_i)\ge(n-t)-\bar v_0K\ge n/4$, so some family has $D_i\ge n/(4r)\ge\bar D_0$; it has $K_i\ge1$
since $D_i>0$, and $\beta_i=cD_i^{3/2}$. Finally $e^{-\vartheta K}\ge e^{-\vartheta K_0}$.
\end{proof}

When the top is trivial (\cref{hyp:irr}: $r=1$, $\rt=A_1$, $t=0$, $K=1$), $S(\sigma)=c\,{n'}^{3/2}$ is a constant, and we take
$c_0=c\,{n'}^{3/2}$ instead: the unpointing coin is then $1$, and the iteration is exactly that of \cref{thm:single}.

\begin{theorem}[Exactness, marking sink anchors]\label{thm:sinkexact}
Assume \cref{hyp:wf,hyp:infinite,hyp:dag}, the parameters above, $n\ge n_0$, where the explicit threshold $n_0$ only has to ensure the
conditions of \cref{lem:Slower} and $\vartheta\le\vartheta_\star$ (\cref{lem:uniformc}), and that the certified bounds used by the
coins (the bounds $\overline\Pi_K$ of $\textsc{FreeForest}$ and $\overline W_\Exc$ below) are correct. Then
\cref{alg:mdu} returns each compressed object of size $n$ whose frame is not in $\Exc$ with probability $c\,\tpi(\sigma)$, with
$c=c_0/(a_\diamond Y^\vartheta_\diamond)$; with the exceptional branch of \cref{lem:exceptional}, every compressed object of size $n$ is returned
with probability $c'\tpi(\sigma)$, $c'=(1-\varepsilon_\Exc)c$, and an iteration succeeds with probability $c'\rho^nZ_n$.
\end{theorem}

\begin{proof}
\Cref{thm:mdu,lem:Slower,lem:frame,lem:freeforest,lem:dockforest}, then \cref{lem:exceptional}.
\end{proof}

We now bound and sample the exceptional region. When there is no top component, $t$ and $K$ have exponential moments under the top law,
and since the forest weights are probabilities, for $\theta,\gamma>0$ inside the domain of convergence,
\[
  W_\Exc\le\overline W_\Exc:=e^{-\theta n/2}\sum_{\varphi}w(\varphi)e^{\theta t}+e^{-\gamma K_0}\sum_\varphi w(\varphi)e^{\gamma K},
\]
two values of the top system with modified weights, certified by post-fixed points (see~\eqref{eq:postfixed}); it is exponentially
small. With top components, the bound is \cref{lem:gentails}. In both cases the branch samples $\tpi$ on $\Exc$ exactly by the
recursive method: with $T_{t,\mathbf K}$ the weight of the tops with $t$ atoms and $K_i$ anchors of family $i$ (coefficients of
the top system, by Newton iteration on truncated power series~\cite{PSS12}) and $F^{(i)}_{K,m}=[z^m](Y_{A_i}(\rho z)/\tau_i)^K$,
\[
  W_\Exc=\sum_{(t,\mathbf K)\in\Exc}T_{t,\mathbf K}\sum_{m_1+\dots+m_r=n-t}\ \prod_iF^{(i)}_{K_i,m_i},
\]
a sum of polynomially many terms; choose $(t,\mathbf K)$ and $(m_i)$ proportionally to their term, then a top and the forests from
the same tables. This costs a polynomial in $n$, and is entered with probability $\varepsilon_\Exc\le c\,\overline W_\Exc$.

\begin{remark}[Why the shallow sinks must be families]\label{rem:shallowfamilies}
Leaving a shallow sink in the frame does not work: the tilt does not reach it (it depends on no sink anchor), so it would
stay critical inside a tilted frame; and it swallows a macroscopic part of the size with polynomial probability, which the
mark weight would not see. As a family, a shallow sink only costs one more call to $\textsc{FreeForest}$.
\end{remark}

\begin{remark}[A nonlinear component inside a linear chain]\label{rem:linearsqrt}
Take $C=z/(1-zN)$, with $N$ a nonlinear critical sink and $\rho N(\rho)=1$. Seen as a polar tree, $C$ would have right steps
containing critical $N$-trees: a renewal with infinite mean, which hits a given size with probability about $m^{-1/2}$, so the
renewal primitives do not apply. Seen as a linear top component, it is simple: the tilt makes the chain geometric, the spine
marks one of its $N$-anchors, the rest is a free chain, and the $K$ critical $N$-trees form the docked forest. This is why such
components are top components in \cref{def:kinds}, not polar ones.
\end{remark}

\subsection{Marking polar trees}\label{sec:polarmark}

Assume \cref{hyp:polar}. Fix an anchor type $A_\cL$ in each polar component $\cL$. A \emph{polar tree} is the subtree rooted at
the first node of type $A_\cL$ of a maximal connected set of nodes of $\cL$; cut at its $A_\cL$-nodes, it is a right part (a
sequence of right steps) followed by a down piece (\cref{sec:linear}). By \cref{thm:classification}(4), an object has at most
$d$ polar trees.

In this regime, the ingredients of \cref{thm:mdu} are the following.
\begin{itemize}[nosep,leftmargin=*]
\item The \emph{frame} is what remains when the right parts of the polar trees are removed: the part above the polar
  components, the down pieces and everything below them, including the forests of the sink families, which are free parts of
  the frame here. It has $j\le d$ polar trees and $K$ sink anchors.
\item The \emph{slots} are the $j$ polar trees, with contents the profiles $N_b$ of their right parts and weights $\lambda(N_b)$
  (\cref{sec:linear}); \eqref{eq:productweight} holds by the product form of the weights.
\item The \emph{marks} are the polar trees themselves. The frame sampler is \cref{alg:frame} in the unpointed mode, with bias
  $1/h_\cL$ at each polar anchor, followed by a rejection: keep the frame with probability $j/d$ and mark one of its $j$ polar trees
  uniformly. By \cref{lem:frame}, each pair $(\varphi,a)$ has probability $w(\varphi)e^{-\vartheta K}\beta(\varphi)C^{-q}/(d\,\Xi)$, with
  $q=q_{\mathrm{top}}+r$ and $\Xi=Y^\vartheta_\diamond$: so $\gamma(\varphi)=e^{-\vartheta K}\beta(\varphi)C^{-q}/d$ and $Z=\Xi$.
\item The free primitive is a free polar tree, $f_b=h_be^{-\chi m_b}$ with $\chi=1/n$; docking is the renewal docking, $d_b=1$
  (\cref{lem:lineartrees}).
\end{itemize}
The mark weight~\eqref{eq:markweight} is
\begin{equation}\label{eq:polarweight}
  S(\sigma)=\frac{e^{-\vartheta K}C^{-q}}{d}\prod_b\frac1{h_b}\sum_a\prod_{b\ne a}h_be^{-\chi m_b}
  =\frac{e^{-\vartheta K}C^{-q}}{d}\sum_a\frac{e^{-\chi\sum_{b\ne a}m_b}}{h_a}.
\end{equation}

We take the following parameters. If a top component is reachable, $\vartheta=1/(\sqrt n\log n)$, $K_0=1/\vartheta$ and $L=\log^2n$; otherwise $\vartheta=0$,
$K_0=\infty$ and $L=1$. The constants $c$, $D_0$ and $C$ of $\textsc{FreeForest}$ are those of \cref{lem:uniformc,lem:freeforest} for this $L$.
The exceptional frames are those with $K>K_0$. Let $h_{\max}=\max_\cL h_\cL$.

\begin{lemma}[The polar coin]\label{lem:polarcoin}
Every compressed object $\sigma$ of size $n$ with $j\ge1$ polar trees and $K\le K_0$ satisfies
$S(\sigma)\ge c_0:=e^{-1-\vartheta K_0}C^{-q}/(d\,h_{\max})$.
\end{lemma}

\begin{proof}
Each term of the sum in~\eqref{eq:polarweight} is at least $e^{-1}/h_{\max}$, since $\sum_bm_b\le n$ and $\chi=1/n$, and
$e^{-\vartheta K}\ge e^{-\vartheta K_0}$.
\end{proof}

The bound does not depend on the frame: neither the size of a critical top nor the number of polar trees plays a role. This is
what the bias buys.

The exceptional region consists of the objects with $j\ge1$ polar trees and $K>K_0$ (only when a top component is
reachable), and of the objects of the restricted specification when it has no critical component. Its weight is bounded as in
\cref{lem:gentails} for the first part, and by $e^{-\theta n}$ times the value of the restricted specification at $\rho e^\theta$, certified by a post-fixed
point, for the second. As in \cref{sec:sinkmark}, an exact sample of $\tpi$ on it is drawn by the recursive method, from the coefficients of
the frame system (by atoms, sink anchors and polar trees), of the sink forests and of the renewals $u(m)$: a sum of polynomially many
terms, computed in polynomial time.

\begin{remark}[Why the bias]\label{rem:polarbias}
A free polar tree pays, in advance, the factor $h\,e^{-\chi m}\asymp1/n$ for the flatness of its weight. Without the bias $1/h$ per
polar tree, frames with $j$ polar trees would be produced with a factor $h^{j-1}$, and the constant $c_0$ would be set by the frames
with $d$ polar trees, of order $n^{-(d-1)}$, while the normaliser $\Xi$ could be dominated by frames with fewer polar trees and a
heavier critical top. For instance, with a frame of two polar trees with plain down pieces against a frame of one polar tree whose down
piece carries a linear top component $z/(1-zN)$, an iteration would succeed with probability about $n^{-1/2}$. The bias weights a frame
with $j$ polar trees by $h^{-j}\asymp n^j$, the order of the weight its polar trees will receive, so that numerator and denominator are
compared frame by frame (\cref{lem:polarexp}).
\end{remark}

It remains to handle the objects without polar tree. An object may contain polar types and still have no polar tree: a maximal connected set
of nodes of $\cL$ need not contain an $A_\cL$-node. The objects without polar tree are those of the \emph{restricted specification}, obtained from the
original one by removing, for every polar component $\cL$, all the productions that have a child of type $A_\cL$, and then pruning the types
left without objects. Its types of $\cL\setminus\{A_\cL\}$ are the entry copies of \cref{Qsec:polar}. It generates a subclass of the objects, so it is
well-founded, and it has no polar component (the entry copies are subcritical, \cref{Qlem:polar}). If it has critical components at
$\rho$, it satisfies \cref{hyp:dag}, and the iteration of \cref{sec:sinkmark} for it (with its own exceptional branch) returns each of its
objects with probability $c_B\tpi(\sigma)$. Otherwise it is analytic at $\rho$, its objects of size $n$ are exponentially rare, and we put them
into the exceptional region.

\begin{theorem}[Exactness, marking polar trees]\label{thm:polarexact}
Assume \cref{hyp:wf,hyp:infinite,hyp:polar}, and that the certified bounds used by the coins are correct. Let $c_A=c_0/\Xi$, and
combine the iteration of this subsection (region: $j\ge1$, $K\le K_0$) with that of the restricted specification (region: $j=0$) by
\cref{lem:mixture}, and the result with an exceptional branch for the remaining objects (\cref{lem:exceptional}). The resulting
iteration returns every compressed object of size $n$ with probability $c'\tpi(\sigma)$, $c'=(1-\varepsilon_\Exc)c_\ast$, and succeeds with
probability $c'\rho^nZ_n$.
\end{theorem}

\begin{proof}
\Cref{thm:mdu,lem:polarcoin,lem:frame,lem:lineartrees} give $c_A\tpi(\sigma)$ on the first region; \cref{thm:sinkexact} gives $c_B\tpi(\sigma)$
on the second; \cref{lem:mixture,lem:exceptional} conclude.
\end{proof}

\begin{remark}[Examples]\label{rem:polarexamples}
If the polar trees carry nonlinear sinks in their down pieces, the frame is subcritical, $\vartheta=0$, and the sink forests are small
free forests. If they carry a nonlinear top component, the frame has finite weight and the tilt is harmless. With $L\to zL\mid C$ and
$C=z/(1-zN)$ (a polar component above a linear top component), or $C\to zCN\mid L$ (the converse), the frame has infinite weight at
$\vartheta=0$, and the tilt is necessary; in both cases one expects $\rho^nZ_n\asymp n^{1/2}$ (heuristically, as in \cref{sec:shape}).
\end{remark}

\section{Running time and the complete sampler}\label{sec:runtime}

Exactness was proved without any asymptotic estimate (\cref{thm:single,thm:sinkexact,thm:polarexact}). The running time is the
expected number of iterations times the expected cost of one iteration. By \cref{thm:mdu}, an iteration succeeds with probability
\begin{equation}\label{eq:balance}
  c'\rho^nZ_n=(1-\varepsilon_\Exc)\,\frac{c_0\,\rho^nZ_n}{Z}:
\end{equation}
the lower bound on the mark weight, times the target mass, divided by the normaliser of the frame sampler. \emph{In every case the
polynomial factors of these three quantities cancel, up to logarithms} (\cref{rem:factors}). The cost of an iteration is polylogarithmic (\cref{lem:gencost}). \Cref{sec:asymptotics} gathers the
asymptotic inputs, \cref{sec:runtimethm} the running-time theorems, and \cref{sec:complete} states the complete sampler; the tail
estimates on which the cost of an iteration rests are in \cref{app:tails}.

\subsection{Asymptotic inputs}\label{sec:asymptotics}

We start with the general lower bound. By~\eqref{eq:BD}, for $n\in\cN_\rho$ the quantity $\rho^nZ_n$ is asymptotic to
$C_rn^{\alpha_r}$ along the class $r$ of $n$, with $\alpha_r\ge-3/2$. Hence, for every specification,
\begin{equation}\label{eq:parasymp}
  \rho^nZ_n\ \ge\ c_\star\,n^{-3/2}\qquad\text{for } n\in\cN_\rho \text{ large}.
\end{equation}
Without top component this is all we need. With a top component, we must compare $\rho^nZ_n$ with the normaliser of the
tilted frame, and this needs three more ingredients: a local lower bound for forests, the asymptotics of the frame weights,
and one quantitative statement on the tilted frame (\cref{claim:Q}).

For forests, we use the following local estimates.

\begin{lemma}[Local lower bound for forests]\label{lem:forestlocal}
There are $\varepsilon,c_1,C_2>0$ such that the following holds for every sink family.
\begin{enumerate}[nosep,label=(\roman*)]
\item The size $m_1$ of a critical tree satisfies $\Prob(m_1=y)\ge c_1y^{-3/2}$ for every admissible $y$, and
  $\Prob(m_1\ge y)\le C_2y^{-1/2}$ for every $y\ge1$.
\item If $R$ is the total size of $K'$ independent critical trees (of any families) and $K'\le\varepsilon\sqrt m$, then
  $\Prob(R\ge m/2)\le1/2$.
\item Let $P$ be a common multiple of the periods of the tree sizes of the sink families. If $R'$ is the total size of $K$
  independent critical trees (of any families) and $K\le\varepsilon\sqrt m$, then
  $\sum_{m'=m}^{m+P-1}\Prob(R'=m')\ge\frac{c_1}2K(m+P)^{-3/2}$, for $m$ large.
\end{enumerate}
\end{lemma}

The proof is in \cref{proof:forestlocal}.

In what follows, $P$ is a fixed common multiple of the period $p$ of~\eqref{eq:BD}, of the periods of the tree sizes of the sink
families, and of the gcds of the sizes of the right steps of the polar renewals. Lower bounds on $\rho^nZ_n$ are proved for the sums
$\sum_{n'=n}^{n+P-1}\rho^{n'}Z_{n'}$, where no arithmetic constraint appears, and transferred to principal sizes by \cref{lem:window}.

We now turn to the frame weights. Let $w_k$ be the total weight of the tops with $k$ sink anchors, and
\[
  A(x)=\sum_{k\le x}k\,w_k,\qquad M(\vartheta)=a_\diamond Y^\vartheta_\diamond=\sum_kk\,w_k\,e^{-\vartheta k}.
\]

\begin{lemma}[Frame weights]\label{lem:genexponents}
Assume \cref{hyp:dag} with a top component. There is a real $\alpha$, with $\alpha\ge-3/2$ and $\alpha\ne-1$, such that
\[
  A(x)\asymp x^{\alpha+2}\quad(x\to\infty),\qquad M(\vartheta)\asymp\vartheta^{-(\alpha+2)}\quad(\vartheta\downarrow0),\qquad
  \Phi(1-\delta)\asymp\delta^{-(\alpha+1)^+}\quad(\delta\downarrow0),
\]
where $\Phi(s)=\sum_kw_ks^k$ and $x^+=\max(x,0)$; in particular $\Phi(1-\delta)\asymp1$ when $\alpha<-1$, since then $\Phi(1)<\infty$.
\end{lemma}

\begin{proof}
$\Phi(s)$ is the value at the root of the top system at $z=\rho$, in which every sink anchor of family $i$ has the value $\tau_is$. This is
a positive polynomial system in the variable $s$. At $s=0$ its Jacobian has spectral radius $<1$: by the argument of
\cref{lem:topsubcritical}, lowering the sink anchors makes every top component strictly subcritical, and the other components are
subcritical. So, after the reduction of~\cite[\S5.1]{BD15}, it is analytically well-defined, and the Banderier--Drmota
theorem~\cite[Thm.~6.3]{BD15} applies to $\Phi$: there is $p'\ge1$ such that along each class $r$ modulo $p'$, $w_k$ either vanishes for
large $k$ or satisfies $w_k\sim C_rk^{\beta_r}R_r^{-k}$, with $\beta_r$ in the set of~\eqref{eq:BD}. The radius of convergence of $\Phi$ is
$1$: it is at least $1$ since $\Phi(s)<\infty$ for $s<1$ (\cref{lem:topsubcritical}), and at most $1$ since $\sum_kkw_k=M(0)=\infty$ (as
$\vartheta\downarrow0$, the continuation probability $m_S$ of a top sort adjacent to a sink tends to the Perron root $\lambda_S=1$, and
$a_S\ge\kappa'/(1-m_S)$ for some $\kappa'>0$, since $S$ reaches a sink anchor). Hence $R_r\ge1$ for all classes, with equality for
some. Let $\alpha$ be the largest $\beta_r$ over the classes with $R_r=1$; $\alpha\ge-3/2$ and $\alpha\ne-1$ by the form of the exponents.
Since $\alpha+2>0$, summing $k\cdot k^{\alpha}$ over one residue class gives $A(x)\asymp x^{\alpha+2}$ and, by comparison with
$\int x^{\alpha+1}e^{-\vartheta x}dx$, $M(\vartheta)\asymp\vartheta^{-(\alpha+2)}$; the classes with $R_r>1$ contribute $O(1)$. The same computation gives
$\Phi(1-\delta)$.
\end{proof}

\begin{remark}[The value of $\alpha$]\label{rem:alpha}
The algorithm and its analysis only use the three estimates of \cref{lem:genexponents}, whatever $\alpha$ is. In examples, $\alpha$ is
computed directly: for one nonlinear top component above a sink, $\Phi(s)=P(s)-c(1-s)^{1/2}+\dots$ with $P$ analytic, so $\alpha=-\frac32$; for the
linear top component $C=z/(1-zN)$ with $\rho N(\rho)=1$, $\Phi(s)=c/(1-s)$, so $\alpha=0$. In general, one expects that each nonlinear level takes a
square root of the distance to criticality, so that, if all top components are nonlinear and the longest chain of critical components has
$H$ components, $\alpha=-1-2^{-(H-1)}$ and $\rho^nZ_n\asymp n^{-1-2^{-H}}$. This is consistent with the exponents $-1-2^{-k}$
of~\cite[Thm.~4.2]{BD15}, where $k$ is the number of nested dominant critical components~\cite[proof of Prop.~4.5 and \S5.4]{BD15}. We
do not prove it, and do not use it.
\end{remark}

The following lemma is used to show that frames with many atoms
are negligible. In the polar regime, the frame values are those of the frames of \cref{sec:polarmark} without their sink forests and
without the bias, as in \cref{lem:polarexp}.

\begin{lemma}[Quantitative subcriticality of the tilted frame]\label{claim:Q}
Assume \cref{hyp:wf,hyp:infinite}, and that some top component is reachable. There are $c_Q,C_Q,C'_Q>0$ such that, for
$0<\delta\le\frac12$ and $0\le\theta\le c_Q\delta$, the frame values computed at $z=\rho e^\theta$, with every sink anchor of family $i$
valued $\tau_i(1-\delta)$, are finite and at most $C_Q\delta^{-C'_Q}$.
\end{lemma}

\begin{proof}[Sketch of the proof]
The full proof is in \cref{app:Q}; we give its structure. By~\eqref{eq:postfixed}, it suffices to exhibit a finite post-fixed point of
the frame system at $(\rho e^\theta,1-\delta)$; it is built component by component, from the sinks upwards. On the types whose values are
finite at $\rho$, we start from the exact fixed point $q$ at $(\rho,1-\delta)$ and correct it to absorb the raise of $z$. The key estimate is
for a nonlinear top component whose inputs decrease by $D$ when the anchors are lowered: its Perron gap $g$ and the decrease of its own
values satisfy
\[
  g^2\gtrsim D\qquad\text{and}\qquad\text{decrease}\gtrsim D/g .
\]
A perturbation of the inputs of order $(\theta/\delta)D$ is amplified by $1/g$, which the second inequality absorbs, and it stays in the range
of the linearisation by the first one; so the condition $\theta\le c_Q\delta$ does not degrade along the DAG. On the linear corridor (the
types that reach a linear top component), each component is linear in its own variables: its Perron gap is at least of order $\delta$, and
its values are at most a power of $1/\delta$. In the polar regime, the right parts of the polar trees are removed, and the copies of the
polar components that remain in the frame are subcritical (\cref{Qsec:polar}).
\end{proof}

The scales are the right ones. For $N=z+zN^2$ and the linear top component $C=z+2zNC$, the frame value is
$f_C=\frac{e^\theta/2}{1-e^\theta(1-\delta)}$: it is finite only for $\theta<-\ln(1-\delta)$, so $\theta=O(\delta)$ is necessary, and it is of order
$1/\delta$ for $\theta\le\delta/2$, so a polynomial blow-up does occur. The analytic counterpart of the lemma, without uniformity, is that the
singularity of a strongly connected component depends analytically on its inputs~\cite[Lemma~5.6]{BD15}. For each given $n$, the instance of the
lemma that the algorithm needs is anyway certified by a post-fixed point.

\begin{lemma}[Size lower bound with a critical top]\label{lem:genlower}
Assume \cref{hyp:dag} with a top component. Then, for $n$ large,
$\sum_{n'=n}^{n+P-1}\rho^{n'}Z_{n'}\ge c\,n^{-3/2}A(\varepsilon'\sqrt n)\asymp n^{(\alpha-1)/2}$, for some $c,\varepsilon'>0$. Consequently
$\rho^nZ_n\gtrsim n^{(\alpha-1)/2}$ for $n\in\cN_\ast$ large.
\end{lemma}

The proof is in \cref{proof:genlower}.

In the polar regime, for $j\ge0$, let $w^{(j)}_k$ be the total weight of the frames with $j$ polar trees and $k$ sink anchors,
\emph{without} their sink forests (that is, with each sink anchor valued $\tau_i$), and
$A_j(x)=\sum_{k\le x}w^{(j)}_k$, $B_j(\vartheta)=\sum_kw^{(j)}_ke^{-\vartheta k}$. The frames with $j=0$ are the tops of the restricted
specification.

\begin{lemma}[Polar asymptotics]\label{lem:polarexp}
Assume \cref{hyp:polar}.
\begin{enumerate}[nosep,label=(\alph*)]
\item For each $j$, either $A_j$ and $B_j$ are bounded, or there is $\beta_j>-1$ with $A_j(x)\asymp x^{\beta_j+1}$ and
  $B_j(\vartheta)\asymp\vartheta^{-(\beta_j+1)}$.
\item $\Xi\le C\sum_{j=0}^dn^jB_j(\vartheta)$.
\item For $n$ large,
  \[\textstyle\sum_{n'=n}^{n+P-1}\rho^{n'}Z_{n'}\ \ge\ c\sum_{j\ge1}n^{j-1}A_j(\varepsilon'\sqrt n).\]
\end{enumerate}
\end{lemma}

The proof is in \cref{proof:polarexp}.

By (a) and \cref{lem:genexponents}, the right-hand side of (c) is of the order of a power of $n$, so \cref{lem:window} turns (c) into a
lower bound on $\rho^nZ_n$ for $n\in\cN_\ast$.

\subsection{Cost of an iteration}\label{sec:itercost}

The cost of an iteration is governed by the tails of the frame and of the forests: the number of roots of the frame forests, the
left tail of critical forests (which controls the small-forest branch of $\textsc{FreeForest}$) and the weight of the exceptional
region. These estimates are stated and proved in \cref{app:tails}.

\begin{lemma}[Cost of an iteration]\label{lem:gencost}
With the parameters of \cref{sec:instances}, an iteration costs $\polylog(n)$ in expectation.
\end{lemma}

\begin{proof}
Without top component this is the computation in the proof of \cref{thm:parcost}. In general we go through the steps of an iteration.
The spine has at most one segment per sort, each drawn with one geometric variable, one batch of fixed length and one piece; by
\cref{lem:frameroots} the lengths have polynomial moments, and a batch costs polylogarithmically in its length. The forests of chains
cost one negative binomial variable and two batches each. The explicit pieces (root piece, down pieces) have exponential moments.
Each call to $\textsc{FreeForest}$ and each docking costs one $\textsc{Unveil}$, $\polylog$ in its target, which has logarithmic moments,
plus, for docking, a small-target branch in $O(D_0^2\log K)$ operations. The free polar trees and the renewal docking cost one batch or one
$\textsc{Unveil}$. The mark weight and the coins use $\polylog(n)$ operations on the supports of the profiles, which have polylogarithmic
expected size (\cref{sec:unveil}), and each random variable costs $O(\log n)$ (\cref{prop:arith}). The exceptional branch costs
$\mathrm{poly}(n)$ and is entered with probability $\varepsilon_\Exc\le c\,\overline W_\Exc$, superpolynomially small (\cref{lem:gentails}).

It remains to bound the small-forest branches. A small-forest branch with $K$ roots is entered with probability at most $\overline\Pi_K$ (the coin is decided
lazily), and then costs a polynomial in $K$ and $D_K\le K^2/L+D_0$. For $K$ below a fixed multiple of $L=\log^2n$, this is $\polylog(n)$. For the
critical forests of the sink families and $K\ge L$, the Chernoff bound of the proof of \cref{lem:lefttail} with $x=L$ is a certified
$\overline\Pi_K\le\exp(-\min(c^2L/4,\,c\sqrt{\lambda_0}K/2))$, superpolynomially small, while $\E[K^k]=O(\delta^{-2k})$ is polynomial
(\cref{lem:frameroots}). For the forest of a nonlinear top sort $S$, with $K=R_S$ roots: if $2(1+\eta_0)L\le K\le c_\ast L/g_S$, then
$\overline\Pi_K\le e^{-b^2L/8}$ (\cref{lem:smallframe}); and $\Prob(K>c_\ast L/g_S)\le Ce^{-cc_\ast L}$ (\cref{lem:frameroots}), so by Cauchy--Schwarz
the cost on this event is at most $\E[\mathrm{poly}(K)^2]^{1/2}(Ce^{-cc_\ast L})^{1/2}$. Both are superpolynomially small, since $L=\log^2n$
and the moments of $K$ are polynomial in $n$.
\end{proof}
\subsection{Running time in the two regimes}\label{sec:runtimethm}

\begin{theorem}[Cost, no top component]\label{thm:parcost}
Under \cref{hyp:wf,hyp:infinite,hyp:parallel}, for $n\in\cN_\rho$ (in particular under \cref{hyp:principal}),
the profile phase runs in expected time
$\polylog(n)$ and uses $\polylog(n)$ random bits in expectation, with a bounded expected number of iterations.
\end{theorem}

\begin{proof}
By \cref{thm:sinkexact}, \eqref{eq:balance} and~\eqref{eq:parasymp}, with $c_0\asymp n^{3/2}$ (here $C$ and $q$ are constants) and $Z=a_\diamond Y_\diamond$
a constant, an iteration succeeds with probability bounded away from $0$. In an iteration, the pointed top costs $O(1)$ in expectation (it
has exponential moments); the calls to $\textsc{FreeForest}$ and the docking cost $\polylog(n)$ plus a polynomial in $K$ for the small-target
and small-forest branches, whose expectation is bounded since $K$ has exponential moments; the mark weight is computed from the supports of
the profiles; the exceptional branch costs $\mathrm{poly}(n)$ with exponentially small probability. Each random variable costs $O(\log n)$
expected time and bits (\cref{prop:arith}), and random bits are bounded by the time.
\end{proof}

\begin{theorem}[Running time with critical tops]\label{thm:gentime}
Assume \cref{hyp:wf,hyp:infinite,hyp:dag,hyp:principal}, with a top component (otherwise \cref{thm:parcost} applies).
Then the profile phase runs in expected time $\polylog(n)$, with an expected number of iterations $O\big((\log n)^{\alpha+2}C^q\big)$,
$C=O(\log n)$.
\end{theorem}

\begin{proof}
By~\eqref{eq:balance}, with $c_0\asymp C^{-q}n^{3/2}$ (\cref{lem:Slower}), $Z=M(\vartheta)\asymp(\sqrt n\log n)^{\alpha+2}$
(\cref{lem:genexponents}) and $\rho^nZ_n\gtrsim n^{(\alpha-1)/2}$ for $n\in\cN_\ast$ (\cref{lem:genlower}),
\[
  c'\rho^nZ_n\gtrsim\frac{n^{3/2}\,n^{(\alpha-1)/2}}{(\sqrt n\log n)^{\alpha+2}\,C^{q}}=\frac1{(\log n)^{\alpha+2}C^{q}},
\]
since $\frac32+\frac{\alpha-1}2-\frac{\alpha+2}2=0$ whatever $\alpha$; and $\varepsilon_\Exc\le1/2$ for $n$ large by \cref{lem:gentails}.
\Cref{lem:gencost} bounds the cost of each iteration.
\end{proof}

\begin{theorem}[Cost, polar regime]\label{thm:polarcost}
Assume \cref{hyp:wf,hyp:infinite,hyp:polar,hyp:principal}. If no top
component is reachable, the profile phase runs in expected time $\polylog(n)$, with a bounded expected number of iterations. In general
the same holds with a polylogarithmic expected number of iterations.
\end{theorem}

\begin{proof}
By \cref{lem:mixture}, $c_\ast\ge\frac12\min(c_A,c_B)$, so it suffices to bound $c_A\rho^nZ_n$ and $c_B\rho^nZ_n$ from below. Let
\[
  L(n)=\sum_{j\ge1}n^{j-1}A_j(\varepsilon'\sqrt n)+n^{-3/2}A^{(0)}(\varepsilon'\sqrt n),\qquad A^{(0)}(x)=\sum_{k\le x}kw^{(0)}_k,
\]
the second term accounting for the objects without polar tree (the tops of the restricted specification are the frames with $j=0$). By
\cref{lem:polarexp}(c) and the window version of \cref{lem:genlower} for the restricted specification (or~\eqref{eq:parasymp} if it has no
top component), the sums over windows of $\rho^{n'}Z_{n'}$ are $\gtrsim L(n)$; $L$ is of the order of a power of $n$, so
$\rho^nZ_n\gtrsim L(n)$ for $n\in\cN_\ast$ by \cref{lem:window}. For $c_A=c_0/\Xi$, with $c_0\asymp C^{-q}n$ (\cref{lem:polarcoin};
$h_{\max}\asymp1/n$) and \cref{lem:polarexp}(b),
\[
  c_A\,\rho^nZ_n\ \gtrsim\ \frac1{C^q}\cdot\frac{\sum_{j\ge1}n\cdot n^{j-1}A_j(\varepsilon'\sqrt n)+n\cdot n^{-3/2}A^{(0)}(\varepsilon'\sqrt n)}
  {\sum_{j\ge1}n^jB_j(\vartheta)+B_0(\vartheta)}.
\]
By the mediant inequality, the ratio is at least the smallest of the ratios of corresponding terms. For $j\ge1$,
$A_j(\varepsilon'\sqrt n)/B_j(\vartheta)$ is bounded below, or of order $(\varepsilon'\sqrt n\vartheta)^{\beta_j+1}=(\varepsilon'/\log n)^{\beta_j+1}$, by
\cref{lem:polarexp}(a). For $j=0$, $B_0(\vartheta)$ is bounded, or of order $\vartheta^{-(\beta_0+1)}$ and then $A^{(0)}(x)\asymp x^{\beta_0+2}$, so that
$n^{-1/2}A^{(0)}(\varepsilon'\sqrt n)/B_0(\vartheta)\gtrsim(\log n)^{-(\beta_0+1)}$; if $B_0$ is bounded, the term $j=0$ can be dropped from the
denominator, since it is dominated by any term $j\ge1$ with $B_j>0$. For $c_B$, the constant of the iteration of the restricted specification, the
computation of \cref{thm:parcost} or \cref{thm:gentime} applies with $\rho^nZ_n\gtrsim n^{-3/2}A^{(0)}(\varepsilon'\sqrt n)$ (or $\gtrsim n^{-3/2}$), and gives
a polylogarithmic bound. If no top component is reachable, $\vartheta=0$, all $A_j$ and $B_j$ are constants, and $C$ is a constant. An
iteration costs $O(1)$ for the explicit part of the frame, $\polylog(n)$ for each of the boundedly many primitives and for the coin, plus
one iteration of \cref{sec:sinkmark} in the other branch; the exceptional branch costs $\mathrm{poly}(n)$ with superpolynomially small
probability (\cref{lem:gentails}).
\end{proof}

\begin{remark}[Where the polynomial factors go]\label{rem:factors}
Plain Boltzmann rejection succeeds with probability of order $\rho^nZ_n$ (or does not exist when $Y(\rho)=\infty$). In the sink regime, no point
of $\Z^2$ is aimed at, since every docking is a renewal on a diagonal; the factor $D^{-3/2}$ that docking pays is restored by $B$; and summing
over the marks turns $1/B$ into the mark weight, of order $n^{3/2}$, which the final coin removes. With a critical top, the same sum
$\sum_{k\lesssim\sqrt n}kw_k$ appears in $\rho^nZ_n$ and in the normaliser of the pointed tilted frame, which is why the exponent of $n$ is $0$ for
every DAG; what remains is a factor $C=O(\log n)$ per free forest and $(\log n)^{\alpha+2}$ for the tilt. In the polar regime, a free polar tree
pays $h\,e^{-m/n}\asymp1/n$ for the flatness of its weight, the bias pays it back frame by frame, and the coin only removes the fluctuations
of $e^{-m/n}$ and the choice of the docked tree.
\end{remark}

\subsection{The complete sampler}\label{sec:complete}

\begin{algorithm}[ht]
\caption{$\textsc{Sampler}(n)$ \quad --- an object of size $n$}\label{alg:sampler}
\begin{algorithmic}[1]
\Repeat\ $\sigma\gets$ the iteration of \cref{thm:sinkexact} (under \cref{hyp:dag}) or of \cref{thm:polarexact} (under \cref{hyp:polar})
\Until{$\sigma\ne\textsc{Fail}$}
\State expand the frame: shuffle each segment of the spine and each off-spine forest, choose the forest rotations and the chains
\For{each sink family with $K_i\ge1$} $\Fill$ its forest profile $P_i$ with $K_i$ roots (\cref{alg:fill})
\EndFor
\For{each polar tree} shuffle its right part $N_b$ and append its down piece
\EndFor
\State draw all the pieces with their prescribed steps, and graft everything in preorder
\State \Return the object
\end{algorithmic}
\end{algorithm}

\begin{theorem}[Complete sampler]\label{thm:complete}
Assume \cref{hyp:wf,hyp:infinite}, and use the filling procedures of \cref{ass:fill}. By \cref{cor:trichotomy}, \cref{hyp:dag} or \cref{hyp:polar} holds, and
$\textsc{Sampler}(n)$ returns an exact sample of $\mu_n$ for every $n\in\cN$ (below an explicit threshold $n_0$, depending only on the
specification, see \cref{thm:sinkexact,lem:uniformc}, the sample is drawn by the recursive method~\cite{FS09}, at a constant cost). Under \cref{hyp:principal}, it runs in
expected time $O(n)$ and its profile phase costs $\polylog(n)$. After the reduction of
\cref{app:reduction} (see \cref{sec:periodicity}), every admissible $n$ is principal for the specification of its residue class. In the same cases it uses $\Hent(\mu_n)+o(n)$ random
bits in expectation; in particular it is entropic whenever $\Hent(\mu_n)=\Theta(n)$, for instance under \cref{hyp:exp}.
\end{theorem}

\begin{proof}
Exactness: \cref{thm:sinkexact,thm:polarexact}, and the reconstruction, which is exact for the same reasons as \cref{prop:fill}: given the
compressed object, the shuffles, the rotations (see~\eqref{eq:forestwords}), the compositions of the chains (\cref{lem:lineartrees}) and the pieces
are uniform and independent. Time: \cref{thm:parcost,thm:gentime,thm:polarcost} for the profile phase, and \cref{ass:fill} for the
reconstruction of the $O(n)$ pieces. Random bits: the profile phase uses $\polylog(n)$ of them; the reconstruction uses the conditional
entropy of the object given its compressed form, plus $O(\log n)$ per forest for the rotations, plus $o(n)$. The compressed form is
pointed (it records the mark of the iteration, through the spine), so this conditional entropy is at most
$\Hent(\mu_n)+\Hent(\text{mark}\mid\text{object})\le\Hent(\mu_n)+\E\log_2(K+d)=\Hent(\mu_n)+O(\log n)$, by \cref{lem:frameroots}.
\end{proof}

When the entropy is not linear, which only happens with real weights or for classes of subexponential growth, the profile phase still uses
$\polylog(n)$ random bits, but the sampler cannot be entropic in the sense of \cref{def:entropic}.

\section{Conclusion and future work}\label{sec:conclusion}

The sampler of this paper separates what may be thrown away from what is kept. Every rejection runs on a
summary of the object, its profile, which has polylogarithmic size and entropy; the object is built once, from the accepted
profile, by procedures that never reject. This separation is what gives linear time and entropy together. Three ideas make it
possible for trees: unveiling, which samples the first passage of a walk through profiles only; Sportiello's diagonal reduction,
which turns hitting a point into a renewal event; and marking, which lets the size choose where it goes when several critical
components compete for it. The classification of the critical components says that the size goes either into forests of
nonlinear components or into trees of polar ones, and the same generic iteration handles both.

Beyond trees, the method applies whenever (i) the object factorises given a summary into independent,
uniformly arranged parts, and (ii) the summary has small entropy. For context-free classes, (i) is the factorisation of a forest
through its profile and the cyclic lemma, and (ii) is the exponential tail of the pieces. The decomposition that defines the profile is a choice, made for sampling, and it
decomposes the random structure into a small object that carries all the dependencies and a simple noise; we believe that looking
for such decompositions is also a way to understand what a large random structure is. This principle has been in the air for a long time, and it is at work, under various forms, in Stam's sampler of set
partitions~\cite{Sta83}, in Devroye's tree sampler~\cite{Dev12}, which is influential and well known, and more recently for mappings
and surjections~\cite{CR26}, Dobi\'nski structures~\cite{BD-Dob} and directed acyclic graphs~\cite{GGP26} (\cref{sec:related}). It is
however rarely made explicit as such: a core that carries all the dependencies and has small entropy, sampled first, possibly with
rejection, and then a filling that only adds independent noise. We believe that stating it in this way makes it easier to reuse. A
similar idea appears in the simulation of population protocols, where batched simulators act on the multiset of the states of the
agents rather than on individual interactions~\cite{BHKMPT20}, and where Hintze and Penschuck~\cite{HP26} first sample the component
structure of the interaction graph and use it as an execution plan.

The method has limitations. The main one is that the filling phase is only as good as the word sampler (\cref{ass:fill}): up to the
polylogarithmic cost of the profile phase, the running time and the number of random bits of the whole sampler are those of the word
sampler, so that a faster or more economical word sampler would directly improve ours. The other limitations are technical
difficulties. The running time is stated for the principal residue classes, and the other classes need the refinement of
\cref{app:reduction}, whose size depends on the period. The constants depend on the specification, and some of them, such as the
factors $C^{-q}$ of the free forests or the polylogarithmic number of iterations with a critical top, may be large in practice.
Finally, the analysis uses an extended real RAM and an oracle for the constants of the specification; the values that depend on $n$
are replaced by certified bounds (\cref{rem:certified}), but we neither bound the number of Newton iterations needed to compute them nor
analyse the precision in general, although exactness never depends on either.

Part of the future work is practical: the implementation mentioned in the introduction covers one critical component and parallel
nonlinear sinks, and a general implementation, with certified arithmetic and all the cases covered, remains to be written. Among the
questions that remain open, two seem natural to us. Can several parameters be prescribed at once, for instance the size and the number of leaves, by docking on
a multidimensional target? And can the method be extended to unlabelled (P\'olya) structures, and to classes defined by
non-polynomial systems?

\section*{Use of AI tools}\label{sec:ai}
Large language models (Claude by Anthropic, Gemini by Google and ChatGPT by OpenAI) were used
throughout this work. The main ideas are the authors'; the models were used to discuss, brainstorm,
challenge and restructure them, and to write the internal notes from which the paper grew. Many proofs
were first drafted with these tools, then checked, and corrected where needed, by the authors. The tools
were also used to look for errors in the proofs, to find and check references, and to write and revise
the text and the figures. The companion Python implementation was written with AI assistance and tested
with exact statistical tests. All statements and proofs were checked by the authors, who take full
responsibility for the content of the paper.

\appendix
\section{Proof of the classification}\label{app:classification}

This appendix proves \cref{thm:classification,cor:trichotomy}. Some of the facts below are probably folklore for positive polynomial systems (see~\cite{EY09} and~\cite[\S5]{BD15}); we include
proofs to keep the paper self-contained. Everything follows from three facts about the Jacobian: below
the radius its spectral radius is $<1$; at the radius its diagonal blocks stay finite; and a value
is infinite at the radius exactly when its type reaches a linear critical component.

We first fix notation. A production $p$ of type $\alpha$ has weight $\varphi_p$, $a_p$
atoms and $k_{p,\beta}$ children of type $\beta$. Every $Y_\alpha$ has radius at least $\rho$,
since replacing a subtree of type $\alpha$ in a fixed object of the root type injects
$\cT_{\alpha,n}$ into $\cT_{\rt,n+s}$ and multiplies the weights by a constant. For $0\le z<\rho$ the
values are finite, positive if $z>0$, and the iterates of \cref{hyp:wf} increase to them; we set
$Y_\alpha(\rho)=\lim_{z\uparrow\rho}Y_\alpha(z)\in(0,\infty]$, and write $\operatorname{sr}$ for the spectral radius.
For $z>0$, $J_C(z)$ is irreducible for every non-trivial SCC, and $J_C\equiv0$ for a trivial one.
We use the following facts on nonnegative matrices~\cite[Ch.~1]{Sen81}:
\begin{enumerate}[nosep,label=(PF\arabic*)]
\item an irreducible matrix has a positive eigenvalue equal to its spectral radius, with positive
  left and right eigenvectors, and its spectral radius is positive;
\item if $0\le A\le B$ then $\operatorname{sr}(A)\le\operatorname{sr}(B)$; if moreover $B$ is irreducible and $A\ne B$, then
  $\operatorname{sr}(A)<\operatorname{sr}(B)$;
\item for a cycle $i_1\to\dots\to i_\ell\to i_1$ of positive entries,
  $\operatorname{sr}(B)^\ell\ge B_{i_1i_2}\cdots B_{i_\ell i_1}$;
\item if $\operatorname{sr}(B)<1$, then $(I-B)^{-1}=\sum_kB^k\ge0$, nondecreasing in $B$.
\end{enumerate}
For a polynomial $f$ with nonnegative coefficients and $0\le a\le b$,
\begin{equation}\label{eq:convex}
  \nabla f(a)\cdot(b-a)\ \le\ f(b)-f(a)\ \le\ \nabla f(b)\cdot(b-a).
\end{equation}
Values propagate along arcs: if $\alpha\to\beta$, some production of $\alpha$ contains $y_\beta$,
and $Y_\alpha(z)\ge m_{\alpha\beta}(z)Y_\beta(z)$ with $m_{\alpha\beta}$ positive and nondecreasing on
$(0,\rho)$. Fixing $z_1\in(0,\rho)$ and composing along a path:
\begin{equation}\label{eq:propagation}
  \text{if $\alpha$ reaches $\beta$, then } Y_\alpha(z)\ge m\,Y_\beta(z)\ \text{ for } z\in[z_1,\rho),
  \text{ for a constant } m>0 .
\end{equation}
So all the types of an SCC are simultaneously finite or infinite at $\rho$, and a type that
reaches an infinite type is infinite.

\begin{lemma}[No cycle at $z=0$]\label{lem:nilpotent}
Under \cref{hyp:wf}, $J(0)$ is nilpotent.
\end{lemma}

\begin{proof}
$J_{\alpha\beta}(0)>0$ means that some production of $\alpha$ has no atom, contains $y_\beta$, and all
its other children have types with an object of size $0$. If the graph of the positive entries
of $J(0)$ had a cycle through $\alpha_1$, going $k$ times around it (giving the other children
objects of size $0$) and closing with a smallest object of type $\alpha_1$, of size $s$, would give
infinitely many distinct objects of type $\alpha_1$ and size $s$, against \cref{hyp:wf}.
\end{proof}

\begin{remark}[$\rho>0$]\label{rem:rhopositive}
By \cref{lem:nilpotent}, $I-J(0)$ is invertible, and the analytic implicit function theorem gives
an analytic solution of $\vy=\Phi(z,\vy)$ near $0$ with value $\vY(0)$; its Taylor series is the
unique formal solution with this constant term, that is $\vY$. Hence $\rho>0$; and $\rho<\infty$ since
an algebraic entire function is a polynomial.
\end{remark}

Next, we use the classical fact that the least fixed point of a monotone polynomial system is never supercritical~\cite{EY09}:
for $0<z<\rho$ and every non-trivial SCC $C$,
\begin{equation}\label{eq:lfp}
  \lambda_C(z)\le1.
\end{equation}
For completeness, here is the argument. Let $D$ be the types reachable from $C$ outside $C$, $\Psi(\mathbf x)=\Phi_C(z,\mathbf x,\vY_D(z))$ and
$\mathbf q=\vY_C(z)>0$, a fixed point of $\Psi$. If $\Psi(\mathbf x)\le\mathbf x$ for some $\mathbf x\ge0$, then by
induction on $k$ and monotonicity, $\vY^{[k]}_C(z)\le\mathbf x$ for all $k$ (the iterates on $D$ being
below $\vY_D(z)$), so $\mathbf q\le\mathbf x$. Suppose $\lambda=\lambda_C(z)>1$, and let $\mathbf v>0$ be a right
Perron eigenvector of $J_C(z)=\Psi'(\mathbf q)$ (PF1). Since $\Psi$ is a polynomial,
$\Psi(\mathbf q-\varepsilon\mathbf v)\le\mathbf q-\varepsilon\lambda\mathbf v+K\varepsilon^2\mathbf 1\le\mathbf q-\varepsilon\mathbf v$ for
small $\varepsilon>0$: $\mathbf q-\varepsilon\mathbf v\ge0$ is a post-fixed point strictly below $\mathbf q$, a
contradiction.

\begin{lemma}[Strict monotonicity]\label{lem:strict}
For every non-trivial SCC $C$, $z\mapsto\lambda_C(z)$ is strictly increasing on $(0,\rho)$.
\end{lemma}

\begin{proof}
The entries of $J_C(z)$ are power series with nonnegative coefficients. They are not all constant,
since $J_C(0)$ is nilpotent (\cref{lem:nilpotent}) while $J_C(z)$ is irreducible, hence of positive
spectral radius, for $z>0$. So $J_C(z)\le J_C(z')$, $J_C(z)\ne J_C(z')$ for $0<z<z'<\rho$, and (PF2)
concludes.
\end{proof}

\begin{lemma}\label{lem:below}
$\lambda_C(z)<1$ for every SCC $C$ and $z\in[0,\rho)$, and $\operatorname{sr}J(z)=\max_C\lambda_C(z)<1$.
\end{lemma}

\begin{proof}
Trivial SCCs and $z=0$ are covered by \cref{lem:nilpotent}. If $\lambda_C(z)\ge1$ for some
$z\in(0,\rho)$, then $\lambda_C(z')>1$ for $z'\in(z,\rho)$ by \cref{lem:strict}, against~\eqref{eq:lfp}.
$J(z)$ is block triangular for the order of the SCCs.
\end{proof}

\begin{lemma}[The Jacobian blocks stay finite]\label{lem:finiteJ}
For every SCC $C$, the entries of $J_C(z)$ are bounded on $[0,\rho)$; so $J_C(\rho)$ exists and
$\lambda_C=\operatorname{sr}J_C(\rho)\le1$.
\end{lemma}

\begin{proof}
Let $\eta>0$ be the smallest positive entry of $J_C(z_1)$; the entries are nondecreasing, so every
positive entry of $J_C(z)$, $z\ge z_1$, is at least $\eta$. An arc $\alpha\to\beta$ of $C$ lies on a
cycle of length $\ell$ in $C$, and by (PF3) and \cref{lem:below},
$1>\lambda_C(z)^\ell\ge J_{\alpha\beta}(z)\eta^{\ell-1}$. Monotone bounded entries converge, and the
spectral radius is continuous.
\end{proof}

\begin{corollary}[Recursive productions see finite values]\label{cor:recursive}
Let $p$ be a recursive production of a type of an SCC $C$, with a child of type $\beta\in C$.
Every other type $\gamma$ occurring in $p$ (including another occurrence of $\beta$) has
$Y_\gamma(\rho)<\infty$.
\end{corollary}

\begin{proof}
$J_{\alpha\beta}(z)$ is at least $Y_\gamma(z)$ times a factor that is positive and nondecreasing on
$[z_1,\rho)$, and it is bounded by \cref{lem:finiteJ}.
\end{proof}

\begin{lemma}[Subcritical components with finite inputs]\label{lem:subfinite}
If $C$ is subcritical and every type reachable from $C$ outside $C$ has a finite value, then the
types of $C$ have finite values.
\end{lemma}

\begin{proof}
With $D$ as above and $\mathbf b(z)=\Phi_C(z,\mathbf 0,\vY_D(z))$, the right inequality
of~\eqref{eq:convex} gives $\vY_C\le\mathbf b+J_C\vY_C$; iterating, and using $\lambda_C(z)<1$, (PF4) and
\cref{lem:finiteJ}, $\vY_C(z)\le(I-J_C(z))^{-1}\mathbf b(z)\le(I-J_C(\rho))^{-1}\mathbf b(\rho)<\infty$.
\end{proof}

\begin{lemma}[Subcritical subsystems are analytic at $\rho$]\label{lem:analytic}
Let $S\subseteq\cC$ be closed under reachability, all of whose SCCs are subcritical. Then the $Y_\gamma$,
$\gamma\in S$, extend analytically to a neighbourhood of $\rho$.
\end{lemma}

\begin{proof}
By \cref{lem:subfinite}, applied from the bottom up, $\vY_S(\rho)$ is finite, and $I-J_S(\rho)$ is
invertible (block triangular, diagonal blocks of spectral radius $<1$). The implicit function
theorem gives an analytic $\tilde\vY$ near $\rho$ whose graph contains all solutions near
$(\rho,\vY_S(\rho))$; since $\vY_S(z)\to\vY_S(\rho)$, $\vY_S=\tilde\vY$ on some $(\rho-\delta,\rho)$, hence
$\tilde\vY$ continues $\vY_S$ analytically.
\end{proof}

\begin{lemma}[Infinite values]\label{lem:infinite}
(a) A linear critical component has infinite values. (b) A nonlinear component, and every type
it reaches, has finite values. (c) $Y_\alpha(\rho)=\infty$ if and only if $\alpha$ reaches a linear
critical component.
\end{lemma}

\begin{proof}
(a) Suppose the values of the linear critical component $C$ are finite. Write
$\Phi_C=A(z,\vy_D)\vy_C+\mathbf b(z,\vy_D)$, so that $A(z,\vY_D(z))=J_C(z)$. Some type of $C$ has an
exit (otherwise objects rooted in $C$ would be infinite, against \cref{hyp:wf}), so
$\mathbf b(z):=\mathbf b(z,\vY_D(z))$ has a positive entry, and stays bounded since $\mathbf b\le\vY_C$. Letting
$z\uparrow\rho$ in $\vY_C=J_C\vY_C+\mathbf b$ and multiplying by a positive left eigenvector of $J_C(\rho)$
for the eigenvalue $1$ gives $\boldsymbol\ell\cdot\mathbf b(\rho)=0$, a contradiction.
(b) Some production of $C$ has two children with types $\beta,\gamma\in C$; by
\cref{cor:recursive}, $Y_\gamma(\rho)<\infty$, and~\eqref{eq:propagation} propagates finiteness to every
type reachable from $\gamma$, which includes $C$ and everything below it.
(c) \emph{If}: (a) and~\eqref{eq:propagation}. \emph{Only if}: by induction from the bottom, an SCC
reaching no linear critical component has finite values: trivial SCCs have polynomial values,
subcritical ones use \cref{lem:subfinite}, and critical ones are nonlinear, so (b) applies.
\end{proof}

\begin{proof}[Proof of \cref{thm:classification}]
(1) The first two claims are \cref{lem:below} and \cref{lem:finiteJ}. If every SCC were subcritical, \cref{lem:analytic} with
$S=\cC$ would continue $Y_{\rt}$ analytically beyond $\rho$, whereas $\rho$ is a singularity by
Pringsheim's theorem. (2) \Cref{lem:infinite}(c) and \cref{cor:recursive}.
(3) The entries of $J_C$ for a linear $C$ are polynomials in $z$ and in the values of the types
outside $C$ occurring in recursive productions; for a polar $C$ these types reach no critical
component, and \cref{lem:analytic} applies to the set of types they reach.
(4) A nonlinear component has finite values, a type reaching a linear critical component has an
infinite one (\cref{lem:infinite}); a recursive production contains no infinite type outside its
child in the component (\cref{cor:recursive}). For the bound $d$, call a node \emph{infinite} if
its type has an infinite value. The parent of an infinite node is infinite, so the infinite nodes
form a subtree $I$ containing the root. At an infinite node of an SCC $C$ (which is linear), a
recursive production has exactly one infinite child, in $C$; an exit has at most $a$ infinite
children, in SCCs strictly below $C$. So $I$ is a union of segments (maximal paths in one SCC),
each spawning at most $a$ segments in strictly lower SCCs, hence at most $1+a+\dots+a^{h-1}\le a^h$
segments. Polar types are infinite, so every maximal connected set of polar nodes is a segment.
\end{proof}

\begin{proof}[Proof of \cref{cor:trichotomy}]
At least one component is critical, and each critical component has exactly one kind, so exactly
one case holds. In case~(i) there is no linear critical component, so all values are finite by
\cref{lem:infinite}(c).
\end{proof}

\section{Periodicity and cost model}\label{app:model}

\subsection{Reduction to a principal class}\label{app:reduction}

The objects whose size lies in a given residue class form a class of the same kind, for which every size is principal. We only
sketch the argument. Refine every type
$\alpha$ into types $(\alpha,j)$, $j\in\Z/p\Z$, counting the objects of type $\alpha$ whose size is $\equiv j\bmod p$; a production of
$\alpha$ gives the productions of $(\alpha,j)$ obtained by assigning to its children residues that add up to $j$ minus its number of
atoms. Rooted at $(\rt,r)$, this specification generates the objects of size $\equiv r\bmod p$, with the same weights; after pruning the types
without objects, it is well-founded (each of its size classes is a subset of a finite set), and it satisfies \cref{hyp:infinite} as soon as the class
$r$ is not eventually empty.
Since each refined type has a single residue, the size can then be rescaled to $(n-r)/p$ (each production receives
$(h+\sum_\beta k_\beta r_\beta-r_\alpha)/p\ge0$ atoms, where $r_\beta\in\{0,\dots,p-1\}$ is the residue of type $\beta$). The generating
function of the result is the function $f_r$ of the decomposition $Y_{\rt}(z)=\sum_{j<p}z^jf_j(z^p)$ of~\cite[Thm.~6.2]{BD15}, which is
strongly aperiodic: its coefficients satisfy a single asymptotic estimate, so every large size is principal for the new specification.
A sampler for the class $r$ is then the sampler of this paper applied to the new specification, at its own radius $\rho_r^p$.

\subsection{Standard random variables and certified bounds}

The following proposition combines Devroye's sampler for discrete log-concave laws~\cite{Dev87} with the lazy comparisons
of~\cite{BD25}.

\begin{proposition}[Standard random variables]\label{prop:arith}
A Bernoulli, geometric, Poisson, binomial, negative binomial (with shape parameter at least $1$) or univariate hypergeometric
variable whose parameters are at most polynomial in $n$ is drawn exactly with $O(\log n)$ random bits in expectation, in
$O(\log n)$ expected time in the extended RAM model, and in $\polylog(n)$ expected time if the arithmetic is done on bits.
\end{proposition}

\begin{proof}
All these laws are discrete log-concave (for the negative binomial, because its shape parameter is at least $1$), and their modes
are explicit: for instance $\lfloor\lambda\rfloor$ for $\Poi(\lambda)$ and $\lfloor(N+1)p\rfloor$ for $\Bin(N,p)$. We use the rejection
sampler of Devroye for discrete log-concave laws~\cite{Dev87} (see~\cite[Ch.~X]{Dev86} for these laws in general, and~\cite{FCT15}
for the binomial): it draws a point under an envelope made of a rectangle around the mode and two exponential tails, rounds its
abscissa to an integer $X$, and accepts if a uniform variable times the envelope is at most the mass $p_X$. It needs the mode $m$
and $p_m$, and its expected number of iterations is bounded by an absolute constant, whatever the parameters. Each iteration
evaluates the mass function at one point, that is, a few log-factorials.

The reals involved ($p_m$, the envelope, $p_X$) are never rounded: they are treated as exact reals, and computed to whatever
precision a comparison needs, so that the envelope dominates the law exactly and no bias is introduced. As in~\cite[\S4.2]{BD25}
(written there for Stam's distribution, but the argument applies verbatim), each comparison between a lazily revealed uniform
variable and such a real is decided by doubling the working precision until the two sides separate; the number of bits needed is
geometric, so a comparison reads $O(1)$ random bits and uses $O(1)$ doublings in expectation. Locating the abscissa of the point
under the envelope, whose range is polynomial in $n$, reads $O(\log n)$ bits in expectation. In the extended RAM model each
iteration costs $O(1)$ operations plus the bits read. With bit arithmetic, the first $b$ bits of a log-factorial of an integer at
most $\mathrm{poly}(n)$ are computed in time polynomial in $b$ and $\log n$~\cite[Remark~3]{BD25}, which gives a polylogarithmic
expected time.
\end{proof}

A multivariate hypergeometric split~\eqref{eq:split} is drawn as successive univariate hypergeometric variables, and a coin of
explicit real parameter is decided by one lazy comparison, with $O(1)$ random bits in expectation.

Several coins compare a uniform variable with an explicit upper bound on a value of a positive polynomial system. Such bounds
are cheap to certify, by the classical post-fixed point principle: if $\Phi$ has nonnegative coefficients and least fixed point
$\vY^\ast=\lim_k\Phi^k(\mathbf 0)$, and if $x\ge\mathbf 0$ satisfies $\Phi(x)\le x$, then
\begin{equation}\label{eq:postfixed}
  \Phi^k(\mathbf 0)\le\vY^\ast\le x\qquad\text{for every }k,
\end{equation}
since $\Phi$ is nondecreasing, so that $\Phi^k(\mathbf 0)\le x$ by induction, and the iterates increase to $\vY^\ast$.
In practice $x$ is computed by Newton iteration, inflated by a small margin, and $\Phi(x)\le x$ is
checked in interval arithmetic.

\section{Tails and costs}\label{app:tails}\label{sec:tails}

This appendix gathers the tail estimates used by \cref{lem:gencost} and the renewal lower bound used in the polar regime.

\begin{lemma}[Left tail of critical forests]\label{lem:lefttail}
Fix a sink family, and let $m_K$ be the total size of $K$ independent critical trees of this family. There are explicit $c,\lambda_0>0$ such
that $1-\phi(\lambda)\ge c\sqrt\lambda$ for $0\le\lambda\le\lambda_0$, where $\phi(\lambda)=\E[e^{-\lambda m_1}]$, and, for all $K\ge1$ and $x>0$,
$\Prob(m_K\le K^2/x)\le\exp\big(-\min(\tfrac{c^2}{4}x,\ \tfrac c2\sqrt{\lambda_0}\,K)\big)$.
\end{lemma}

\begin{proof}
$\phi(\lambda)=Y_{A}(\rho e^{-\lambda})/\tau$, and the square-root singularity of $Y_A$ at $\rho$ gives the first claim. By Markov's
inequality, for $y=K^2/x$ and $0\le\lambda\le\lambda_0$, $\Prob(m_K\le y)\le e^{\lambda y}\phi(\lambda)^K\le\exp(\lambda y-cK\sqrt\lambda)$. If
$\lambda^\ast=(cK/2y)^2\le\lambda_0$, this choice gives $-c^2x/4$; otherwise $K<cx/(2\sqrt{\lambda_0})$, and $\lambda=\lambda_0$ gives
$\lambda_0K^2/x-cK\sqrt{\lambda_0}\le-cK\sqrt{\lambda_0}/2$.
\end{proof}

The constants are certified by evaluating $1-\phi$ in ball arithmetic on a subdivision of $[0,\lambda_0]$. With $x=L=\log^2n$, the bound is
superpolynomially small as soon as $K\gtrsim\log^2n$; for smaller $K$, the small-forest branch of $\textsc{FreeForest}$ only involves forests of
polylogarithmic size.

\begin{lemma}[Certified tails of the top]\label{lem:gentails}
Assume \cref{hyp:dag} with a top component, and the parameters of \cref{sec:sinkmark} ($K_0=\sqrt n\log n$). Let $c,\lambda_0$ be given by
\cref{lem:lefttail} (the minimum over the families), $\lambda=c^2\log^2n/(16n)$ and $\gamma=c\sqrt\lambda/2$. For $n$ large, $\lambda\le\lambda_0$ and
\begin{align*}
  W_{\{K>K_0\}}&\le\overline W_1:=e^{\lambda n-\gamma K_0}\,Y_\diamond\big(z=\rho;\ \text{anchors }\tau_ie^{\gamma}\phi_i(\lambda)\big),\\
  W_{\{t>n/2,\,K\le K_0\}}&\le\overline W_2(\theta):=e^{\lambda n-\theta n/2}\,Y_\diamond\big(z=\rho e^\theta;\ \text{anchors }\tau_i\phi_i(\lambda)\big)
  \quad\text{for every }\theta>0,
\end{align*}
where $Y_\diamond(\cdot)$ denotes the value of the top system with the given parameters. Both bounds are certified by post-fixed points
(see~\eqref{eq:postfixed}). Moreover $\overline W_1\le Cn^{C'}e^{-(c^2/16)\log^2n}$, and, by \cref{claim:Q}, $\overline W_2(\theta)$ is
superpolynomially small for $\theta=c_Qc\sqrt\lambda/4$.
\end{lemma}

\begin{proof}
$W_{\{K>K_0\}}=\sum_{\varphi:K>K_0}w(\varphi)\Prob(\text{the forests have total size }n-t)$. The forests are independent, so by Markov's inequality
$\Prob(\text{total}\le n)\le e^{\lambda n}\prod_i\phi_i(\lambda)^{K_i}$; and $\mathbf 1[K>K_0]\le e^{\gamma(K-K_0)}$. Summing over all tops gives
$\overline W_1$, since $\sum_\varphi w(\varphi)\prod_is_i^{K_i}$ is the top value with anchors valued $\tau_is_i$. In the same way,
$\mathbf 1[t>n/2]\le e^{\theta(t-n/2)}$ gives $\overline W_2(\theta)$, the factor $e^{\theta t}$ being the value of the atoms at $z=\rho e^\theta$.
For the asymptotics, $e^\gamma\phi_i(\lambda)\le e^\gamma(1-c\sqrt\lambda)\le1-c\sqrt\lambda/4$ for $n$ large, so by \cref{lem:genexponents} the
top value in $\overline W_1$ is at most $\Phi(1-c\sqrt\lambda/4)\le Cn^{C'}$; and $\lambda n-\gamma K_0=\big(\frac{c^2}{16}-\frac{c^2}8\big)\log^2n$. For
$\overline W_2$, the anchors are valued at most $\tau_i(1-\delta)$ with $\delta=c\sqrt\lambda$, of order $\log n/\sqrt n$, so \cref{claim:Q} applies with
$\theta=c_Q\delta/4$, and $\theta n/2-\lambda n\gtrsim\sqrt n\log n$.
\end{proof}

In the polar regime the exceptional region is $\{j\ge1,\ K>K_0\}$ (\cref{sec:polarmark}), and the same computation applies to the frames of
\cref{lem:polarexp}, the right parts of the at most $d$ polar trees contributing at most $\sum_{m\le n}u(m)\le n+1$ each: so
$W_{\{K>K_0\}}\le(n+1)^d\,\overline W_1$, where the frame value in $\overline W_1$ is that of the frame system, finite and polynomial in $n$ by
\cref{claim:Q} with $\theta=0$.

We now turn to the frame forests. The off-spine forests of a nonlinear top sort $T$ are subcritical Galton--Watson forests, whose offspring is
the number $c_T$ of children of sort $T$ of a piece, with mean $m_T<1$; let $g_T=1-m_T$ be their \emph{gap}. A forest of $K$ such trees has
about $\min(K^2,K/g_T)$ pieces, so the small-forest branch of $\textsc{FreeForest}$, with cutoff $K^2/L$, is rare as long as $Kg_T\lesssim L$.
The two following lemmas make this precise; they are proved in \cref{app:B}, with the tools of \cref{app:Q}.

\begin{lemma}[Roots of the frame forests]\label{lem:frameroots}
There are $\vartheta_1,c,C>0$ such that, for $0<\vartheta\le\vartheta_1$, under the law of the frames produced by \cref{alg:frame} (in either mode), the
following holds for every $x\ge0$. For a nonlinear top sort $T$, with $R_T$ its number of free roots and $N_T$ its number of pieces,
$\Prob(g_TR_T>x)\le Ce^{-cx}$ and $\Prob(g_T^2N_T>x)\le Ce^{-cx}$. For a linear top sort, $R_T\le a^h$ and $\Prob(g_TN_T>x)\le Ce^{-cx}$. Moreover
$g_T\ge c\,\delta$ with $\delta=1-e^{-\vartheta}$, and the number of pieces of the frame and its number $K$ of sink anchors have $k$-th moments
$O(\delta^{-2k})$.
\end{lemma}

\begin{lemma}[Small frame forests are rare]\label{lem:smallframe}
For every nonlinear top sort $S$ there are $b,c_\ast>0$, uniform in $\vartheta\in(0,\vartheta_1]$, such that, for $2(1+\eta_0)L\le K\le c_\ast L/g_S$, the
certified bound $\overline\Pi_K$ used by $\textsc{FreeForest}(K)$ for the law $\nu_S$ can be chosen with $\overline\Pi_K\le e^{-b^2L/8}$; here $\eta_0$ is
the number of nodes of the steepest piece of sort $S$.
\end{lemma}

The following lemma is the renewal theorem, with certified constants.

\begin{lemma}[Renewal lower bound]\label{lem:renewal}
For each polar family there are explicit $m_0$ and $u_{\min}>0$ such that the renewal docking on $m$ succeeds with probability at least
$u_{\min}$ for every admissible $m\ge m_0$.
\end{lemma}

\begin{proof}
The docking succeeds with probability $u(m)=[x^m]\,1/(1-P_1(\rho x))$. The right steps have exponential tails, so $1-P_1(\rho x)$ has, besides
its simple zero at $x=1$ (and its conjugates at roots of unity in the periodic case), no zero in a disc $|x|<R$, $R>1$. In the aperiodic
case $u(m)=1/\mu+[x^m]E(x)$ with $E(x)=1/(1-P_1(\rho x))-1/(\mu(1-x))$ analytic in $|x|<R$, so $|u(m)-1/\mu|\le\max_{|x|=r}|E(x)|\,r^{-m}$ for
$1<r<R$; the maximum is certified in ball arithmetic on a subdivision of the circle, which gives an explicit $m_0$ beyond which
$u(m)\ge1/(2\mu)$. In the periodic case, the same holds along each residue class after subtracting the poles at the roots of unity.
\end{proof}

\section{Proof of the quantitative subcriticality of the frame}\label{app:Q}

This appendix proves \cref{claim:Q}. It is technical, and contains no idea used elsewhere in the paper. We first treat
\cref{hyp:dag} (\cref{Qsec:setting,Qsec:tools,Qsec:structure,Qsec:base,Qsec:F,Qsec:I,Qsec:proof}), then explain the
modifications for \cref{hyp:polar} (\cref{Qsec:polar}).

\subsection{Setting and statement}\label{Qsec:setting}

Assume \cref{hyp:wf,hyp:infinite,hyp:dag}, and that some critical component is a top component. Let $S_1,\dots,S_r$ be
the nonlinear sinks, with anchor types $A_i$ and $\tau_i=Y_{A_i}(\rho)<\infty$ (\cref{lem:infinite}).

\begin{definition}[Top system]\label{Qdef:top}
Let $\cT=\cC\setminus\{A_1,\dots,A_r\}$. For $z\ge0$, $\sigma\ge0$ and $y\in[0,\infty)^{\cT}$, let
$\Psi_\alpha(z,y;\sigma)=\Phi_\alpha(z,y)\big|_{y_{A_i}=\tau_i\sigma\ (1\le i\le r)}$ for $\alpha\in\cT$, and let
$f(z,\sigma)=\lim_{k\to\infty}\Psi^{k}(0)\in[0,\infty]^{\cT}$ be its least fixed point.
\end{definition}

\begin{lemma}[Combinatorial meaning]\label{Qlem:meaning}
For $\alpha\in\cT$, $f_\alpha(z,\sigma)=\sum_\varphi W(\varphi)z^{t(\varphi)}\prod_i(\tau_i\sigma)^{K_i(\varphi)}$, the sum ranging over the tops
rooted at $\alpha$ (objects of type $\alpha$ cut at every non-root node whose type is a sink anchor). In particular $f$ is
nondecreasing in $z$ and $\sigma$, $\sigma\mapsto f_\alpha(\rho,\sigma)$ is a power series with nonnegative coefficients, and
$f(\rho,1)=Y|_{\cT}(\rho)$.
\end{lemma}

\begin{proof}
The $k$-th iterate is the same sum restricted to the tops of height less than $k$ (as in \cref{sec:systems}), and monotone
convergence gives the formula. At $(\rho,1)$, summing over the objects hanging from the anchor leaves gives $\tau_i$ per leaf.
\end{proof}

The frame values of \cref{sec:frame} are coordinates of $f$ (the further cut at top anchors only factorises the sums,
\eqref{eq:toptilt}), and the tilt $e^{-\vartheta K}$ corresponds to $\sigma=e^{-\vartheta}$. So \cref{claim:Q} follows from the
following theorem.

\begin{theorem}\label{Qthm:main}
There are $c_Q,C_Q,C'_Q>0$ such that, for $0<\delta\le\frac12$ and $0\le\theta\le c_Q\delta$, $f(\rho e^\theta,1-\delta)$ is finite and
all its coordinates are at most $C_Q\delta^{-C'_Q}$. One can take $C'_Q\le1+a+\dots+a^{N_I-1}$, where $a$ bounds the number of
children of a production and $N_I$ is the number of strongly connected components that reach a linear top component; if there
is no linear top component, $C'_Q=0$.
\end{theorem}

We now describe the plan of the proof. It suffices to exhibit a finite $x\ge0$ with $\Psi(\rho e^\theta,x;1-\delta)\le x$ and $x\le C\delta^{-C'}$
(see~\eqref{eq:postfixed}). We split the types of $\cT$ into those with a finite value at $\rho$ (the set $F$) and the others (the
set $I$, the \emph{linear corridor}). On $F$ we start from the exact fixed point $q=f(\rho,1-\delta)$ and correct it, component
by component, to absorb the raise of $z$; the correction is controlled by the decrease $d=Y-q$ caused by the lowering
(\cref{Qsec:base,Qsec:F}). On $I$, every component is linear in its own variables, and the post-fixed point is obtained by solving a
linear system (\cref{Qsec:I}). The two examples after \cref{claim:Q} show the mechanism at work.

\subsection{Tools}\label{Qsec:tools}

All vectors are compared componentwise; $\one$ is the all-ones vector and $\norm{\cdot}$ the max norm.

We use the post-fixed point principle in the following form: by~\eqref{eq:postfixed}, if $x\ge0$ is finite and
$\Psi(x)\le x$, then the least fixed point is at most $x$; and $\Psi(x)\le x$ can be checked component by component of the
dependency graph of $\Psi$.

We also use two elementary inequalities. If $P$ is a polynomial with nonnegative coefficients in $w\in\mathbb R^m$, and
$w,h\in[0,\infty)^m$, then
\begin{equation}\label{eq:taylor}
P(w)+\nabla P(w)\cdot h+\tfrac12 D^2P(w)[h,h]\;\le\;P(w+h)\;\le\;P(w)+\nabla P(w)\cdot h+\tfrac12 D^2P(w+h)[h,h]:
\end{equation}
$P(w+h)=\sum_{k\ge0}D^kP(w)[h^{k}]/k!$ is a finite sum of nonnegative terms, which gives the left inequality, and
$P(w+h)-P(w)-\nabla P(w)\cdot h=\int_0^1(1-s)\,D^2P(w+sh)[h,h]\,ds$, where $s\mapsto D^2P(w+sh)[h,h]$ is nondecreasing, gives the right one.
If $\mu(w)=\varphi\prod_j w_j^{k_j}$ is a monomial with $\varphi>0$ and $k_\gamma\ge1$, and $a\ge b\ge0$, then
\begin{equation}\label{eq:monomial}
\mu(a)-\mu(b)\ge(a_\gamma-b_\gamma)\,\partial_\gamma\mu(b)/k_\gamma,
\end{equation}
since $\mu(a)\ge\varphi\,a_\gamma b_\gamma^{k_\gamma-1}\prod_{j\ne\gamma}b_j^{k_j}$ and $\mu(b)=\varphi\,b_\gamma\, b_\gamma^{k_\gamma-1}\prod_{j\ne\gamma}b_j^{k_j}$.
Finally, we use the following quantitative forms of classical Perron--Frobenius facts~\cite{Sen81}.

\begin{lemma}[Perron--Frobenius facts]\label{Qlem:PF}
Let $B$ be an irreducible nonnegative $k\times k$ matrix, $k\le n$, whose positive entries lie in $[\eta,H]$, with $0<\eta\le1\le H$. Let $V=(nH/\eta)^{n-1}$ and $s=\eta^{n-1}$.
\begin{enumerate}[label=(\alph*)]
\item\label{QPF:ratio} The right and left Perron vectors $v,\ell$ of $B$ satisfy $\max v/\min v\le V$ and $\max\ell/\min\ell\le V$.
\item\label{QPF:spread} If $d\ge0$ and $d\ge Bd$, then $\min d\ge s\norm d$. If $d\ge Bd+b$ with $b\ge0$, then $\min d\ge s\norm b$.
\item\label{QPF:CW} For any nonnegative matrix $B'$ (irreducible or not), if $w>0$ and $B'w\le\mu w$, then $\sr(B')\le\mu$ and $\sum_{j\ge0}B'^{\,j}w\le w/(1-\mu)$ when $\mu<1$.
\item\label{QPF:gap} If $J$ is nonnegative with $\ell J=\ell$, $\ell>0$, and $B'v'=\lambda'v'$ with $v'>0$, then $(1-\lambda')\,\ell\cdot v'=\ell\,(J-B')\,v'$.
\end{enumerate}
\end{lemma}

\begin{proof}
\ref{QPF:ratio} The Perron root satisfies $0<\lambda\le kH\le nH$ (row sums). For $\alpha,\beta$ at distance $j\le k-1$ in the graph of $B$, $(B^j)_{\alpha\beta}\ge\eta^j$, so $v_\alpha=\lambda^{-j}(B^jv)_\alpha\ge(\eta/(nH))^jv_\beta\ge v_\beta/V$. Same for $\ell$ with $B^{\top}$.
\ref{QPF:spread} By induction $d\ge B^jd$ for all $j$, so $d_\alpha\ge(B^j)_{\alpha\beta}d_\beta\ge\eta^{j}d_\beta\ge s\,d_\beta$ with $j$ the distance from $\alpha$ to $\beta$. In the second case $d\ge B^jd+\sum_{i<j}B^ib\ge B^{j'}b$ for every $j'<j$, and the same argument applies.
\ref{QPF:CW} $B'^{\,j}w\le\mu^jw$; the spectral radius is at most the operator norm for the weighted max norm $\max_\alpha|u_\alpha|/w_\alpha$.
\ref{QPF:gap} $\ell J v'=\ell v'$ and $\ell B'v'=\lambda'\ell v'$.
\end{proof}

\subsection{Structure of the top system}\label{Qsec:structure}

Reachability refers to the dependency graph $G$ of the original system. An \emph{input} of a type $\alpha\in\cT$ is a sink anchor, or a type of $\cT$ outside the component of $\alpha$, occurring in some production of $\alpha$. For a set $C$, $\In(C)$ is the set of inputs of its types; anchors are treated as parameters of value $\tau_i\sigma$.

\begin{lemma}[Top components feel the anchors]\label{Qlem:feel}
Every critical component that is not a sink, and is not polar, reaches a sink anchor. For a top component $C$, some production of a type of $C$ has an input that is a sink anchor or reaches one; if $C$ is a linear top component, this production can be chosen recursive.
\end{lemma}

\begin{proof}
Follow arcs from a top component $C$ to another critical component, and iterate in the acyclic graph of components; the last critical component reached reaches no other critical component. It is not polar (a nonlinear component reaches no linear critical component, and a linear top component reaches, through its recursive productions, types with finite values, which reach no linear critical component, \cref{thm:classification}), not a top component (those reach another critical component), so it is a nonlinear sink $S_i$, and it contains $A_i$. A path leaving $C$ leaves it through an input of some production of $C$. For a linear top component, \cref{def:kinds} provides the recursive production.
\end{proof}

\begin{definition}[$F$ and $I$]
Let $I\subseteq\cT$ be the set of types that reach a linear top component, and $F=\cT\setminus I$.
\end{definition}

\begin{lemma}\label{Qlem:FI}
\begin{enumerate}[label=(\alph*)]
\item $Y_\alpha(\rho)<\infty$ for $\alpha\in F$ and $Y_\alpha(\rho)=\infty$ for $\alpha\in I$. No type of $F$ reaches a type of $I$.
\item The strongly connected components of $\cT$ contained in $F$ are of three kinds: \emph{nonlinear top components}; \emph{trivial} components; and nontrivial components $C$ whose block $J_C^{Y}:=\partial_{y_C}\Psi_C(\rho,Y;1)$ has $\sr(J_C^Y)<1$.
\item Every strongly connected component $C\subseteq I$ is a component of $G$, is linear, and
\[
\Psi_C(z,y;\sigma)=A_C(z,y_F;\sigma)\,y_C+b_C(z,y_F,y_{I\setminus C};\sigma),
\]
where $A_C$ and $b_C$ have nonnegative coefficients, $A_C$ depends only on $z$, $\sigma$ and the types of $F$, and every monomial of $b_C$ has degree at most $a$ in $y$. Such a $C$ is a linear top component (then $\sr A_C(\rho,Y_F;1)=1$ and $A_C$ is irreducible), trivial, or nontrivial with $\sr A_C(\rho,Y_F;1)<1$.
\end{enumerate}
\end{lemma}

\begin{proof}
(a) Under \cref{hyp:dag} the linear critical components are the linear top components, so this is \cref{lem:infinite}(c); the second sentence holds since reachability is transitive.
(b) A component of $\cT$ inside $F$ either is a component of $G$ meeting no sink, or is contained in some $S_i\setminus\{A_i\}$ (sinks are only cut at their anchors). In the first case its block at $(\rho,Y;1)$ is the original block $J_C(\rho)$ (\cref{Qlem:meaning}); it is critical only if $C$ is a nonlinear top (linear tops lie in $I$, sinks are cut). In the second case its block is a principal submatrix, on a proper subset, of the irreducible matrix $J_{S_i}(\rho)$ of spectral radius $1$, hence has spectral radius $<1$ by (PF2).
(c) A type of $I$ reaches a linear top component, hence lies in no sink (a sink reaches no other critical component), so its component in $\cT$ is a component of $G$. By \cref{thm:classification}(4) it is linear and uses types reaching a linear critical component only in its exits: a recursive production has exactly one child in $C$, and its other inputs are in $F$ or are anchors. By \cref{hyp:dag} a critical component in $I$ is a linear top, with $\lambda_C=\sr A_C(\rho,Y_F;1)=1$.
\end{proof}

We fix $\delta\in(0,\frac12]$ and $\theta\in[0,1]$ throughout. Let $m=f_F(\rho,\frac12)>0$ (positive since $\rho>0$ and every type has objects), and consider the box
\[
\bx=\Bigl\{(z,y_F,\sigma):\ \rho\le z\le e\rho,\ \ m\le y_F\le Y_F+\one,\ \ \tfrac12\le\sigma\le1\Bigr\}.
\]
All the constants below depend only on the specification.
\begin{itemize}[leftmargin=1.5em]
\item $n=|\cT|$; $a\ge1$ bounds the number of children of a production.
\item $0<\eta\le1\le H$: on $\bx$, the positive entries of the blocks $\partial_{y_C}\Psi_C$ ($C\subseteq F$ nontrivial) and of the matrices $A_C$ ($C\subseteq I$ nontrivial) lie in $[\eta,H]$. Their positivity pattern does not depend on the point of $\bx$ (polynomials with nonnegative coefficients at positive arguments), and $\eta,H$ exist by monotonicity and compactness. Set $V=(nH/\eta)^{n-1}$, $s=\eta^{n-1}$ as in \cref{Qlem:PF}.
\item $L,K\ge1$: for every $\alpha\in F$ and every point of $\bx$, $\sum_u\partial_u\Psi_\alpha\le L$ and $\frac12\sum_{u,u'}\partial_u\partial_{u'}\Psi_\alpha\le K$, the sums ranging over the variables $u\in\{z\}\cup F$. $L_A\ge1$: for every $C\subseteq I$, every entry of $A_C$ satisfies $\sum_u\partial_u(A_C)_{\alpha\beta}\le L_A$ on $\bx$. $\beta_\star\ge1$: on $\bx$, $b_C\le\beta_\star(1+\norm{y_I})^{a}\one$ for every $C\subseteq I$.
\item $g_0\in(0,1]$: $1-\sr(J^Y_C)\ge g_0$ for every nontrivial component of $F$ that is not a top, and $1-\sr A_C(\rho,Y_F;1)\ge g_0$ for every nontrivial subcritical component of $I$.
\item $c_B>0$: the minimum of $\partial_\gamma\mu(b_\star)/k_\gamma$ over all monomials $\mu$ of all $\Psi_\alpha$, $\alpha\in\cT$, and of all entries of all $A_C$, and over their variables $\gamma$ (with anchors as variables of value $\tau_i\sigma$); $b_\star$ is the lower corner of $\bx$.
\item $\kappa>0$ and $\hat Y$: see \cref{Qlem:linear} and~\eqref{Qeq:Yhat}.
\end{itemize}

\subsection{The base point and the decrease}\label{Qsec:base}

Let $q=q(\delta)=f(\rho,1-\delta)$. By \cref{Qlem:meaning}, $m\le q_F\le Y_F$, so $(\rho,q_F,1-\delta)\in\bx$, and $q_F=\Psi_F(\rho,q_F;1-\delta)$ since $F$ is closed under reachability. Define the \emph{decrease}
\[
d_\alpha=Y_\alpha-q_\alpha\ \ (\alpha\in F),\qquad d_{A_i}=\tau_i\delta\ \ \text{(anchors)},\qquad \hat d_\alpha=d_\alpha+\delta,
\]
and, for a set $C$ of types,
\[
\Din(C)=\delta+\max_{\gamma\in\In(C)}d_\gamma\qquad(\max\emptyset=0).
\]
Let
\begin{equation}\label{Qeq:Yhat}
\hat Y=1+\max\Bigl(\max_{\alpha\in F}Y_\alpha,\ \max_i\tau_i\Bigr),\qquad\text{so that } \hat d_\gamma\le\hat Y\ \text{ and }\ \Din(C)\le\hat Y.
\end{equation}

\begin{lemma}[Linear lower bound]\label{Qlem:linear}
Let $\kappa=\min\bigl(\min_i\tau_i,\ \min_\gamma\partial_\sigma f_\gamma(\rho,\tfrac12)\bigr)$, the inner minimum over the types $\gamma\in F$ that reach a sink anchor. Then $\kappa>0$, and $d_\gamma\ge\kappa\delta$ for every such $\gamma$ and every anchor. If $\gamma\in F$ reaches no sink anchor, $d_\gamma=0$.
\end{lemma}

\begin{proof}
By \cref{Qlem:meaning}, $f_\gamma(\rho,\sigma)=\sum_Kc_K\sigma^K$ with $c_K\ge0$ and $\sum_Kc_K=Y_\gamma<\infty$. If $\gamma$ reaches $A_i$, an object of type $\gamma$ containing an $A_i$-node exists (\cref{hyp:wf}), and cutting it gives a top with $K\ge1$; so $\partial_\sigma f_\gamma(\rho,\frac12)=\sum_KKc_K2^{1-K}\in(0,\infty)$. By the mean value theorem, $1-(1-\delta)^K\ge K\delta(1-\delta)^{K-1}$, hence
$d_\gamma=\sum_Kc_K\bigl(1-(1-\delta)^K\bigr)\ge\delta\,\partial_\sigma f_\gamma(\rho,1-\delta)\ge\delta\,\partial_\sigma f_\gamma(\rho,\tfrac12)$. If $\gamma$ reaches no anchor, $f_\gamma$ does not depend on $\sigma$.
\end{proof}

\begin{lemma}[One-component inequality]\label{Qlem:onecomp}
Let $C\subseteq F$ be a strongly connected component, and set
\[
B=\Psi_C(\rho,Y_C,Y_{<C};1)-\Psi_C(\rho,Y_C,q_{<C};1-\delta)\ \ge0,
\]
where $<C$ denotes the types of $F$ below $C$. Then $B_\alpha\ge c_Bd_\gamma$ for every $\alpha\in C$ and every input $\gamma$ of $\alpha$; in particular $\norm B\ge c_B\max_{\gamma\in\In(C)}d_\gamma$. If $C$ is trivial, $d_C=B$. If $C$ is nontrivial, with $J=\partial_{y_C}\Psi_C(\rho,q;1-\delta)$ and $Q=D^2_{y_C}\Psi_C(\rho,q;1-\delta)[d_C,d_C]\ge0$,
\begin{equation}\label{Qeq:onecomp}
d_C\ \ge\ J\,d_C+\tfrac12Q+B.
\end{equation}
\end{lemma}

\begin{proof}
Since $Y_C=\Psi_C(\rho,Y;1)$ and $q_C=\Psi_C(\rho,q;1-\delta)$,
\[
d_C=B+\bigl[\Psi_C(\rho,Y_C,q_{<C};1-\delta)-\Psi_C(\rho,q_C,q_{<C};1-\delta)\bigr].
\]
The bracket is at least $Jd_C+\frac12Q$ by the left inequality of~\eqref{eq:taylor} (in the variables $y_C$), and vanishes if $C$ is trivial. Every monomial contributes a nonnegative amount to $B$, and a monomial containing $\gamma$ contributes at least $c_Bd_\gamma$ by~\eqref{eq:monomial}, the smaller argument being above $b_\star$.
\end{proof}

\begin{proposition}[Nonlinear top components]\label{Qprop:top}
There are $c_1,c_2>0$ such that, for every nonlinear top component $C$ and every $\delta\in(0,\frac12]$, the Perron root $1-g$ of $J=\partial_{y_C}\Psi_C(\rho,q;1-\delta)$ satisfies $0<g\le1$ and
\[
\text{(a)}\ \ g^2\ge c_1\,\Din(C),\qquad\qquad \text{(b)}\ \ \min_{\alpha\in C}d_\alpha\ \ge\ c_2\,\Din(C)/g .
\]
\end{proposition}

\begin{proof}
$J$ is irreducible with entries in $[\eta,H]$ on its pattern. Let $\ell$ be its left Perron vector with $\max\ell=1$, so $\ell\ge1/V$ (\cref{Qlem:PF}\ref{QPF:ratio}). Multiplying~\eqref{Qeq:onecomp} by $\ell$ gives
\begin{equation}\label{Qeq:star}
g\,\ell\cdot d_C\ \ge\ \tfrac12\,\ell\cdot Q+\ell\cdot B.
\end{equation}
We bound the three terms.
\begin{itemize}[leftmargin=1.5em]
\item $\ell\cdot d_C\le n\norm{d_C}$.
\item By \cref{Qlem:onecomp}, $\ell\cdot B\ge V^{-1}c_B\max_{\In(C)}d_\gamma$. By \cref{Qlem:feel} some input of $C$ is an anchor or reaches one, so $\max_{\In(C)}d_\gamma\ge\kappa\delta$ (\cref{Qlem:linear}), hence $\max_{\In(C)}d_\gamma\ge\frac{\kappa}{1+\kappa}\Din(C)$. So $\ell\cdot B\ge c_5\Din(C)$ with $c_5=c_B\kappa/((1+\kappa)V)$.
\item $C$ is nonlinear: some $\alpha_0\in C$ has a production with two children $\beta,\gamma\in C$ (possibly $\beta=\gamma$). All terms of $Q_{\alpha_0}$ are nonnegative, so $Q_{\alpha_0}\ge\partial_\beta\partial_\gamma\Psi_{\alpha_0}\,d_\beta d_\gamma\ge c_3(\min d_C)^2$, where $c_3>0$ is the value of $\partial_\beta\partial_\gamma\Psi_{\alpha_0}$ at the lower corner of $\bx$ (minimised over the finitely many nonlinear top components). From~\eqref{Qeq:onecomp}, $d_C\ge Jd_C$, so $\min d_C\ge s\norm{d_C}$ by \cref{Qlem:PF}\ref{QPF:spread}. Hence $\ell\cdot Q\ge V^{-1}c_3s^2\norm{d_C}^2$.
\end{itemize}
With $c_6=c_3s^2/(2V)$, \eqref{Qeq:star} gives $g\,n\norm{d_C}\ge c_6\norm{d_C}^2+c_5\Din(C)$. Since $\Din(C)>0$, $\norm{d_C}>0$ and $g>0$; and $g\le1$ since the Perron root is nonnegative. Then $g\ge(c_6/n)\norm{d_C}$ and $\norm{d_C}\ge c_5\Din(C)/(ng)$. Multiplying, $g^2\ge c_5c_6\Din(C)/n^2$, which is (a) with $c_1=c_5c_6/n^2$; and $\min d_C\ge s\norm{d_C}\ge sc_5\Din(C)/(ng)$, which is (b) with $c_2=sc_5/n$.
\end{proof}

\begin{lemma}[Other components of $F$]\label{Qlem:other}
Let $c_7=\min(1,sc_B)$. For every component $C\subseteq F$ that is not a nonlinear top component and every $\alpha\in C$, $\hat d_\alpha\ge c_7\Din(C)$. Moreover, if $C$ is nontrivial, the Perron root of $J=\partial_{y_C}\Psi_C(\rho,q;1-\delta)$ is at most $1-g_0$.
\end{lemma}

\begin{proof}
If $C$ is trivial, $d_\alpha=B_\alpha$. Otherwise $d_C\ge Jd_C+B$ by~\eqref{Qeq:onecomp}, so $\min d_C\ge s\norm B$ by \cref{Qlem:PF}\ref{QPF:spread}. In both cases $d_\alpha\ge sc_B\max_{\In(C)}d_\gamma$, and $\hat d_\alpha\ge c_7(\max_{\In(C)}d_\gamma+\delta)$. Finally $J\le J_C^Y$ entrywise ($q\le Y$, $1-\delta\le1$), so $\sr J\le\sr J_C^Y\le1-g_0$ by (PF2).
\end{proof}

\begin{remark}[The orders of the heuristic]\label{Qrem:orders}
\cref{Qprop:top} gives $\norm{d_C}\gtrsim\Din(C)/g$ and $g\gtrsim\norm{d_C}$, hence $\norm{d_C}\gtrsim\sqrt{\Din(C)}$ and $g\gtrsim\sqrt{\Din(C)}$. By induction, a nonlinear top component at nonlinear distance $j$ from the sinks has decrease and gap $\gtrsim\delta^{2^{-j}}$. This confirms, as lower bounds, the orders given in the heuristic paragraph after \cref{claim:Q}; the upper bounds are not needed.
\end{remark}

\subsection{Raising \texorpdfstring{$z$}{z} on the finite part}\label{Qsec:F}

From now on $z'=\rho e^{\theta}$ and $\sigma'=1-\delta$. Since $\theta\le1$, $z'-\rho=\rho(e^\theta-1)\le(e-1)\rho\theta\le2\rho\theta$. We build $x_F=q_F+e_F$ bottom-up.

\begin{lemma}[Perturbation of one component]\label{Qlem:perturb}
Let $\varepsilon_0=1/(16KLV^2)$. Let $C\subseteq F$ be a component, and assume $e_{<C}\ge0$ has been defined on the types of $F$ below $C$, with $q_{<C}+e_{<C}\le Y_{<C}+\one$. Let
\[
\varepsilon=2\rho\theta+\max_{\gamma\in\In(C)\cap F}e_\gamma .
\]
\begin{enumerate}[label=(\alph*)]
\item If $C$ is nontrivial, let $1-g$ be the Perron root of $J=\partial_{y_C}\Psi_C(\rho,q;1-\delta)$, with $0<g\le1$, and $v$ its right Perron vector normalised by $\min v=1$. If $\varepsilon\le\varepsilon_0g^2$, then $t=4L\varepsilon/g$ and $x_C=q_C+tv$ satisfy
\[
\Psi_C(z',x_C,q_{<C}+e_{<C};\sigma')\le x_C,\qquad 0\le e_C:=x_C-q_C\le\frac{4LV}{g}\,\varepsilon\le\one.
\]
\item If $C$ is trivial and $\varepsilon\le\varepsilon_0$, then $x_C=\Psi_C(z',q_{<C}+e_{<C};\sigma')$ satisfies $0\le e_C:=x_C-q_C\le2L\varepsilon\le\one$.
\end{enumerate}
\end{lemma}

\begin{proof}
(a) Let $w_0=(\rho,q_C,q_{<C})$ and $h=(z'-\rho,\,tv,\,e_{<C})\ge0$. We first check that $w_0+h$ lies in $\bx$: $tV\le 4LV\varepsilon_0g=g/(4KV)\le1$, so $q_C+tv\le Y_C+\one$. By the right inequality of~\eqref{eq:taylor} and $\Psi_C(w_0)=q_C$,
\[
\Psi_C(w_0+h)\le q_C+t\,Jv+L\varepsilon\,\one+K\norm h^2\one
\le q_C+t(1-g)v+\bigl(L\varepsilon+2K\varepsilon^2+2KV^2t^2\bigr)\one,
\]
using $\norm h\le tV+\varepsilon$. Since $\varepsilon\le\varepsilon_0\le L/(2K)$, $L\varepsilon+2K\varepsilon^2\le2L\varepsilon=tg/2$. Since $\varepsilon\le\varepsilon_0g^2$, $2KV^2t^2=2KV^2t\cdot4L\varepsilon/g\le tg/2$. The bracket is therefore at most $tg\le tg\,v$, and $\Psi_C(w_0+h)\le q_C+tv$. The bound on $e_C=tv$ follows from $\max v\le V$.
(b) Here $\Psi_C$ does not depend on $y_C$, and $\norm h\le\varepsilon$, so $e_C\le L\varepsilon+K\varepsilon^2\le2L\varepsilon\le 2L\varepsilon_0\le1$.
\end{proof}

\begin{proposition}[The finite part]\label{Qprop:F}
There are $c_F\in(0,1]$ and $M\ge1$ such that, if $0\le\theta\le c_F\delta$, the construction of \cref{Qlem:perturb} can be carried out on all components of $F$ in a topological order (lowest first), and the resulting $e_F$ satisfies
\begin{equation}\label{Qeq:invariant}
e_\alpha\ \le\ M\,\frac{\theta}{\delta}\,\hat d_\alpha\qquad(\alpha\in F).
\end{equation}
Consequently $x_F=q_F+e_F$ satisfies $m\le x_F\le Y_F+\one$ and $\Psi_F(z',x_F;\sigma')\le x_F$.
\end{proposition}

\begin{proof}
We prove by induction over the components, in topological order, that~\eqref{Qeq:invariant} holds on $C$ with a constant $M_C$, under a condition $\theta/\delta\le c_C$; then $M=\max M_C$ and $c_F=\min(1,\min c_C)$. Let $M_<$ be the maximum of the $M_{C'}$ over the components below $C$ ($0$ if there are none). For $\gamma\in\In(C)\cap F$, $\hat d_\gamma\le\Din(C)$; anchors have no $e$; and $2\rho\theta=2\rho(\theta/\delta)\delta\le2\rho(\theta/\delta)\Din(C)$. Hence
\begin{equation}\label{Qeq:epsC}
\varepsilon_C\ \le\ (2\rho+M_<)\,\frac\theta\delta\,\Din(C).
\end{equation}

\emph{Case A: $C$ is not a nonlinear top component.} If $C$ is nontrivial, its gap is $g\ge g_0$ (\cref{Qlem:other}); if it is trivial we set $g=1$. By~\eqref{Qeq:epsC} and $\Din(C)\le\hat Y$, the condition of \cref{Qlem:perturb} ($\varepsilon_C\le\varepsilon_0g_0^2$) holds as soon as
\[
\frac\theta\delta\ \le\ c_C:=\frac{\varepsilon_0g_0^2}{(2\rho+M_<)\hat Y}.
\]
Then, using $2L\le4LV/g_0$ in the trivial case and \cref{Qlem:other},
\[
e_\alpha\le\frac{4LV}{g_0}\,\varepsilon_C\le\frac{4LV(2\rho+M_<)}{g_0}\,\frac\theta\delta\,\Din(C)\le\underbrace{\frac{4LV(2\rho+M_<)}{g_0c_7}}_{=:M_C}\,\frac\theta\delta\,\hat d_\alpha .
\]

\emph{Case B: $C$ is a nonlinear top component.} By \cref{Qprop:top}(a), $\varepsilon_0g^2\ge\varepsilon_0c_1\Din(C)$, so by~\eqref{Qeq:epsC} the condition of \cref{Qlem:perturb} holds as soon as
\[
\frac\theta\delta\ \le\ c_C:=\frac{\varepsilon_0c_1}{2\rho+M_<}.
\]
Then, by \cref{Qprop:top}(b),
\[
e_\alpha\le\frac{4LV}{g}\,(2\rho+M_<)\,\frac\theta\delta\,\Din(C)\le\underbrace{\frac{4LV(2\rho+M_<)}{c_2}}_{=:M_C}\,\frac\theta\delta\,d_\alpha\le M_C\,\frac\theta\delta\,\hat d_\alpha .
\]
In both cases $e_C\le\one$ by \cref{Qlem:perturb}, which keeps the next steps in $\bx$. The inequality $\Psi_F(z',x_F;\sigma')\le x_F$ holds componentwise by construction (see~\eqref{eq:postfixed}).
\end{proof}

\begin{remark}
Case~B is the heart of the argument. The amplification $1/g$ of the perturbation is compensated exactly: the gap gives $g^2\gtrsim\Din$, which tolerates inputs perturbed by $\varepsilon\asymp(\theta/\delta)\Din$; and the decrease $d\gtrsim\Din/g$ absorbs the factor $1/g$ in the output. This is why the condition remains $\theta\lesssim\delta$ at every depth of the DAG, instead of degrading to $\theta\lesssim\delta^{2-2^{-j}}$ as a cruder perturbation argument would give.
\end{remark}

\subsection{The linear corridor}\label{Qsec:I}

\begin{proposition}[The infinite part]\label{Qprop:I}
There are $c_I\in(0,c_F]$ and constants $\Gamma_C$, $p_C\ge0$ such that, if $0\le\theta\le c_I\delta$, the following holds for every component $C\subseteq I$, processed in topological order. With
\[
A'=A_C(z',x_F;\sigma'),\qquad b'=b_C(z',x_F,x_{I\setminus C};\sigma'),
\]
we have $\sr A'<1$, the vector $x_C=\sum_{j\ge0}A'^{\,j}b'=(\mathrm{Id}-A')^{-1}b'$ satisfies $\Psi_C(z',x;\sigma')=x_C$, and $\norm{x_C}\le\Gamma_C\delta^{-p_C}$, where
\[
p_C=\begin{cases}1+a\,p_<&\text{if $C$ is a linear top component,}\\ a\,p_<&\text{otherwise,}\end{cases}
\]
with $p_<=\max\{p_{C'}:C'\subseteq I\text{ below }C\}$ (and $\max\emptyset=0$).
\end{proposition}

\begin{proof}
All the matrices $A_C(\cdot)$ below are evaluated at points of $\bx$ (\cref{Qprop:F}), so their positive entries lie in $[\eta,H]$. By induction, $\norm{x_{I\setminus C}}\le\Gamma_<\delta^{-p_<}$ on the components below $C$, so, as $\delta\le1$,
\begin{equation}\label{Qeq:bprime}
\norm{b'}\le\beta_\star(1+\Gamma_<\delta^{-p_<})^a\le\beta_\star(1+\Gamma_<)^a\,\delta^{-ap_<}.
\end{equation}
Whenever $\sr A'<1$, the series converges and $A'x_C+b'=x_C$, which is the block equation.

\emph{$C$ trivial.} $A'=0$ and $x_C=b'$.

\emph{$C$ nontrivial and subcritical.} Let $J_0=A_C(\rho,Y_F;1)$, with right Perron vector $v_0$, $\min v_0=1$, $\max v_0\le V$, and $J_0v_0\le(1-g_0)v_0$. Let $\varepsilon=2\rho\theta+\norm{e_F}\le(2\rho+M\hat Y)\theta/\delta$, by~\eqref{Qeq:invariant}. Entrywise, $A'\le A_C(\rho,q_F;1-\delta)+L_A\varepsilon\le J_0+L_A\varepsilon$, so $A'v_0\le(1-g_0+nVL_A\varepsilon)v_0\le(1-g_0/2)v_0$ provided $\theta/\delta\le g_0/(2nVL_A(2\rho+M\hat Y))$. By \cref{Qlem:PF}\ref{QPF:CW}, $\sr A'<1$ and $x_C\le\norm{b'}\sum_jA'^{\,j}v_0\le(2V/g_0)\norm{b'}$.

\emph{$C$ a linear top component.} Let $J=A_C(\rho,Y_F;1)$, irreducible with $\sr J=1$, and $\ell$ its left Perron vector, $\max\ell=1$, $\ell\ge1/V$. Let $A_b=A_C(\rho,q_F;1-\delta)$. The matrix $A'$ is irreducible; let $\lambda'$ be its Perron root and $v'$ its right Perron vector, $\min v'=1$, $\max v'\le V$. By \cref{Qlem:PF}\ref{QPF:gap},
\[
(1-\lambda')\,\ell\cdot v'=\ell\,(J-A_b)\,v'-\ell\,(A'-A_b)\,v'.
\]
Let $\Inrec(C)$ be the set of inputs of the recursive productions of $C$ (types of $F$ or anchors, \cref{Qlem:FI}(c)), and $\Drec=\delta+\max_{\Inrec(C)}d_\gamma$. If $\gamma\in\Inrec(C)$ occurs in a recursive production of $\alpha$ whose child in $C$ is $\beta$, then $(J-A_b)_{\alpha\beta}\ge c_Bd_\gamma$ by~\eqref{eq:monomial}. Hence $\ell(J-A_b)v'\ge V^{-1}c_B\max_{\Inrec(C)}d_\gamma\ge c_5\Drec$, using \cref{Qlem:feel} (some $\gamma\in\Inrec(C)$ reaches an anchor) and \cref{Qlem:linear} as in \cref{Qprop:top}. Next, $0\le A'-A_b\le L_A\varepsilon_{\mathrm{rec}}$ entrywise, with
\[
\varepsilon_{\mathrm{rec}}=2\rho\theta+\max_{\gamma\in\Inrec(C)\cap F}e_\gamma\le(2\rho+M)\frac\theta\delta\,\Drec,
\]
by~\eqref{Qeq:invariant}; so $\ell(A'-A_b)v'\le n^2VL_A\varepsilon_{\mathrm{rec}}$. Finally $0<\ell\cdot v'\le nV$. If $\theta/\delta\le c_5/(2n^2VL_A(2\rho+M))$, then
\[
1-\lambda'\ \ge\ \frac{c_5\Drec}{2nV}\ \ge\ \frac{c_5}{2nV}\,\delta=:c_9\,\delta>0.
\]
Since $b'\le\norm{b'}v'$, we get $x_C\le\norm{b'}\,v'/(1-\lambda')\le(V/c_9)\norm{b'}\,\delta^{-1}$.

In each case, \eqref{Qeq:bprime} gives $\norm{x_C}\le\Gamma_C\delta^{-p_C}$ with an explicit $\Gamma_C$. Take for $c_I$ the minimum of $c_F$ and of the finitely many thresholds above.
\end{proof}

\subsection{Conclusion of the proof}\label{Qsec:proof}

Let $\delta_1=\frac12$, $c_Q=c_I$ (\cref{Qprop:I}), and $0<\delta\le\frac12$, $0\le\theta\le c_Q\delta$ (so $\theta\le\frac12$). Let $x=(x_F,x_I)$, with $x_F$ from \cref{Qprop:F} and $x_I$ from \cref{Qprop:I}. It is a finite nonnegative vector, and $\Psi_C(z',x;\sigma')\le x_C$ for every strongly connected component $C$ of $\cT$: with inequality on $F$, with equality on $I$. By~\eqref{eq:postfixed},
\[
f(\rho e^{\theta},1-\delta)\ \le\ x .
\]
On $F$, $x_F\le Y_F+\one\le\hat Y$. On $I$, $x_C\le\Gamma_C\delta^{-p_C}$. Since $\delta\le1$, all coordinates are at most $C_Q\delta^{-C'_Q}$, with
\[
C_Q=\max\Bigl(\hat Y,\ \max_{C\subseteq I}\Gamma_C\Bigr),\qquad C'_Q=\max_{C\subseteq I}p_C .
\]
The recursion $p_C\le1+a\,p_<$ along chains of at most $N_I$ components gives $C'_Q\le1+a+\dots+a^{N_I-1}$; if there is no linear top component, $I=\emptyset$ and $C'_Q=0$. This proves \cref{Qthm:main} under \cref{hyp:dag}.

\subsection{The polar regime}\label{Qsec:polar}

Assume now \cref{hyp:wf,hyp:infinite,hyp:polar}, and that some critical component is a top component. The frames of
\cref{sec:polarmark} are the objects in which the right part of every polar tree has been removed; as in \cref{lem:polarexp},
we consider them without their sink forests (each sink anchor valued $\tau_i\sigma$) and without the bias. They are the
derivation trees of the following \emph{frame system}. For every polar component $\cL$, with anchor $A_\cL$, each type
$\beta\in\cL$ is replaced by two copies: an \emph{entry copy} $\beta^{e}$, for $\beta\ne A_\cL$, used between the entrance in $\cL$
and the root of the polar tree; and a \emph{down copy} $\beta^{d}$, used inside the down piece, where $A_\cL^{d}$ is the root of the
down piece. The equations are those of $\Phi$, with sink anchors valued $\tau_i\sigma$, and with the children renamed as follows:
\begin{itemize}[nosep]
\item in the productions of a type outside the polar components, and of an entry copy, a child $\beta\in\cL\setminus\{A_\cL\}$
  becomes $\beta^{e}$, and a child $A_\cL$ becomes $A_\cL^{d}$: the polar tree starts, and only its down piece is kept;
\item in the productions of a down copy, a child $\beta\in\cL\setminus\{A_\cL\}$ becomes $\beta^{d}$, and a child $A_\cL$ is deleted
  (the production is removed), since a down piece contains no $A_\cL$-leaf.
\end{itemize}
Let $\Psi$ be this system, $f(z,\sigma)$ its least fixed point, and $Y=f(\rho,1)$. As in \cref{Qlem:meaning}, $f_\alpha(z,\sigma)$ is the
sum of $W(\varphi)z^{t(\varphi)}\prod_i(\tau_i\sigma)^{K_i(\varphi)}$ over the frames rooted at $\alpha$, and the frame weights
$w^{(j)}_k$ of \cref{lem:polarexp} are coefficients of $f_0(\rho,\cdot)$.

\begin{lemma}\label{Qlem:polar}
For the frame system, \cref{Qlem:feel,Qlem:FI} hold, with $Y=f(\rho,1)$, with $I$ the set of types that reach a linear top
component, and with ``component of $G$'' replaced by ``component of the frame system''.
\end{lemma}

\begin{proof}
\emph{The components.} The copies of a polar component $\cL$ form components whose blocks are principal submatrices, on proper
subsets, of the block of $\cL$: the entry copies of $\cL\setminus\{A_\cL\}$, and the down copies of $\cL\setminus\{A_\cL\}$
($A^d_\cL$ is trivial, since no down copy has a child $A_\cL$). By \cref{thm:classification}(3), the entries of these blocks only
involve types that reach no critical component, whose values are unchanged and finite; and the block of $\cL$ at $\rho$ is
irreducible with spectral radius $1$. So, by (PF2), every copy is trivial or has spectral radius $<1$ at $(\rho,Y;1)$, and it is
linear. Every other component is a component of $G$ that is not polar, with the same Jacobian block as in the original system: its
recursive productions only contain types with finite values (\cref{cor:recursive}), which reach no polar component
(\cref{lem:infinite}), so the renaming only affects its exits.
\emph{\Cref{Qlem:feel}.} A nonlinear component reaches no linear critical component, and the recursive productions of a linear top
component contain a type with a finite value reaching a critical component, hence a nonlinear one
(\cref{thm:classification}(4)). Following critical components downwards from a top component, we therefore only meet nonlinear
components, and end at a nonlinear sink.
\emph{\Cref{Qlem:FI}.} (a) The linear critical components of the frame system are the linear top components, the polar ones having
been replaced by copies; so, by the argument of \cref{lem:infinite} applied to the frame system, $Y_\alpha<\infty$ exactly for the
types that reach no linear top component. (b) A component in $F$ is a nonlinear top component, a trivial one, a subcritical
component of $G$, the remnant $S_i\setminus\{A_i\}$ of a sink, or a copy of a polar component; the last three have spectral radius
$<1$ at $(\rho,Y;1)$. (c) A component in $I$ is linear: a copy of a polar component, or a component of $G$ that reaches a linear top
component, hence linear by \cref{thm:classification}(4). In both cases its recursive productions only contain, besides their
child in the component, types with finite values, which lie in $F$, or anchors. A critical component in $I$ is a linear top
component, whose block is unchanged, irreducible, with spectral radius $1$.
\end{proof}

The rest of the proof (\cref{Qsec:base,Qsec:F,Qsec:I,Qsec:proof}) only uses the fixed-point equations of $\Psi$,
\cref{Qlem:meaning,Qlem:feel,Qlem:FI} and \cref{Qlem:linear}, whose proof only uses \cref{Qlem:meaning}. It therefore applies verbatim,
and \cref{Qthm:main} holds for the frame system.

\begin{remark}[Constants]
All the constants are explicit in terms of $n$, $a$, $\rho$, the box $\bx$ and the quantities $\eta,H,L,K,L_A,\beta_\star,g_0,c_B,c_3,\kappa,\hat Y$,
but far from optimal (for instance $V=(nH/\eta)^{n-1}$). The algorithm only needs their existence: for each given $n$, the bounds
used by the coins are certified by post-fixed points (see~\eqref{eq:postfixed}).
\end{remark}

\section{The frame forests}\label{app:B}

This appendix proves \cref{lem:frameroots,lem:smallframe}, on which the cost of an iteration rests (\cref{lem:gencost}). It is
technical. The setting is that of \cref{sec:frame}, with a top component reachable and $\vartheta\le\vartheta_1$ small. For a top sort $T$, let
$c_T(u)$ be the number of children of sort $T$ of a frame piece $u$, $m_T=\E_{\nu_T}[c_T]$ the continuation probability of a sort-$T$ piece,
and $g_T=1-m_T$ its \emph{gap}. By \cref{lem:uniformc} and its proof, the offspring laws of the pieces have exponential moments uniformly
in $\vartheta\in(0,\vartheta_1]$, and so does the size-biased law $\hat\nu$ of the spine pieces (see~\eqref{eq:spine}): if $u^\ast$ is a fixed sort-$T$ piece
with a child of sort $S'$, then $a_T\ge\nu_T(u^\ast)a_{S'}$, so the weights $a_{S'}/a_T$ in $\hat\nu_T$ are bounded uniformly.

\subsection{Near-critical Galton--Watson trees}\label{Bsec:GW}

We start with standard estimates on near-critical Galton--Watson trees, with explicit constants.

\begin{lemma}[Near-critical total progeny]\label{Blem:GW}
Let $\xi$ be an offspring law on $\N$ with mean $m=1-g\in(0,1)$ and generating function $\phi$, and let $B\ge1$ bound $\phi''/2$ on $[0,2]$.
Let $N$ be the total progeny of a Galton--Watson tree with offspring law $\xi$, and $c_0=1/(4+24B)$.
\begin{enumerate}[nosep,label=(\alph*)]
\item For $0\le\lambda\le1$, $1-\E[e^{-\lambda N}]\ge\min\big(\tfrac12,\ \tfrac{\lambda}{8g},\ \sqrt{\lambda/(8B)}\big)$.
\item For $0\le\lambda\le c_0g^2$, $\E[e^{\lambda N}]\le1+4\lambda/g$. Consequently, for a forest of $R$ independent trees,
  $\Prob(N_R\ge y)\le\exp(-c_0g^2y+4c_0gR)$ for every $y\ge0$.
\end{enumerate}
\end{lemma}

\begin{proof}
(a) Let $x=1-\E[e^{-\lambda N}]\in(0,1)$. Decomposing at the root, $1-x=e^{-\lambda}\phi(1-x)$, and $\phi(1-x)\le1-mx+Bx^2$ by Taylor's
formula. If $x\ge\frac12$ we are done. Otherwise, with $e^{-\lambda}\le1-\lambda/2$ and $1-mx+Bx^2\ge1-mx\ge\frac12$,
$1-x\le1-mx+Bx^2-\lambda/4$, that is $\lambda/4\le gx+Bx^2$; so $gx\ge\lambda/8$ or $Bx^2\ge\lambda/8$.
(b) $\E[e^{\lambda N}]-1$ is the limit of the iterates from $0$ of $F(x)=e^\lambda\phi(1+x)-1$ (the $k$-th iterate restricts to the trees of height
less than $k$), so it is at most any $\bar x\ge0$ with $F(\bar x)\le\bar x$ (see~\eqref{eq:postfixed}). Take $\bar x=4\lambda/g\le1$. With $e^\lambda\le1+2\lambda$,
$\phi(1+\bar x)\le1+m\bar x+B\bar x^2$ and $m\bar x=\bar x-4\lambda$,
\[
  F(\bar x)\le2\lambda+(1+2\lambda)(\bar x-4\lambda+B\bar x^2)\le\bar x-2\lambda+2\lambda\bar x+3B\bar x^2
  \le\bar x-2\lambda+(8c_0+48Bc_0)\lambda\le\bar x ,
\]
using $\lambda\le c_0g^2$. The tail bound follows from Markov's inequality with $\lambda=c_0g^2$.
\end{proof}

\subsection{Gaps}\label{Bsec:gaps}

We use the notation of \cref{app:Q} with $\theta=0$ and $\delta=1-e^{-\vartheta}$, so that the values that define the tilted piece laws are
$q=f(\rho,1-\delta)$ (in the polar regime, of the frame system of \cref{Qsec:polar}). For a nonlinear top component $T$, let $g^{\mathrm P}_T$ be the
Perron gap of $J_T=\partial_{y_T}\Psi_T(\rho,q;1-\delta)$; for a linear one, of $A_T(\rho,q_F;1-\delta)$.

\begin{lemma}\label{Blem:gaps}
There are $\delta_1,c,C>0$ such that, for $0<\delta\le\delta_1$:
\begin{enumerate}[nosep,label=(\alph*)]
\item $c\,g^{\mathrm P}_T\le g_T\le C\,g^{\mathrm P}_T$ for every top sort $T$;
\item $g^{\mathrm P}_T\le C\min_{\alpha\in T}d_\alpha$ for every nonlinear top component $T$;
\item if the pieces of a nonlinear top sort $U$ can have children of a nonlinear top sort $T$, then $g_U^2\ge c\,g_T$; if the continuing pieces of a
  linear top sort $U$ can have such children, then $g_U\ge c\,g_T$.
\end{enumerate}
\end{lemma}

\begin{proof}
(a) $m_T$ is the derivative at the fixed point of the generating function of the sort-$T$ pieces with respect to the value of $A_T$, that is,
the first-return weight at $A_T$ of the block $J$ of $T$. By the Schur complement, $1-m_T=\det(\mathrm{Id}-J)/\det(\mathrm{Id}-J_{-A_T})$, where
$J_{-A_T}$ removes the row and column of $A_T$. As $\delta\to0$, $J$ tends to the block at $(\rho,Y;1)$, which is irreducible with Perron root
$1$, simple; so the other eigenvalues of $J$ stay at distance at least $c$ from $1$, and $\det(\mathrm{Id}-J)\asymp g^{\mathrm P}_T$. And
$\operatorname{sr}(J_{-A_T})$ stays below $1$ (it is at most its value at $(\rho,Y;1)$, which is $<1$ by (PF2)), so $\det(\mathrm{Id}-J_{-A_T})\asymp1$.
(b) The entries of $J_T$ are polynomials in $q$, so $J_T(\rho,Y;1)-J_T(\rho,q;1-\delta)\le L'(\norm{d_T}+\Din(T))$ entrywise on its pattern. With $v$
the right Perron vector of $J_T(\rho,Y;1)$, $J_T(\rho,q;1-\delta)v\ge(1-nVL'(\norm{d_T}+\Din(T)))v$, so $g^{\mathrm P}_T\le nVL'(\norm{d_T}+\Din(T))$ by
the Collatz--Wielandt bound. Finally $\norm{d_T}\le\min d_T/s$ (\cref{Qlem:PF}\ref{QPF:spread}) and $\Din(T)\le\min d_T/c_2$
(\cref{Qprop:top}(b), as $g\le1$).
(c) The decrease propagates upwards with a constant factor: $d_\alpha\ge sc_B\,d_\gamma$ for an input $\gamma$ of a type $\alpha$ outside the nonlinear top
components (proof of \cref{Qlem:other}), $\min d_C\ge c_2\Din(C)$ for a nonlinear top component $C$ (\cref{Qprop:top}(b)), and $\min d_C\ge s\norm{d_C}$
inside a component. If the pieces of $U$ have children of sort $T$, some input of $U$ reaches $A_T$, so $\Din(U)\ge c\min d_T\ge c\,g^{\mathrm P}_T$ by (b). If
$U$ is nonlinear, $(g^{\mathrm P}_U)^2\ge c_1\Din(U)$ (\cref{Qprop:top}(a)). If $U$ is linear and its recursive productions contain such an input,
$1-\operatorname{sr}A_U(\rho,q_F;1-\delta)\ge c_5\Drec(U)/(2nV)$ by the proof of \cref{Qprop:I} with $\theta=0$, and $\Drec(U)\ge c\,g^{\mathrm P}_T$. Conclude with
(a). In the polar regime, the bias $1/h_\cL$ only multiplies the weights of pieces that contain polar anchors; nonlinear top pieces and the
continuing pieces of linear top sorts never do (\cref{thm:classification}(4)), so their laws are unchanged, and $m_U$ can only decrease.
\end{proof}

\subsection{Roots and pieces}\label{Bsec:roots}

\begin{proof}[Proof of \cref{lem:frameroots}]
For a top sort $T$, let $R_T$ be its number of free roots and $N_T$ its number of pieces in the frame. Every random variable below
has a tail bounded by $Ce^{-cx}$ at the stated scale, with constants uniform in $\vartheta$; we say that it is \emph{of order} this scale.
Sums of boundedly many variables of order $s$ are of order $s$. We proceed by induction over the sorts, in the topological order of
\cref{alg:frame}.

\emph{Linear top sorts.} A type of a linear top component only occurs in exits (\cref{thm:classification}(4)), and the nodes whose types
reach a linear critical component form at most $a^h$ segments (proof of \cref{thm:classification}(4)); so $R_T\le a^h$. Each chain has a geometric
length of parameter $g_T$, and the spine has at most one segment of sort $T$, also geometric of parameter $g_T$: $N_T$ is of order $1/g_T$.

\emph{Nonlinear top sorts.} The free roots of sort $T$ are the children of sort $T$ of the root piece, of the boundedly many down pieces, of
the spine pieces, and of the off-spine pieces of the sorts processed before $T$; plus the non-continuing children of sort $T$ of the
spine pieces of sort $T$. The children of a piece have exponential moments, uniformly.
\begin{itemize}[nosep,leftmargin=*]
\item The spine has at most one segment per sort, of geometric length of parameter $g_U$. Only the sorts $U$ whose pieces can have
  children of sort $T$ matter, or $U=T$; for them $g_U\ge c\,g_T$ (\cref{Blem:gaps}(c), and $g_U\ge g_U^2$). The number of these spine pieces is
  of order $1/g_T$, and so is the number of their children of sort $T$.
\item For a sort $U$ processed before $T$, the children of sort $T$ of its off-spine pieces are $\sum_{j\le N_U}\chi_j$, where the $\chi_j$ are the
  numbers of children of sort $T$ of the successive pieces of independent forests; since $\chi_j\ge0$, on $\{N_U\le y\}$ this sum is at most
  the sum of $y$ independent copies, which exceeds $Cy+t$ with probability at most $e^{-ct}$. By induction $N_U$ is of order $1/g_U^2$
  if $U$ is nonlinear and $1/g_U$ if it is linear, and these scales are at most $1/(cg_T)$ when the (continuing) pieces of $U$ can have
  children of sort $T$ (\cref{Blem:gaps}(c)). A linear sort whose continuing pieces have no child of sort $T$ has such children only in
  its exits, at most $a\cdot a^h$ of them. So this contribution is of order $1/g_T$.
\end{itemize}
Hence $R_T$ is of order $1/g_T$. Given $R_T$, the off-spine forest of sort $T$ is a forest of $R_T$ independent Galton--Watson trees with
offspring $c_T$ (see~\eqref{eq:spine}), so by \cref{Blem:GW}(b), $\Prob(g_T^2N_T>x\mid R_T)\le e^{-c_0x+4c_0g_TR_T}$, and $\E[e^{4c_0g_TR_T}]\le C$
once $c_0$ is reduced below the rate of the tail of $g_TR_T$. With the spine segment, $N_T$ is of order $1/g_T^2$.

Finally, we bound the moments. The gaps are at least of order $\delta$: $g_T\ge c\,g^{\mathrm P}_T\ge c\sqrt{c_1\Din(T)}\ge c\sqrt{c_1\delta}$ for a nonlinear top sort
(\cref{Blem:gaps}(a), \cref{Qprop:top}(a)), and $g_T\ge c\,c_5\delta/(2nV)$ for a linear one (proof of \cref{Qprop:I}). The total number of pieces is a sum
of boundedly many $N_T$, plus the boundedly many explicit pieces, so its $k$-th moment is $O(\delta^{-2k})$; and so is that of the number $K$ of
sink anchors, a sum over the pieces of variables with exponential moments.
\end{proof}

\subsection{Small subcritical forests}\label{Bsec:small}

\begin{proof}[Proof of \cref{lem:smallframe}]
Let $S$ be a nonlinear top sort, $\eta_0$ the number of nodes of its steepest piece, and $B$ the bound of \cref{Blem:GW} for the offspring law of
$c_S$ under $\nu_S$, uniform in $\vartheta$. For a sort-$S$ tree with $N$ pieces, the diagonal sum is $\sum_j\eta(u_j)+\eta_0\sum_j(c_S(u_j)-1)=
\sum_j\eta(u_j)-\eta_0\ge N-\eta_0$. So, with $\psi(\lambda)$ the Laplace transform of the diagonal sum of one tree, $\psi(\lambda)\le e^{\lambda\eta_0}(1-x)$, where
$x\ge\min(\frac12,\lambda/(8g_S),b\sqrt\lambda)$ and $b=(8B)^{-1/2}$ (\cref{Blem:GW}(a)). By Markov's inequality,
\[
  \Pi_K\ \le\ \overline\Pi_K:=\min\big(1,\ e^{\lambda D_K}\psi(\lambda)^K\big)\ \le\ \exp\big(\lambda(D_K+\eta_0K)-Kx\big).
\]
Take $\sqrt\lambda=bL/(2K)$, and $D_K=\lceil K^2/L\rceil$ (we may assume $D_K\ge D_0$). If $K\ge2(1+\eta_0)L$, then $\lambda\le1$, $\lambda(D_K+\eta_0K)\le
\frac{b^2L}4+\frac{b^2L}8$; if moreover $Kg_S\le c_\ast L$ with $c_\ast=b\sqrt B/(2\sqrt8)$, then $\lambda\ge8g_S^2/B$, so $b\sqrt\lambda\le\lambda/(8g_S)$ and
$x\ge\min(\frac12,b\sqrt\lambda)=b\sqrt\lambda=b^2L/(2K)$. The exponent is at most $\frac{b^2L}4+\frac{b^2L}8-\frac{b^2L}2=-\frac{b^2L}8$. The bound
$\overline\Pi_K$ is certified with an upper bound on $\psi(\lambda)$, the value at the root of the system of the sort-$S$ trees with every node weighted
by $e^{-\lambda}$, by a post-fixed point (see~\eqref{eq:postfixed}).
\end{proof}

\section{Deferred proofs}\label{app:proofs}

This appendix contains the proofs that were moved out of the main text, in their order of appearance.

\subsection{Proof of \cref{lem:dominant}}\label{proof:dominant}

\begin{proof}
We first show that the admissible sizes lie in one coset. Let $H$ be the subgroup of $\Z/p\Z$ generated by the residues of the diagonal
coordinates $\ut(u)$, $u\in\cU$. For an object with step word $u_1\cdots u_k$, $\sum_j(\ell_j-1)=-1$, so its size is
$n=\sum_jv_j=v_0+\sum_j\ut(u_j)$: every admissible size lies in the coset $v_0+H$.
Next, a \emph{context} is an object of type $A$ with one marked $A$-leaf left empty; if it has $s$ atoms and
weight $\omega$, grafting an object in the hole is injective from $\cT_{A,n}$ to $\cT_{A,n+s}$, so $Z_{n+s}\ge\omega Z_n$.
Let $T_0$ be an object of size $v_0$ (a single piece of step $\us$), and $u_+=(v_+,\ell_+-1)$ a step with $\ell_+\ge2$
(it exists since $\cS$ is nonlinear, see the proof of \cref{lem:Hlinear}). For a step $u=(v,\ell-1)$ with $\ell\ge1$, a piece of
step $u$ with one hole and its other $A$-leaves filled with $T_0$ is a context of size $\ut(u)$. For a step with $\ell=0$, a
piece of step $u_+$ with one hole, one leaf filled with a piece of step $u$ (an object of size $v$) and the others with $T_0$
is a context of size $\ut(u_+)+\ut(u)$. So the set $\mathcal K$ of context sizes is contained in $H$ and generates it.
We now compare growth rates. For a class $r$, let $\gamma_r=\limsup_{n\equiv r}Z_n^{1/n}$, which is $1/\rho_r$ for a class that is not
eventually empty and $0$ otherwise, by~\eqref{eq:BD}. Since $Z_{n+s}\ge\omega Z_n$ for $s\in\mathcal K$, $\gamma_{r+s}\ge\gamma_r$. As
$\mathcal K$ generates the finite group $H$, every element of $H$ is a sum of elements of $\mathcal K$, and $ps\equiv0$; so
$\gamma$ is constant on each coset of $H$. On the coset $v_0+H$ it equals $\max_r\gamma_r=1/\rho$, and the other classes contain
no admissible size. Hence every class with infinitely many admissible sizes is dominant. The same argument applied to the
exponents shows that they are principal: for two dominant classes, $Z_{n+s}\ge\omega Z_n$ gives $\alpha_{r+s}\ge\alpha_r$, so $\alpha_r$ is
constant on the coset.
Finally, by~\eqref{eq:BD}, $\rho^nZ_n\sim C_rn^{\alpha_r}$ with $\alpha_r\ge-3/2$ along each such class; the finitely
many remaining admissible sizes have $Z_n>0$.
\end{proof}

\subsection{Proof of \cref{prop:interp}}\label{proof:interp}

\begin{proof}
The forward phase has at most $4/3$ rounds in expectation. Let $L$ be the length of the crossing batch;
the variance $s^2$ over any sub-block is at most $\hat s^2$.
We first show that a round is good with probability at least $1/2$. The first split fails only if $F$ over the first
$r_+<c$ steps is below $g$, while its mean is $\ge g+\delta$; the second only if $F$ over the first
$r_->0$ steps is $\ge g$, while its mean is $\le g-\delta$. By Chebyshev's inequality each has conditional
probability at most $cs^2/\delta^2\le1/\ln^2(c+1)$, which is $\le1/4$ for $c>c_0\ge e^2$.
Next, good rounds shrink the chunk doubly exponentially: by~\eqref{eq:shrink}, a good round gives
$c'\le3(\hat s+1)\sqrt c\ln(c+1)$; for $C_0$ large, $c>c_0$ implies $3(\hat s+1)\ln(c+1)\le c^{1/4}$, so
$\ln c'\le\frac34\ln c$. Since $c\le L$ initially and never increases, at most
$G=\lceil\log_{4/3}(\ln L/\ln c_0)\rceil+1$ good rounds occur before $c\le c_0$.
Finally, the expected number of interpolation rounds is at most $2\E[G]=O(\E\log\log(L+2))=
O(\log\log n)$, since $\E L\le2x+2$. The halving phase starts from at most $c_0$ steps and takes
$O(\log(\hat s+2))$ rounds; $\E\hat s=O(\log n)$ and Jensen's inequality give $O(\log\log n)$.
\end{proof}

\subsection{Proof of \cref{lem:forestbound}}\label{proof:forestbound}

\begin{proof}
Write $x=x_D$, $p_\star=\nu_{\us}$, $p_{\ne}=\sum_{u\ne\us}\nu_u$ ($=1-p_\star$ for a law). The diagonal coordinates $\ut_1,\dots,\ut_k\ge1$ of $N$ sum to
$D$, so $1\le k\le D$.
\emph{Step 1.} Since $\ln\cosh$ is convex, $\prod_j\cosh(x\ut_j)\ge\cosh(xD/k)^k=\cosh(\varepsilon\sqrt D/k)^k$.
\emph{Step 2.} From $\cosh y\le1+\frac{y^2}2e^{|y|}$ and $x\le\theta_0/2$,
$M(x)/p_{\ne}\le1+C_1/D$ with $C_1=\frac{\varepsilon^2}{2p_{\ne}}\sum_u\nu_u\ut(u)^2e^{\theta_0\ut(u)/2}$; as $k\le D$,
$(M/p_{\ne})^k\le e^{C_1}$.
\emph{Step 3.} $\frac{(k+k_\star-1)!}{k!k_\star!}p_{\ne}^kp_\star^{k_\star}=\frac1k\mathrm{NB}_k(k_\star)$, where
$\mathrm{NB}_k(j)=\binom{k+j-1}{j}p_{\ne}^kp_\star^{j}$ is the negative binomial law, a sum of $k$ i.i.d.\ geometric
variables (for a subprobability, normalise $p_\star$ and $p_{\ne}$ by their sum $s\le1$: this only adds a factor $s^{k+k_\star}\le1$);
by Stirling's formula $\max_j\mathrm{NB}_k(j)\le C_2\min(1,k^{-1/2})$, with $C_2$ depending only on a lower bound on $p_\star$ (it can be
taken of order $p_\star^{-1/2}$).
So $R_K(P)\le K\,e^{C_1}C_2\,k^{-3/2}\cosh(\varepsilon\sqrt D/k)^{-k}$.
\emph{Step 4.} Let $y=\varepsilon\sqrt D/k$. If $y\ge1$, then $\cosh y\ge e^y/2$ and $k\le\varepsilon\sqrt D$ give
$\cosh(y)^{-k}\le2^ke^{-\varepsilon\sqrt D}\le e^{-(1-\ln2)\varepsilon\sqrt D}\le c_3D^{-3/2}$, with
$c_3=\sup_{D\ge1}D^{3/2}e^{-(1-\ln2)\varepsilon\sqrt D}$. If $y\le1$, then $\ln\cosh y\ge c_0y^2$ with $c_0=\ln\cosh1$
(the function $\ln\cosh(y)/y^2$ is non-increasing), so with $k=\kappa D$,
$k^{-3/2}\cosh(y)^{-k}\le D^{-3/2}\kappa^{-3/2}e^{-c_0\varepsilon^2/\kappa}\le D^{-3/2}\big(3/(2ec_0\varepsilon^2)\big)^{3/2}$.
Hence $c^{-1}=e^{C_1}C_2\max\big(c_3,(3/(2ec_0\varepsilon^2))^{3/2}\big)$ works.
\end{proof}

\subsection{Proof of \cref{lem:forestlocal}}\label{proof:forestlocal}

\begin{proof}
(i) The anchor type $A$ of the family, with the subcritical components below it, satisfies \cref{hyp:irr}, and
$\Prob(m_1=y)=\rho^yZ^{(A)}_y/\tau$; the first bound is \cref{lem:dominant}. For the second, $Y_A$ has a square-root singularity at
$\rho$ (the Drmota--Lalley--Woods theorem~\cite{Drm97}, or~\cite[Thm.~5.3]{BD15} with $k_j=1$), so $1-\phi(\lambda)\le C\sqrt\lambda$,
where $\phi(\lambda)=\E[e^{-\lambda m_1}]$; and $(1-e^{-1})\Prob(m_1\ge y)\le\E[1-e^{-m_1/y}]=1-\phi(1/y)$.
(ii) With $x=m/2$, $\Prob(R\ge x)\le\sum_j\Prob(X_j\ge x)+\Prob\big(\sum_jX_j\mathbf 1[X_j<x]\ge x\big)$, and
$\E[X_j\mathbf 1[X_j<x]]=\sum_{1\le y<x}\Prob(y\le X_j<x)\le\sum_{1\le y<x}\Prob(X_j\ge y)\le2C_2\sqrt x$; by Markov's inequality, $\Prob(R\ge x)\le3C_2K'x^{-1/2}$, which is
at most $1/2$ for $K'\le\varepsilon\sqrt m$ with $\varepsilon$ small.
(iii) For $1\le j\le K$ and $m'$ in the window, let $E_j(m')$ be the event that $R'=m'$, that the $j$-th tree has size $m'-R_j$, and
that $R_j<m/2$, where $R_j$ is the total size of the other trees. For a fixed $m'$ these events are disjoint, since on $E_j(m')$ the
$j$-th tree is the only one of size $>m'/2$. By the proof of \cref{lem:dominant}, the sizes of the trees of a family lie in a coset
$v_0+H$ modulo the period, and every large element of this coset is admissible. For every value $x<m/2$ of $R_j$, the window contains
an $m'$ with $m'-x$ in this coset, and $m'-x\ge m/2$ is large; so by (i),
$\sum_{m'}\Prob(E_j(m'))\ge c_1(m+P)^{-3/2}\Prob(R_j<m/2)\ge\frac{c_1}2(m+P)^{-3/2}$ by (ii). Sum over $j$.
\end{proof}

\subsection{Proof of \cref{lem:genlower}}\label{proof:genlower}

\begin{proof}
$\rho^{n'}Z_{n'}=\sum_\varphi w(\varphi)\Prob(\text{the forests have total size }n'-t)$, the forests being independent critical forests of the
families, with $K_i$ roots each. Restrict to the tops with $K\le\varepsilon'\sqrt n$ and $t\le n/2$, with $\varepsilon'=\varepsilon/\sqrt2$. For such a top,
\cref{lem:forestlocal}(iii), applied to the $K$ trees of all families and to the window starting at $n-t$, gives
$\sum_{n'}\Prob(\text{total}=n'-t)\ge\frac{c_1}2K(n+P)^{-3/2}$. So
$\sum_{n'}\rho^{n'}Z_{n'}\ge\frac{c_1}2(n+P)^{-3/2}\big(A(\varepsilon'\sqrt n)-E\big)$, where $E$ is the contribution of the tops with $K\le\varepsilon'\sqrt n$ and $t>n/2$. With
$\delta=1/(\varepsilon'\sqrt n)$ and $\theta=c_Q\delta/2$,
\[
  E\le\varepsilon'\sqrt n\sum_\varphi w(\varphi)\,e^{\theta(t-n/2)}\,e^{\delta(\varepsilon'\sqrt n-K)}
  \le\varepsilon'\sqrt n\,e^{1-c_Q\sqrt n/(4\varepsilon')}\,C_Q(\delta/2)^{-C'_Q},
\]
by \cref{claim:Q} applied with $\delta/2$ (the sum is the frame value at $z=\rho e^\theta$ with anchors valued $\tau_ie^{-\delta}\le\tau_i(1-\delta/2)$). This is
superpolynomially small, whereas $A(\varepsilon'\sqrt n)\asymp n^{(\alpha+2)/2}$ by \cref{lem:genexponents}. The last claim is
\cref{lem:window}.
\end{proof}

\subsection{Proof of \cref{lem:polarexp}}\label{proof:polarexp}

\begin{proof}
(a) Mark the polar anchors by a variable $u$. The frame values form a positive polynomial system in $(s,u)$, and
$\Phi_j(s)=\sum_kw^{(j)}_ks^k=\frac1{j!}\partial_u^j\Phi(s,u)|_{u=0}$. Differentiating the system $j$ times in $u$ at $u=0$ gives a positive
polynomial system in $s$ for the derivatives (the derivative $y_u$ of a solution of $y=P(s,u,y)$ solves the linear system
$y_u=P_u+P_yy_u$, with nonnegative coefficients, and similarly for higher derivatives), analytically well-defined at $s=0$ as in
\cref{lem:genexponents}. So the Banderier--Drmota theorem~\eqref{eq:BD} applies to $\Phi_j$, whose radius is at least $1$ by \cref{lem:topsubcritical}; conclude as in
\cref{lem:genexponents} (if the radius is larger than $1$, or if all exponents of the classes of radius $1$ are $<-1$, $A_j$ and $B_j$ are
bounded).
(b) $\Xi=\sum_\varphi w(\varphi)e^{-\vartheta K}\prod_bh_b^{-1}\le\sum_jh_{\min}^{-j}B_j(\vartheta)$, since the sink forests have total weight $1$, and
$h_\cL=\sum_up_u(1-e^{-v(u)/n})\ge1-e^{-1/n}\ge1/(2n)$ because $v\ge1$.
(c) Restrict to the frames with $j\ge1$ polar trees, $K\le\varepsilon'\sqrt n$ and $t\le n/4$. By \cref{lem:forestlocal}(ii), their sink forests have
total size at most $n/4$ with probability at least $1/2$. Given the frame and the sink forests, the remaining sizes $m'$, for $n'$ in the
window, form $P$ consecutive integers in $[n/2,n+P]$, shared between the right parts of the $j$ polar trees, with total weight
$\sum_{m_1+\dots+m_j=m'}\prod_bu_b(m_b)$, where $u_b(m_b)$ is the probability that the renewal of $b$ hits $m_b$. By \cref{lem:renewal},
$u_b(m_b)\ge u_{\min}$ for the large multiples $m_b$ of the gcd $g_b$ of its steps. Choose $m_1,\dots,m_{j-1}$ among the multiples of their
gcds in $[m_0,n/(4j)]$, about $n^{j-1}$ choices; since $g_j$ divides $P$, some $m'$ of the window makes $m_j=m'-\sum_{b<j}m_b$ a large multiple
of $g_j$. So the sum over the window is at least $cu_{\min}^jn^{j-1}$. The frames with $t>n/4$ are negligible: without top component the frame has exponential
moments in $t$, and with a top component one uses \cref{claim:Q} for the frame values, as in \cref{lem:genlower}.
\end{proof}

\bibliographystyle{alpha}
\bibliography{refs}

\end{document}